\RequirePackage{fix-cm}
\documentclass[3p,12pt]{elsarticle}
\input{glyphtounicode}
\usepackage{amsmath}
\usepackage{cases}
\usepackage{booktabs}
\usepackage{multirow}
\usepackage{xcolor}
\usepackage[normalem]{ulem}
\usepackage{tabularx}
\usepackage{siunitx}
\usepackage[caption=false]{subfig}
\usepackage{comment}
\usepackage[ruled, linesnumbered]{algorithm2e}
\usepackage{algpseudocode}
\usepackage{grffile}
\usepackage{rotating}
\usepackage{lineno}
\usepackage{hyperref}
\usepackage{placeins}
\hypersetup{colorlinks=false,pdfborder={0 0 1},linkbordercolor={1 0 0},citebordercolor={0 1 0},urlbordercolor={0 0 1}}
\usepackage{graphicx,enumerate}
\DeclareGraphicsExtensions{.png,.jpg,.jpeg}
\usepackage{amssymb}
\allowdisplaybreaks[4]
\usepackage{bm}
\usepackage[caption=false]{subfig}
\usepackage{caption,color}
\usepackage{subeqnarray}
\usepackage{multirow}
\usepackage{lscape}
\usepackage{rotating}
\usepackage{graphics}
\usepackage{epstopdf}
\usepackage{threeparttable,booktabs,tabularx}
\journal{Journal of Computational Physics}
\usepackage{floatrow}
\usepackage{floatrow}\newfloatcommand{capbtabbox}{table}[][\FBwidth]
\floatname{algorithm}{Algorithm}
\biboptions{numbers,sort&compress} % 压制引用，[1,2,3]--> [1-3]

\newcommand{\Kn}{\text{Kn}}

\begin{document}
\begin{frontmatter}
\title{A discrete adjoint method with high-order spatial discretization for rarefied gas mixture flows}

\author[hkust1]{Jianan Zeng}
\author[hkust1,hkust2]{Wei Su\corref{mycorrespondingauthor}}
\cortext[mycorrespondingauthor]{Corresponding author}
\ead{weisu@ust.hk}

\address[hkust1]{Division of Emerging Interdisciplinary Areas, Academy of Interdisciplinary Studies, The Hong Kong University of Science and Technology, Hong Kong SAR, China}
\address[hkust2]{Department of Mathematics, The Hong Kong University of Science and Technology, Hong Kong SAR, China}

\begin{abstract}

A discrete adjoint method based on a high-order discontinuous Galerkin (DG) discretization is developed for optimizing the channel geometry and wall accommodation coefficients in thermally driven flows of rarefied binary gas mixtures.
Using a discrete Lagrangian, we derive the coupled mesoscopic adjoint equations directly from the steady DG residuals of both species.
Both the primal and adjoint equations are solved efficiently via an implicit scheme with local pseudo-time stepping.
The flow adjoint is combined with mesh sensitivities to evaluate the design gradients required for sequential quadratic programming (SQP).
Numerical tests on a staggered micropump demonstrate close agreement between discrete adjoint sensitivities and central finite-difference estimates. In a planar microchannel, increasing the polynomial degree from P1 to P2 reduces the total gradient-evaluation time, including the primal solve, by nearly an order of magnitude at comparable gradient accuracy.
Shape optimization of a three-dimensional thermally driven pump increases the net mass flow rate by $201.2\%$. Joint optimization of channel geometry and wall accommodation coefficients in a He--Xe thermal-ratchet separator raises the relative Xe enrichment from $2.5\%$ at the initial design to $35.9\%$.
Beyond these applications, the proposed formulation provides a systematic framework for extending existing high-order DG kinetic solvers to adjoint-based optimization of rarefied gas flows.

\end{abstract}


\end{frontmatter}

%\linenumbers
\section{Introduction}\label{sec:1}

The Knudsen pump (KP) uses a temperature gradient to drive gas flow without moving parts~\cite{knudsen1909thermal}.
Its ability to operate on low-grade heat~\cite{bell2013heat} makes it attractive for on-chip vacuum generation~\cite{mcnamara2005onchip} and gas delivery in microelectromechanical systems~\cite{wang2020knudsen}.
In a classical thermal creep configuration, gas flows along the channel wall from the cold end to the hot end even when the pressures at both ends are equal~\cite{sone2002compressor}.
In a gas mixture, the species respond differently to the imposed temperature gradient~\cite{naris2004gaseous}, which can lead to local enrichment of one species and enable gas separation~\cite{nakaye2016separator,han2022ratchet}.
Measurements at selected sampling ports can quantify overall separation~\cite{nakaye2016separator,Nakaye2015Membrane}, whereas resolving local composition distributions in microscale gas flows remains experimentally challenging~\cite{Brandner2019InSitu}.
Numerical simulations complement these measurements by resolving the mole-fraction field within a single KP unit and clarifying its dependence on channel geometry and wall properties.
When the molecular mean free path is comparable to the channel height, the Knudsen number is of order unity and the Navier--Stokes equations cannot adequately describe the resulting nonequilibrium transport~\cite{sone2000ghost}.
Instead, the Boltzmann equation~\cite{boltzmann1872weitere} and simplified kinetic models~\cite{McCormack1973,Andries2002JSP,Kosuge2009EJMB,li2024kinetic} provide a basis for predicting such flows.

Two widely used methods for simulating rarefied gas flows are the direct simulation Monte Carlo (DSMC) method~\cite{bird1963approach} and the discrete velocity method (DVM)~\cite{huang1967rarefied}.
These methods have been used to study gas mixtures in rectangular KPs~\cite{zhang2019rectangular}, gas separation in pressure-driven microchannels~\cite{xin2025dugkssep} and the effects of channel geometry on pumping performance~\cite{lopez2019micropumps,aoki2007curvature,bond2014curvedpump}.
A common approach to design optimization is to construct a surrogate model from a set of kinetic simulations~\cite{bhosekar2018surrogate,li2025surrogate}.
However, the number of samples required for an accurate surrogate can grow rapidly with the dimension of the design space~\cite{han2017kriging}.
Gas separation in KPs depends on both channel geometry and wall accommodation~\cite{han2022ratchet,sep2025accommodation}; allowing the accommodation coefficient to vary independently across wall segments further enlarges the design space.
Generating even a single sample can be expensive because deterministic kinetic solvers for mixtures must resolve the distribution function of each species in both physical and molecular velocity space~\cite{xin2023multispeciesdugks,zeng2024gsismixture}.
The combination of a high-dimensional design space and expensive primal solves makes adjoint-based optimization particularly attractive:
for each scalar objective, a single flow adjoint solve eliminates the need to compute the flow response to each design variable separately~\cite{nadarajah2000comparison}.

Recent years have witnessed substantial progress in adjoint methods for single-species rarefied gas flows within both stochastic and deterministic frameworks.
Adjoint DSMC has been used for sensitivity analysis~\cite{caflisch2021adjointdsmc,yang2023adjointdsmc} and, in combination with the information preservation (IP) method~\cite{fan2001ip}, for topology optimization of low-speed flows~\cite{guan2023adjointipdsmc}.
On the deterministic side, a continuous adjoint formulation, derived from the governing kinetic equation before discretization, was implemented in a DVM solver for topology optimization of thermally driven micropumps~\cite{sato2019topology}.
Subsequent studies implemented this approach within the discrete unified gas kinetic scheme (DUGKS)~\cite{guo2013discrete} for multiscale topology optimization~\cite{yuan2024design}.
For shape optimization on body-fitted meshes, a continuous adjoint equation was combined with discrete differentiation of the boundary terms~\cite{yuan2025adjoint}.
This strategy was also used with the general synthetic iterative scheme (GSIS)~\cite{su2020can} to reduce the drag of a re-entry vehicle~\cite{zhang2026adjointgsis}.
In parallel, discrete adjoint formulations have been developed by directly differentiating the steady residual equations. A discrete adjoint method for GSIS~\cite{zeng2026adjointgsis} incorporates the coupled kinetic--macroscopic fixed-point system directly into the discrete Lagrangian, providing a concise and extensible route for constructing multiscale kinetic adjoint solvers without separate asymptotic analysis; it has been applied to aerodynamic shape optimization and inlet-flow allocation in a low-pressure showerhead chamber. Within single-scale and unified frameworks, discrete adjoint formulations have also been developed for DVM topology optimization~\cite{GuanYamada2024DVM}, as well as for the unified gas-kinetic scheme (UGKS) applied to thermal-creep sensitivity analysis in microchannels~\cite{zhang2026adjointugks} and shape optimization of a periodic KP~\cite{zhu2026adjointugks}.

Despite these advances in single-species adjoint optimization, existing deterministic adjoint solvers for rarefied flows rely predominantly on first- and second-order spatial discretizations in physical space~\cite{yuan2025adjoint,GuanYamada2024DVM,zhang2026adjointugks}.
For gas mixtures, accurately predicting the pumping rate and local species enrichment requires sufficient spatial resolution to capture sharp variations in the velocity and concentration of each species.
When coupled with velocity space discretization, refining the physical mesh substantially inflates the total degrees of freedom of both the primal and the adjoint systems, increasing the computational cost and memory burden~\cite{zeng2024gsismixture,zeng2026gsisdg}.
This raises the question of whether a high-order discretization in physical space can achieve the accuracy required for predicting pumping and separation performance, as well as their design sensitivities, with fewer kinetic degrees of freedom and lower runtime~\cite{su2020implicitdg,zeng2026gsisdg}.
A promising strategy is the discontinuous Galerkin (DG) method, which achieves high-order approximation by increasing the polynomial degree within each element while retaining compact coupling between neighboring elements~\cite{cockburn2001rkdg,su2019hdg}.
Indeed, previous studies on primal kinetic equations~\cite{su2020implicitdg,shen2025agefem,zeng2026gsisdg} have demonstrated that increasing the order of the spatial discretization reduces both computational cost and memory requirements for a prescribed accuracy target.

However, the computational advantages of high-order DG discretizations in adjoint-based optimization of rarefied gas mixtures remain largely unexplored. Building on high-order primal solvers for mixtures~\cite{zeng2026gsisdg} and discrete adjoint formulations for single-species flows~\cite{zhu2026adjointugks,zeng2026adjointgsis}, we develop a high-order DG discrete adjoint method for optimizing channel geometry and wall accommodation coefficients in thermally driven flows of rarefied binary gas mixtures. Using a discrete Lagrangian, we derive the coupled mesoscopic adjoint equations directly from the steady DG residuals of both species. The linearization retains the dependence of each species' collision term on the moments of both species. For each flow-dependent scalar objective, a single flow adjoint solve eliminates the implicit flow-state sensitivity across all geometric parameters and wall accommodation coefficients. Two planar benchmarks verify the componentwise accuracy of the adjoint sensitivities against central finite differences and quantify how the polynomial degree affects the spatial accuracy and computational cost of both the primal flow and the design gradient. Finally, the proposed method is applied to the shape optimization of a three-dimensional Knudsen pump and the joint optimization of channel geometry and wall accommodation coefficients for He--Xe separation.

The remainder of this paper is organized as follows. Section~\ref{sec:cis-dg} presents the kinetic model and its DG discretization. Sections~\ref{sec:cis-adjoint} and~\ref{sec:design-sensitivity} describe the discrete adjoint and the evaluation of design gradients, respectively. Section~\ref{sec:numerical-results} presents the numerical results, and Section~\ref{sec:conclusions} concludes the paper.

\section{DG formulation for a binary gas mixture}\label{sec:2}\label{sec:cis-dg}

The steady residuals of the two species form the basis of the discrete adjoint in Section~\ref{sec:cis-adjoint}. This section presents the kinetic model for a binary gas mixture, its DG discretization, and the implicit iterative scheme used to obtain the steady flow.

\subsection{Kinetic equations for a binary gas mixture}\label{sec:cis-kinetic-model}

Consider a binary mixture of monatomic gases in dimensionless variables, where the state of species $s\in\{1,2\}$ at time $t$, position $\boldsymbol x$, and molecular velocity $\boldsymbol{\xi}$ is described by the mass distribution function $f_s(t,\boldsymbol x,\boldsymbol{\xi})$. Its zeroth and first velocity moments give the mass density $\rho_s$ and momentum density $\rho_s\boldsymbol u_s$, where $\boldsymbol u_s$ is the mean velocity of species $s$. For a velocity-dependent weight $h$, write $\langle h,f_s\rangle=\int_{\mathbb R^3}h(\boldsymbol{\xi})f_s\,\mathrm d\boldsymbol{\xi}$. With the peculiar velocity $\boldsymbol c_s=\boldsymbol{\xi}-\boldsymbol u_s$, the species macroscopic quantities are
\begin{equation}\label{eq:cis-moments}
\begin{aligned}
 &\rho_s=\langle 1,f_s\rangle,\quad n_s=\frac{\rho_s}{m_s},\quad
 \rho_s\boldsymbol u_s=\langle\boldsymbol{\xi},f_s\rangle,\\
 &\tfrac32 n_sT_s=\big\langle\tfrac12|\boldsymbol c_s|^2,f_s\big\rangle,\quad
 p_s=n_sT_s,\quad
 \boldsymbol q_s=\big\langle\tfrac12|\boldsymbol c_s|^2\boldsymbol c_s,f_s\big\rangle .
\end{aligned}
\end{equation}
Here $m_s$ is the molecular mass, $n_s$ the number density, $T_s$ the temperature, $p_s$ the partial pressure, and $\boldsymbol q_s$ the heat flux of species $s$. Summing the species densities and momenta gives the mixture mass density $\rho$, number density $n$, and barycentric velocity $\boldsymbol u$, while the mixture temperature $T$ and scalar pressure $p$ are defined relative to $\boldsymbol u$:
\begin{equation}\label{eq:cis-mixture-moments}
\begin{aligned}
 &\rho=\sum_{s=1}^{2}\rho_s,\quad n=\sum_{s=1}^{2} n_s,\quad
 \rho\boldsymbol u=\sum_{s=1}^{2}\rho_s\boldsymbol u_s,\\
 &\tfrac32 nT=\sum_{s=1}^{2}\left(\tfrac32 p_s+\tfrac12\rho_s|\boldsymbol u_s-\bm{u}|^2\right),\quad
 p=nT .
\end{aligned}
\end{equation}
The reference length, temperature, number density and molecular mass are $L_0$, $T_0$, $n_0$ and $m_0$, respectively. With $k_{\mathrm B}$ denoting the Boltzmann constant, the velocity and time scales are $v_0=\sqrt{k_{\mathrm B}T_0/m_0}$ and $L_0/v_0$. Mass density, pressure and heat flux are scaled by $m_0n_0$, $n_0k_{\mathrm B}T_0$ and $n_0k_{\mathrm B}T_0v_0$, respectively, and the distribution function by $m_0n_0/v_0^3$. The reference Knudsen number for species $s$ is
\begin{equation}\label{eq:cis-species-kn}
 \mathrm{Kn}_s=\frac{\tilde\mu_s(T_0)}{n_0 L_0}
  \sqrt{\frac{\pi}{2m_0m_s k_{\mathrm B}T_0}} ,
\end{equation}
where $m_0 m_s$ is the dimensional molecular mass of species $s$ and $\tilde\mu_s(T_0)$ is its pure-gas viscosity at $T_0$. The kinetic model of Li et al.~\cite{li2024kinetic} for binary monatomic gas mixtures with disparate molecular masses under strongly nonequilibrium conditions is adopted. In the absence of body forces, the evolution equation for species $s$ is
\begin{equation}\label{eq:cis-kinetic}
 \partial_t f_s+\boldsymbol{\xi}\cdot\nabla_{\boldsymbol x} f_s=Q_s=\sum_{r=1}^2\frac{g_{sr}-f_s}{\tau_{sr}},
 \qquad s=1,2 .
\end{equation}
The terms in $Q_s$ with $r=s$ and $r\ne s$ represent self-collisions and cross-collisions, respectively, relaxing $f_s$ toward the target distribution $g_{sr}$ on the time scale $\tau_{sr}$. For a pure-species viscosity proportional to $T_s^{\omega_s}$, where $\omega_s$ is the viscosity exponent, the relaxation times are
\begin{equation*}
 \tau_{ss}=\mathrm{Kn}_s\sqrt{\frac{2m_s}{\pi}}\,
            \frac{T_s^{\omega_s-1}}{n_s},\qquad
 \tau_{sr}=\frac{\tau_{ss}}{\phi_{sr}}\frac{n_s}{n_r}\quad(r\ne s).
\end{equation*}
The parameter $\phi_{sr}$ sets the cross-collision rate relative to the self-collision rate and is determined from the mixture viscosity. The target distribution $g_{sr}$ is specified by an auxiliary number density $\hat n_{sr}$, velocity $\hat{\boldsymbol u}_{sr}$, temperature $\hat T_{sr}$ and heat flux $\hat{\boldsymbol q}_{sr}$. Conservation of species mass fixes $\hat n_{sr}=n_s$. With $\hat{\boldsymbol c}_{sr}=\boldsymbol{\xi}-\hat{\boldsymbol u}_{sr}$ measured relative to the auxiliary velocity, the target is
\begin{equation}\label{eq:cis-li-target}
\begin{aligned}
 g_{sr}={}&m_s\hat n_{sr}\left(\frac{m_s}{2\pi T_s}\right)^{3/2}
 \exp\!\left(-\frac{m_s|\hat{\boldsymbol c}_{sr}|^2}{2T_s}\right)\\
 &\times\left[
  1+\frac{\hat T_{sr}-T_s}{T_s}
      \left(\frac{m_s|\hat{\boldsymbol c}_{sr}|^2}{2T_s}-\frac32\right)
   +\frac{2m_s\,\hat{\boldsymbol q}_{sr}\cdot\hat{\boldsymbol c}_{sr}}
          {5\hat n_{sr}T_s^2}
      \left(\frac{m_s|\hat{\boldsymbol c}_{sr}|^2}{2T_s}-\frac52\right)
 \right].
\end{aligned}
\end{equation}
The prefactor multiplying the bracketed polynomial in Eq.~\eqref{eq:cis-li-target} is a local Maxwellian with mass density $m_s\hat n_{sr}$, mean velocity $\hat{\boldsymbol u}_{sr}$, and temperature $T_s$. For self-collisions, $\hat{\boldsymbol u}_{ss}=\boldsymbol u_s$, $\hat T_{ss}=T_s$ and $\hat{\boldsymbol q}_{ss}=(1-\mathrm{Pr}_s)\boldsymbol q_s$, where $\mathrm{Pr}_s$ is the species Prandtl number, recovering the Shakhov target~\cite{shakhov1968generalization}. For cross-collisions, let $\boldsymbol U_{sr}=\boldsymbol u_s-\boldsymbol u_r$ denote the relative species velocity. The auxiliary velocity and temperature depend on a vector $\boldsymbol X_{sr}$ and a scalar $Y_{sr}$,
\begin{equation}\label{eq:cis-li-exchange}
 \boldsymbol X_{sr}
 =a_{sr}\boldsymbol U_{sr}+b_{sr}(\nabla\ln T_s+\nabla\ln T_r),
 \qquad
 Y_{sr}=c_{sr}(T_s-T_r)+d_{sr}|\boldsymbol U_{sr}|^2 .
\end{equation}
The coefficients $a_{sr}$ and $b_{sr}$ weight the relative-velocity and thermal-diffusion contributions to $\boldsymbol X_{sr}$, while $c_{sr}$ and $d_{sr}$ weight the temperature-difference and relative-speed contributions to $Y_{sr}$. Writing $D_\rho=\rho_s\tau_{rs}+\rho_r\tau_{sr}$ and $D_n=n_s\tau_{rs}+n_r\tau_{sr}$, the cross-collision target uses
\begin{equation}\label{eq:cis-li-cross}
\begin{aligned}
 \hat{\boldsymbol u}_{sr}
 &=\boldsymbol u_s-\frac{\rho_r\tau_{sr}}{D_\rho}\boldsymbol X_{sr},\\
 \hat T_{sr}
 &=T_s-\frac{n_r\tau_{sr}}{D_n}Y_{sr}
 -\frac{\rho_s\rho_r\tau_{sr}\tau_{rs}}{3D_nD_\rho}\,
   \boldsymbol X_{sr}\cdot(\boldsymbol X_{sr}-2\boldsymbol U_{sr}),\\
 \hat{\boldsymbol q}_{sr}
 &=(1-\varphi_{sr}\mathrm{Pr}_s)\boldsymbol q_s
   +\gamma_{sr}\left(
       \big\langle\tfrac12|\hat{\boldsymbol c}_{sr}|^2\hat{\boldsymbol c}_{sr},f_s\big\rangle
       -\boldsymbol q_s\right).
\end{aligned}
\end{equation}
Here $\varphi_{sr}$ sets the cross-species heat-flux relaxation rate to match the mixture thermal conductivity, and $\gamma_{sr}$ accounts for the contribution of species diffusion to heat transport (the Dufour effect). The moment in the last line is evaluated relative to $\hat{\boldsymbol u}_{sr}$, whereas $\boldsymbol q_s$ is evaluated relative to $\boldsymbol u_s$. Details of the transport-coefficient relations and remaining model parameters are given in Ref.~\cite{li2024kinetic}.

\subsection{DG discretization and implicit scheme}\label{sec:cis-dg-discretization}\label{sec:cis-iteration}\label{sec:cis-implicit-update}

The DG solver advances the two species in pseudo-time $t$ to steady state on a shared spatial mesh, with an individual velocity grid for each species. Omitting the species index and time argument for brevity, the nodal approximation at a fixed molecular velocity $\boldsymbol{\xi}$ on element $\Omega_i$ is
\begin{equation}\label{eq:cis-dg-expansion}
 f(\boldsymbol x,\boldsymbol{\xi})\approx f_h(\boldsymbol x,\boldsymbol{\xi})=
 \sum_{a=1}^{N_p}\mathsf f_{ia}(\boldsymbol{\xi})\ell_{ia}(\boldsymbol x),
 \qquad N_p=(p+1)^d,
\end{equation}
where $\ell_{ia}$ is a tensor-product Lagrange basis function of degree $p$ in each of the $d$ reference coordinates, and $\mathsf f_{ia}$ is the distribution value at the corresponding node. Testing Eq.~\eqref{eq:cis-kinetic} with $\ell_{ia}$ and integrating the streaming term by parts gives the weak form~\cite{su2020implicitdg,zeng2026gsisdg}
\begin{equation}\label{eq:cis-dg-transport}
 \sum_{a'}(\boldsymbol M_i)_{aa'}\frac{\mathrm d\mathsf f_{ia'}}{\mathrm dt}
 =\int_{\Omega_i}\big[(\boldsymbol{\xi}\cdot\nabla\ell_{ia})f_h+\ell_{ia}Q_h\big]\,\mathrm d\boldsymbol x
 -\sum_{j\in\mathcal F(i)}\int_{\Gamma_{ij}}\ell_{ia}(\boldsymbol{\xi}\cdot\boldsymbol n_{ij})f_{ij}\,\mathrm dS
 =-(\boldsymbol r_i)_a .
\end{equation}
Here $\boldsymbol r_i$ is the steady kinetic residual on element $i$, and $j\in\mathcal F(i)$ ranges over all faces $\Gamma_{ij}$ of element $i$, including boundary faces. On each face, $f_{ij}$ is the upwind distribution and $\xi_n=\boldsymbol{\xi}\cdot\boldsymbol n_{ij}$ is the molecular velocity along the outward unit normal $\boldsymbol n_{ij}$. The mass matrix has entries $(\boldsymbol M_i)_{aa'}=\int_{\Omega_i}\ell_{ia}\ell_{ia'}\,\mathrm d\boldsymbol x$. The collision source $Q_h$ is evaluated at volume nodes and the normal flux $\xi_n f_{ij}$ at face nodes. On an interior face $\Gamma_{ij}$, let $f_h^-$ and $f_h^+$ denote the traces from elements $i$ and $j$, respectively. The upwind normal flux is
\begin{equation}\label{eq:cis-face-reconstruction}
 \xi_n f_{ij}=\xi_n^+ f_h^-+\xi_n^- f_h^+,\qquad \xi_n^\pm=\tfrac12(\xi_n\pm|\xi_n|).
\end{equation}
On a domain boundary, the incoming distribution is supplied by the boundary conditions in Section~\ref{sec:cis-boundary}. Volume and face integrals use $p+1$ Gauss--Legendre points per reference coordinate. Because the volume quadrature nodes coincide with the interpolation nodes, the mass matrix $\boldsymbol M_i$ is diagonal. At a spatial node $\boldsymbol x_{ia}$, the conservative moments and heat flux are evaluated on the velocity grid $\mathcal V$ of the species under consideration,
\begin{equation}\label{eq:cis-discrete-moments}
 \boldsymbol W_{ia}=\sum_{\boldsymbol{\xi}\in\mathcal V} w(\boldsymbol{\xi})
       \boldsymbol\psi(\boldsymbol{\xi})\mathsf f_{ia}(\boldsymbol{\xi}),\qquad
 \boldsymbol q_{ia}=\tfrac12\sum_{\boldsymbol{\xi}\in\mathcal V} w(\boldsymbol{\xi})
       |\boldsymbol c_{ia}|^2\boldsymbol c_{ia}\mathsf f_{ia}(\boldsymbol{\xi}).
\end{equation}
Here $w(\boldsymbol{\xi})$ is the velocity quadrature weight, $\boldsymbol\psi=(1,\boldsymbol{\xi}^{\mathsf T},|\boldsymbol{\xi}|^2/2)^{\mathsf T}$ and $\boldsymbol c_{ia}=\boldsymbol{\xi}-\boldsymbol u_{ia}$. For two-dimensional planar flows, integrating out the out-of-plane velocity yields two reduced distribution functions per species on a two-dimensional velocity grid, as detailed in Appendix~B of Ref.~\cite{zeng2024gsismixture}; in the planar cases below, $\mathcal V$ is discretized in polar coordinates $(|\boldsymbol{\xi}|,\theta)$ into concentric constant-speed rings and discrete azimuthal angles. The thermal-diffusion term in Eq.~\eqref{eq:cis-li-exchange} uses $(\nabla_h T_s)/T_s$ for each species, where $\nabla_h T_s$ is the lifting-based (BR1) discrete temperature gradient combining the elementwise derivative of $T_s$ with the surface lifting of $\tfrac12(T_s^+-T_s^-)\boldsymbol n_{ij}$ across interior and periodic faces, with zero jump on physical boundaries.

Equation~\eqref{eq:cis-dg-transport} is marched to steady state in pseudo-time. At iteration $k$, the moments of both species determine the relaxation times and targets in Eq.~\eqref{eq:cis-kinetic}. Writing $(g-f)/\tau$ for the combined collision term of the species under consideration, where $1/\tau=\sum_{r=1}^{2}1/\tau_{sr}$ and $g/\tau=\sum_{r=1}^{2}g_{sr}/\tau_{sr}$, a backward Euler step $\Delta\boldsymbol{\mathsf f}_i=\boldsymbol{\mathsf f}_i^{k+1}-\boldsymbol{\mathsf f}_i^{k}$ with local pseudo-time step $\Delta t_i$ treats streaming, including periodic transport, and the collision loss $f^{k+1}/\tau^{k}$ implicitly:
\begin{equation}\label{eq:cis-primal-increment}
 \left(\frac{\boldsymbol M_i}{\Delta t_i}+\boldsymbol A_{ii}\right)\Delta\boldsymbol{\mathsf f}_i
 +\sum_{j\in N(i)}\boldsymbol A_{ij}\Delta\boldsymbol{\mathsf f}_j
 =-\boldsymbol r_i^{k},
\end{equation}
with $\boldsymbol {\mathsf f}_i=(\mathsf f_{i1},\ldots,\mathsf f_{iN_p})^{\mathsf T}$, where $N(i)$ includes face neighbors and paired periodic elements. The steady element blocks are
\begin{equation}\label{eq:cis-kinetic-blocks}
\begin{aligned}
 (\boldsymbol A_{ii})_{aa'}
 &=\int_{\Omega_i}\!\left[\frac{\ell_{ia}\ell_{ia'}}{\tau^{k}}
         -(\boldsymbol{\xi}\cdot\nabla\ell_{ia})\ell_{ia'}\right]\mathrm d\boldsymbol x
   +\sum_{j\in\mathcal F(i)}\int_{\Gamma_{ij}}\xi_n^+\ell_{ia}\ell_{ia'}\,\mathrm dS,\\
 (\boldsymbol A_{ij})_{aa'}
 &=\int_{\Gamma_{ij}}\xi_n^-\ell_{ia}\ell_{ja'}\,\mathrm dS,\qquad j\ne i ,
\end{aligned}
\end{equation}
where the neighboring basis is evaluated on the paired face for a periodic connection. Starting from zero increment, a forward sweep in element order produces the intermediate increment $\Delta\boldsymbol{\mathsf f}_i^{*}$, and a backward sweep completes the block lower--upper symmetric Gauss--Seidel (LU-SGS) update,
\begin{equation}\label{eq:cis-primal-sweeps}
\begin{aligned}
 \left(\frac{\boldsymbol M_i}{\Delta t_i}+\boldsymbol A_{ii}\right)\Delta\boldsymbol{\mathsf f}_i^{*}
 &=-\boldsymbol r_i^{k}-\sum_{j<i}\boldsymbol A_{ij}\Delta\boldsymbol{\mathsf f}_j^{*},\\
 \left(\frac{\boldsymbol M_i}{\Delta t_i}+\boldsymbol A_{ii}\right)\Delta\boldsymbol{\mathsf f}_i
 &=\left(\frac{\boldsymbol M_i}{\Delta t_i}+\boldsymbol A_{ii}\right)\Delta\boldsymbol{\mathsf f}_i^{*}
     -\sum_{j>i}\boldsymbol A_{ij}\Delta\boldsymbol{\mathsf f}_j .
\end{aligned}
\end{equation}
Once both species distributions are updated, their moments supply the collision terms for the next iteration until the steady residual falls below a prescribed tolerance.

\subsection{Boundary conditions}\label{sec:cis-boundary}

On a physical boundary, the face label $j$ in Eq.~\eqref{eq:cis-dg-transport} is replaced by the boundary-face label $b$. At each quadrature point on $\Gamma_{ib}$, the normal velocity is $\xi_n=\boldsymbol{\xi}\cdot\boldsymbol n_{ib}$, where $\boldsymbol n_{ib}$ is the local outward unit normal pointing out of the gas domain. The boundary condition supplies the incoming distribution $f_{ib}^{\mathrm{in}}$, so the upwind distribution on this face is
\begin{equation}\label{eq:cis-boundary-distribution}
 f_{ib}(\boldsymbol{\xi})=f_h^-(\boldsymbol{\xi})\quad(\xi_n\geq 0),\qquad
 f_{ib}(\boldsymbol{\xi})=f_{ib}^{\mathrm{in}}(\boldsymbol{\xi})\quad(\xi_n<0).
\end{equation}
For a translationally periodic pair, the incoming trace is taken from the paired face at the same molecular velocity; at a reservoir, the prescribed species Maxwellian supplies the incoming distribution.

Let $g_M(\boldsymbol{\xi};\rho,\boldsymbol u,T)$ denote the species Maxwellian with mass density $\rho$, mean velocity $\boldsymbol u$, and temperature $T$. At a stationary, fully diffuse wall of temperature $T_w$, the incoming distribution is $f_{ib}^{\mathrm{in}}(\boldsymbol{\xi})=g_M(\boldsymbol{\xi};\rho_w,\boldsymbol 0,T_w)$, where the wall density $\rho_w$ of each species balances the incoming and outgoing normal mass fluxes at each wall quadrature point~\cite{zeng2026gsisdg},
\begin{equation}\label{eq:cis-diffuse}
 \rho_w=
 \frac{1}{D_w}\sum_{\xi_n>0}w(\boldsymbol{\xi})\,\xi_n f_h^-(\boldsymbol{\xi}),
 \qquad
 D_w=-\sum_{\xi_n<0}w(\boldsymbol{\xi})\,\xi_n g_M(\boldsymbol{\xi};1,\boldsymbol 0,T_w) .
\end{equation}
On wall segments with partial accommodation, both species share a common accommodation coefficient $\alpha_{ib}$ on face $\Gamma_{ib}$. The Maxwell boundary condition combines diffuse and specular reflection to give the incoming distribution
\begin{equation}\label{eq:cis-maxwell-wall}
 f_{ib}^{\mathrm{in}}(\boldsymbol{\xi})=
 \alpha_{ib} g_M(\boldsymbol{\xi};\rho_w,\boldsymbol 0,T_w)
 +(1-\alpha_{ib})(\mathcal S_{ib} f_h^-)(\boldsymbol{\xi}),
 \qquad \xi_n<0,\quad 0\leq\alpha_{ib}\leq1 .
\end{equation}
Specular reflection reverses the normal velocity component while preserving the molecular speed $|\boldsymbol\xi|$. On a polar velocity grid $(|\boldsymbol\xi|,\theta)$, the incident mirror velocity $\boldsymbol{\xi}^{*}=\boldsymbol{\xi}-2\xi_n\boldsymbol n_{ib}$ ($\xi_n<0$) therefore lies on the same constant-speed ring as $\boldsymbol\xi$. When $\boldsymbol{\xi}^{*}$ falls between discrete azimuthal angles on that ring, $(\mathcal S_{ib}f_h^-)(\boldsymbol{\xi})$ is obtained by interpolating the outgoing distribution values on the same speed ring via nonnegative weights that conserve the normal mass flux of each species (see \ref{app:specular-normal}).

\section{Discrete adjoint method}\label{sec:3}\label{sec:cis-adjoint}

Following the fixed-point discrete-adjoint formulation of Ref.~\cite{zeng2026adjointgsis}, we incorporate the steady DG residuals of both species directly into the discrete Lagrangian and differentiate them to derive the coupled adjoint system. The flow state comprises the nodal distributions of both species, while on each boundary face the DG traces and prescribed boundary conditions determine the fluxes entering both the residual and any boundary objective.

\subsection{Steady residuals and discrete Lagrangian}\label{sec:cis-lagrangian}

For species $s$ and velocity $\boldsymbol\xi$, we collect the nodal values in Eq.~\eqref{eq:cis-dg-expansion} into the element vector $\boldsymbol{\mathsf f}_{s,i}(\boldsymbol\xi)=(\mathsf f_{s,i1}(\boldsymbol\xi),\ldots,\mathsf f_{s,iN_p}(\boldsymbol\xi))^{\mathsf T}$. The global state $\boldsymbol{\mathsf f}$ collects these vectors over all elements and the discrete velocities of both species. Let $\boldsymbol z=(\boldsymbol z_g^{\mathsf T},\boldsymbol z_\alpha^{\mathsf T})^{\mathsf T}$ collect the geometric shape parameters $\boldsymbol z_g$ and the adjustable wall accommodation coefficients $\boldsymbol z_\alpha$. At a fixed $\boldsymbol\xi\in\mathcal V_s$, Eq.~\eqref{eq:cis-dg-transport} gives the steady residual
\begin{equation}\label{eq:cis-dg-residual}
 r_{s,ia}(\boldsymbol{\mathsf f},\boldsymbol z)
 =-\underbrace{\int_{\Omega_i}\big[(\boldsymbol\xi\cdot\nabla\ell_{ia})f_{s,h}
       +\ell_{ia}Q_{s,h}\big]\,\mathrm d\boldsymbol x}_{\mathcal C_{s,ia}}
 +\underbrace{\sum_{j\in\mathcal F(i)}\int_{\Gamma_{ij}}
       \ell_{ia}\xi_n f_{s,ij}\,\mathrm dS}_{\mathcal T_{s,ia}} .
\end{equation}
Here $\mathcal C_{s,ia}$ contains the volume streaming and collision terms, and $\mathcal T_{s,ia}$ is the sum of the numerical face fluxes tested against $\ell_{ia}$. For a given design $\boldsymbol z$, the steady nodal distributions satisfy the assembled residual equations $\boldsymbol r(\boldsymbol{\mathsf f}(\boldsymbol z),\boldsymbol z)=\boldsymbol 0$. The wall accommodation coefficients enter Eq.~\eqref{eq:cis-dg-residual} through the reflected distribution, while the geometry enters through the element mappings, face measures and normals. Direct differentiation of a scalar objective $J(\boldsymbol{\mathsf f},\boldsymbol z)$ therefore requires the change in the steady distributions, $\mathrm d\boldsymbol{\mathsf f}/\mathrm d z_j$, for each design variable.

To eliminate these flow sensitivities from the design gradient, introduce a Lagrange multiplier $\phi_{s,ia}(\boldsymbol\xi)$ for the residual associated with test function $\ell_{ia}$, species $s$ and velocity $\boldsymbol\xi$. Adding the weighted sum of these residuals to the objective gives the discrete Lagrangian
\begin{equation}\label{eq:cis-lagrangian}
 L(\boldsymbol{\mathsf f},\boldsymbol z,\boldsymbol\phi)=J(\boldsymbol{\mathsf f},\boldsymbol z)
 +\sum_{s=1}^{2}\sum_{i,a}\langle\phi_{s,ia},r_{s,ia}(\boldsymbol{\mathsf f},\boldsymbol z)\rangle .
\end{equation}
The velocity pairing in Eq.~\eqref{eq:cis-lagrangian} is evaluated with the quadrature weight $w_s(\boldsymbol\xi)$ of Eq.~\eqref{eq:cis-discrete-moments}, giving $\sum_{\boldsymbol\xi\in\mathcal V_s}w_s(\boldsymbol\xi)\phi_{s,ia}(\boldsymbol\xi)r_{s,ia}(\boldsymbol\xi)$ for species $s$ and node $ia$. At a steady solution, the residuals vanish and $L=J$ for any multipliers. Differentiating Eq.~\eqref{eq:cis-lagrangian} along the steady solutions with the multipliers held fixed gives
\begin{equation}\label{eq:cis-adjoint-design-derivative}
 \frac{\mathrm dJ}{\mathrm d z_j}
 =\frac{\partial J}{\partial z_j}
 +\sum_{s,i,a}\left\langle\phi_{s,ia},\frac{\partial r_{s,ia}}{\partial z_j}\right\rangle
 +\left(\nabla_{\boldsymbol{\mathsf f}}J
 +\sum_{s,i,a}\left\langle\phi_{s,ia},\nabla_{\boldsymbol{\mathsf f}}r_{s,ia}\right\rangle\right)^{\mathsf T}
 \frac{\mathrm d\boldsymbol{\mathsf f}}{\mathrm d z_j} .
\end{equation}
The partial derivatives with respect to $z_j$ are taken at fixed nodal distributions. Choosing the multipliers so that $\nabla_{\boldsymbol{\mathsf f}}L=\boldsymbol 0$ eliminates the term containing $\mathrm d\boldsymbol{\mathsf f}/\mathrm d z_j$ for every design variable, requiring only the objective state derivative and the Jacobian of the steady residual with respect to the nodal distributions.

\subsection{Objective functions and boundary flux derivatives}\label{sec:cis-boundary-adjoint}

Let $\Gamma_J$ be the part of the computational boundary on which the flux is measured. On each face $\Gamma_{ib}\subset\Gamma_J$, $f_{s,ib}$ is the upwind distribution of species $s$ (determined by Eq.~\eqref{eq:cis-boundary-distribution} on a physical boundary or Eq.~\eqref{eq:cis-face-reconstruction} on a periodic cut), and $\xi_n=\boldsymbol\xi\cdot\boldsymbol n_{ib}$. A prescribed weight $\zeta_{J,s}(\boldsymbol x,\boldsymbol\xi)$ selects the flux moment in the objective
\begin{equation}\label{eq:cis-boundary-objective}
 J=\sum_{\Gamma_{ib}\subset\Gamma_J}\int_{\Gamma_{ib}}\sum_{s=1}^{2}\sum_{\boldsymbol\xi\in\mathcal V_s}
 \zeta_{J,s}(\boldsymbol x,\boldsymbol\xi)\,\xi_n f_{s,ib}(\boldsymbol\xi)\,
 w_s(\boldsymbol\xi)\,\mathrm dS .
\end{equation}
Since $f_s$ is a mass distribution, choosing $\Gamma_J=\Gamma_R$ and $\zeta_{J,s}=-1$ for both species gives $J=-Q_R$, so minimizing $J$ maximizes the net outward mass flow rate $Q_R$ across the right periodic cut $\Gamma_R$. On $\Gamma_R$, the upwind value $f_{s,ib}$ uses the trace on the right cut for $\xi_n>0$ and the trace at the paired point on the left cut for $\xi_n<0$. Let $\ell_{ia}^-$ and $\ell_{ia}^+$ denote the corresponding traces of the basis function $\ell_{ia}$, extended by zero outside $\Omega_i$. Differentiating the upwind flux in Eq.~\eqref{eq:cis-face-reconstruction} with respect to a nodal distribution replaces each distribution trace by its basis trace. Thus, at fixed geometry,
\begin{equation}\label{eq:cis-objective-pumping}
 \frac{\partial J}{\partial\mathsf f_{s,ia}(\boldsymbol\xi)}
 =w_s(\boldsymbol\xi)\int_{\Gamma_R}\zeta_{J,s}
 \bigl(\xi_n^+\ell_{ia}^-+\xi_n^-\ell_{ia}^+\bigr)\,\mathrm dS .
\end{equation}
For gas separation, the aim is to maximize the regional mole fraction $\chi_E$ of the target species $h$ over a prescribed sampling region $E$. Evaluating the integrated molecular number of species $s$ in $E$ as $N_{s,E}=\sum_{i,a}M_{ia}^{E}n_{s,ia}$, where $M_{ia}^{E}$ is the quadrature integral of $\ell_{ia}$ over $E\cap\Omega_i$ and $n_s=\rho_s/m_s$, gives the regional mole-fraction objective and its nodal derivative,
\begin{equation}\label{eq:cis-mole-fraction}
 J=-\chi_E=-\frac{N_{h,E}}{N_{1,E}+N_{2,E}},\qquad
 \frac{\partial J}{\partial\mathsf f_{s,ia}(\boldsymbol\xi)}
 =\frac{M_{ia}^{E}w_s(\boldsymbol\xi)}{m_s(N_{1,E}+N_{2,E})}
   (\chi_E-\delta_{sh}) .
\end{equation}
Here $\delta_{sh}$ is the Kronecker delta, and only elements intersecting $E$ contribute to Eq.~\eqref{eq:cis-mole-fraction}.

Equations~\eqref{eq:cis-objective-pumping} and~\eqref{eq:cis-mole-fraction} supply the objective derivative in Eq.~\eqref{eq:cis-adjoint-design-derivative} for pumping and separation, respectively. In Eq.~\eqref{eq:cis-dg-residual}, write $\mathcal T=\mathcal T^{\mathrm{int}}+\mathcal T^{\mathrm b}$, where $\mathcal T^{\mathrm{int}}$ collects the upwind fluxes on interior and paired periodic faces and $\mathcal T^{\mathrm b}$ collects the fluxes on physical boundary faces. At each quadrature point on a wall face $\Gamma_{ib}$ of element $\Omega_i$, restoring the species index $s$ in Eq.~\eqref{eq:cis-diffuse} defines the normalization factor $D_{s,w}$. For $\boldsymbol\xi,\boldsymbol\xi'\in\mathcal V_s$ with $\xi_n>0$ and $\xi_n'<0$, differentiating the Maxwell boundary condition~\eqref{eq:cis-maxwell-wall} together with Eq.~\eqref{eq:cis-diffuse} at fixed geometry and wall temperature gives
\begin{equation}\label{eq:cis-reflection-derivative}
 \frac{\partial f_{s,ib}^{\mathrm{in}}(\boldsymbol\xi')}
         {\partial f_{s,h}^-(\boldsymbol\xi)}
 =\alpha_{ib}\,g_M(\boldsymbol\xi';1,\boldsymbol 0,T_w)
   \frac{w_s(\boldsymbol\xi)\xi_n}{D_{s,w}}
  +(1-\alpha_{ib})S_{ib}(\boldsymbol\xi',\boldsymbol\xi) ,
\end{equation}
where $S_{ib}(\boldsymbol\xi',\boldsymbol\xi)$ is the nonnegative angular reflection weight assigned to the outgoing value at $\boldsymbol\xi$ in the discrete specular operator $\mathcal S_{ib}$. Setting $\alpha_{ib}=1$ recovers the fully diffuse wall derivative. At a reservoir boundary, the prescribed incoming Maxwellian is independent of the outgoing distribution, so its state derivative vanishes.

Consider the row of the residual for test function $\ell_{ic}$ on the same boundary element $\Omega_i$ and velocity $\boldsymbol\xi'$, and vary the nodal value $\mathsf f_{s,ia}(\boldsymbol\xi)$ at fixed geometry. From Eqs.~\eqref{eq:cis-boundary-distribution} and~\eqref{eq:cis-dg-residual}, the contribution of face $\Gamma_{ib}$ to the derivative of $\mathcal T^{\mathrm b}$ is
\begin{equation}\label{eq:cis-wall-face-derivative}
 \left.\frac{\partial\mathcal T^{\mathrm b}_{s,ic}(\boldsymbol\xi')}
                 {\partial\mathsf f_{s,ia}(\boldsymbol\xi)}\right|_{\Gamma_{ib}}
 =\int_{\Gamma_{ib}}\ell_{ic}\ell_{ia}
 \left[(\xi_n')^+\delta_{\boldsymbol\xi',\boldsymbol\xi}
       +(\xi_n')^-\frac{\partial f_{s,ib}^{\mathrm{in}}(\boldsymbol\xi')}
                          {\partial f_{s,h}^-(\boldsymbol\xi)}\right]\,\mathrm dS .
\end{equation}
The Kronecker delta in the outgoing flux selects the same discrete velocity, while the incoming-flux derivative is evaluated for $\xi_n'<0<\xi_n$ by Eq.~\eqref{eq:cis-reflection-derivative} and taken as zero otherwise. Differentiating Eq.~\eqref{eq:cis-maxwell-wall} with respect to $\alpha_{ib}$ at fixed nodal distributions and geometry yields
\begin{equation}\label{eq:cis-alpha-derivative}
 \frac{\partial f_{s,ib}^{\mathrm{in}}(\boldsymbol\xi')}
         {\partial \alpha_{ib}}
 =g_M(\boldsymbol\xi';\rho_{s,w},\boldsymbol 0,T_w)
  -(\mathcal S_{ib} f_{s,h}^-)(\boldsymbol\xi') ,
\end{equation}
which enters the explicit design derivative $\partial r_{s,ia}/\partial z_j$ in Eq.~\eqref{eq:cis-adjoint-design-derivative} whenever $z_j$ controls $\alpha_{ib}$. Section~\ref{sec:design-sensitivity} treats the geometric derivatives for shape variables.

\subsection{Discrete adjoint equations and implicit scheme}\label{sec:cis-interior-adjoint}\label{sec:cis-adjoint-iteration}

At the converged primal state, setting the coefficient of $\mathrm d\boldsymbol{\mathsf f}/\mathrm d z_j$ in Eq.~\eqref{eq:cis-adjoint-design-derivative} to zero yields the linear discrete adjoint system
\begin{equation}\label{eq:cis-stationarity}
 \left(\frac{\partial\boldsymbol r}{\partial\boldsymbol{\mathsf f}}\right)^{\mathsf T}
 (w\boldsymbol\phi)=-\nabla_{\boldsymbol{\mathsf f}}J ,
\end{equation}
where $w\boldsymbol\phi$ multiplies each adjoint value $\phi_{s,ia}(\boldsymbol\xi)$ by its velocity quadrature weight $w_s(\boldsymbol\xi)$. Fix $\mathsf f_{ia}=\mathsf f_{s,ia}(\boldsymbol\xi)$ and write $w=w_s(\boldsymbol\xi)$. The volume streaming and interior face terms couple only values of the same species at the same velocity; in these terms, write $\phi_{jc}=\phi_{s,jc}(\boldsymbol\xi)$ and suppress the species and velocity indices on the operators. Under the collocated quadrature of Section~\ref{sec:cis-dg-discretization}, the collision term in $\mathcal C_{s',jc}(\boldsymbol\xi')$ is $(\boldsymbol M_j)_{cc}Q_{s',jc}(\boldsymbol\xi')$. Let $\phi_h=\sum_c\ell_{ic}\phi_{ic}$ on $\Omega_i$. Transposing the volume streaming part of $-\mathcal C$ gives $-\int_{\Omega_i}\ell_{ia}(\boldsymbol\xi\cdot\nabla\phi_h)\,\mathrm d\boldsymbol x$. In the collision source~\eqref{eq:cis-kinetic}, differentiating the numerator of the loss term $-\mathsf f_{s',jc}/\tau_{s'r,jc}$ selects $(s',j,c,\boldsymbol\xi')=(s,i,a,\boldsymbol\xi)$, which combines with the minus sign in Eq.~\eqref{eq:cis-dg-residual} to yield the positive diagonal loss $(\boldsymbol M_i)_{aa}\phi_{ia}/\tau_{ia}$, where $1/\tau_{ia}=\sum_r 1/\tau_{sr,ia}$. Retaining this loss and the volume and face transport terms on the left-hand side of Eq.~\eqref{eq:cis-stationarity}, and dividing by $w$, gives the nodal adjoint equation
\begin{equation}\label{eq:cis-adjoint-nodal}
\begin{aligned}
 &\sum_{j,c}\phi_{jc}\frac{\partial\mathcal T^{\mathrm{int}}_{jc}}{\partial\mathsf f_{ia}}
 -\int_{\Omega_i}\ell_{ia}(\boldsymbol\xi\cdot\nabla\phi_h)\,\mathrm d\boldsymbol x
 +\frac{(\boldsymbol M_i)_{aa}}{\tau_{ia}}\phi_{ia}+\sum_c\sum_{\boldsymbol\xi'\in\mathcal V_s}
 \frac{w_s(\boldsymbol\xi')}{w_s(\boldsymbol\xi)}\,\phi_{s,ic}(\boldsymbol\xi')\,
 \frac{\partial\mathcal T^{\mathrm b}_{s,ic}(\boldsymbol\xi')}{\partial\mathsf f_{ia}}\\
 &=-\frac{1}{w_s(\boldsymbol\xi)}\frac{\partial J}{\partial\mathsf f_{ia}}\\
 &\quad+\sum_{s',j,c}\sum_{\boldsymbol\xi'\in\mathcal V_{s'}}
 \frac{w_{s'}(\boldsymbol\xi')}{w_s(\boldsymbol\xi)}(\boldsymbol M_j)_{cc}\,\phi_{s',jc}(\boldsymbol\xi')
 \sum_{r=1}^{2}\left(
 \frac{1}{\tau_{s'r,jc}}\frac{\partial g_{s'r,jc}(\boldsymbol\xi')}{\partial\mathsf f_{ia}}
 -\frac{g_{s'r,jc}(\boldsymbol\xi')-\mathsf f_{s',jc}(\boldsymbol\xi')}{\tau_{s'r,jc}^2}\frac{\partial\tau_{s'r,jc}}{\partial\mathsf f_{ia}}
 \right) .
\end{aligned}
\end{equation}
The boundary term on the left applies the velocity-weighted transpose of the face derivative in Eq.~\eqref{eq:cis-wall-face-derivative}, summed over the physical boundary faces of element $i$. For the outgoing branch, the Kronecker delta selects $\boldsymbol\xi'=\boldsymbol\xi$, so the weight ratio is one.

In the collision sum of Eq.~\eqref{eq:cis-adjoint-nodal}, $g_{s'r,jc}$ is evaluated at $(jc,\boldsymbol\xi')$ and $\tau_{s'r,jc}$ at node $jc$. The derivatives of $g_{s'r,jc}$ and $\tau_{s'r,jc}$ with respect to $\mathsf f_{ia}$ act through the species moments, including the lifting-based discrete temperature gradient $\nabla_h T$ in Eq.~\eqref{eq:cis-li-exchange}, and couple the two species as well as neighboring elements; the local chain-rule and reverse-transpose evaluation is detailed in \ref{app:collision-chain}. The prescribed source $-w_s(\boldsymbol\xi)^{-1}\partial J/\partial\mathsf f_{ia}$ follows from Eq.~\eqref{eq:cis-objective-pumping} for pumping or Eq.~\eqref{eq:cis-mole-fraction} for separation. For $p=0$, the sole basis function equals unity, its gradient vanishes, and $(\boldsymbol M_i)_{aa}=V_i$ reduces Eq.~\eqref{eq:cis-adjoint-nodal} to the first-order upwind finite-volume discrete adjoint form~\cite{zeng2026adjointgsis}.

Let $(\boldsymbol r'_i)_a$ be the left-hand side of Eq.~\eqref{eq:cis-adjoint-nodal} minus its right-hand side at the current $\boldsymbol\phi$. Advancing the adjoint in pseudo-time via $\boldsymbol M_i\,\mathrm d\boldsymbol\phi_i/\mathrm dt=-\boldsymbol r'_i(\boldsymbol\phi)$ with a backward Euler step and local pseudo-time step $\Delta t_i$ gives
\begin{equation}\label{eq:cis-adjoint-increment}
 \left(\frac{\boldsymbol M_i}{\Delta t_i}+\boldsymbol A_{ii}^{\mathsf T}\right)\Delta\boldsymbol\phi_i
 +\sum_{j\in N(i)}\boldsymbol A_{ji}^{\mathsf T}\Delta\boldsymbol\phi_j
 =-\boldsymbol r'^{\,k}_i,\qquad
 \Delta\boldsymbol\phi_i=\boldsymbol\phi_i^{k+1}-\boldsymbol\phi_i^{k} .
\end{equation}
Here the steady blocks $\boldsymbol A_{ii}$ and $\boldsymbol A_{ji}$ of Eq.~\eqref{eq:cis-kinetic-blocks} are evaluated at the converged primal state, with neighbor entries $(\boldsymbol A_{ji}^{\mathsf T})_{aa'}=-\int_{\Gamma_{ij}}\xi_n^+\ell_{ia}\ell_{ja'}\,\mathrm dS$ ($\xi_n=\boldsymbol\xi\cdot\boldsymbol n_{ij}$), while $\Delta t_i$ denotes the local pseudo-time step for the adjoint iteration. In practice, velocity-space diagonal scaling is applied to Eq.~\eqref{eq:cis-stationarity} to balance the Maxwellian decay across molecular speeds, and the incoming wall reflection source, collision targets and relaxation-time derivatives are treated explicitly in $\boldsymbol r'_i$. As in Eq.~\eqref{eq:cis-primal-sweeps}, Eq.~\eqref{eq:cis-adjoint-increment} is solved by forward--backward block LU-SGS sweeps until $\boldsymbol r'_i=\boldsymbol 0$ for every element, species and discrete velocity.

\section{Design sensitivity}\label{sec:4}\label{sec:design-sensitivity}

These adjoint multipliers are next used to evaluate the design gradients with respect to the wall accommodation coefficients and geometric shape parameters, accounting for the coordinate dependence introduced by deformation of a body-fitted mesh.

\subsection{Sensitivity evaluation and mesh deformation}\label{sec:sensitivity-evaluation}

When the primal residual equations and the discrete flow-adjoint stationarity condition~\eqref{eq:cis-stationarity} are satisfied, $\mathrm d\boldsymbol{\mathsf f}/\mathrm d z_j$ vanishes from Eq.~\eqref{eq:cis-adjoint-design-derivative}, leaving the total design derivative
\begin{equation}\label{eq:cis-design-gradient}
 \frac{\mathrm dJ}{\mathrm d z_j}
 =\frac{\partial L}{\partial z_j}
 =\frac{\partial J}{\partial z_j}
 +\sum_{s=1}^{2}\sum_{i,a}\left\langle\phi_{s,ia},\frac{\partial r_{s,ia}}{\partial z_j}\right\rangle,
\end{equation}
where the nodal distributions $\boldsymbol{\mathsf f}$ and flow-adjoint multipliers $\boldsymbol\phi$ are held fixed.

For a design variable $z_j\in\boldsymbol z_\alpha$ controlling the accommodation coefficient $\alpha_{ib}$ on a wall face $\Gamma_{ib}$, the mesh remains fixed and the explicit design dependence enters solely through the incoming boundary flux in Eq.~\eqref{eq:cis-dg-residual}. At a fixed molecular velocity $\boldsymbol\xi\in\mathcal V_s$, differentiating the boundary contribution gives
\begin{equation}\label{eq:cis-alpha-sensitivity}
 \frac{\partial r_{s,ia}(\boldsymbol\xi)}{\partial \alpha_{ib}}
 =\int_{\Gamma_{ib}}\ell_{ia}\,\xi_n^-\,
  \frac{\partial f_{s,ib}^{\mathrm{in}}(\boldsymbol\xi)}{\partial \alpha_{ib}}\,\mathrm dS ,
\end{equation}
where $\xi_n^-$ is defined in Eq.~\eqref{eq:cis-face-reconstruction} and $\partial f_{s,ib}^{\mathrm{in}}/\partial\alpha_{ib}$ is supplied by Eq.~\eqref{eq:cis-alpha-derivative}, together with $\partial J/\partial\alpha_{ib}$ from Eq.~\eqref{eq:cis-boundary-objective} whenever $J$ depends explicitly on the wall flux. Evaluating accommodation-coefficient sensitivities therefore requires no mesh-deformation derivative.

For shape design in which $z_j\in\boldsymbol z_g$ acts through the physical mesh coordinates, let $\boldsymbol x_{\mathrm b}(\boldsymbol z_g)$ denote the mesh nodes prescribed by the boundary parameterization or held fixed, and let $\boldsymbol x_{\mathrm i}$ denote the free interior nodes. Depending on the geometric parameterization, $\boldsymbol x_{\mathrm i}$ is determined either explicitly by an algebraic mesh mapping~\cite{zeng2026adjointgsis} or implicitly by discrete mesh-deformation constraints
\begin{equation}\label{eq:cis-mesh-stationarity}
 \mathcal P_{\mathrm i}[\boldsymbol x;\boldsymbol z_g]=\boldsymbol 0 .
\end{equation}
For large in-plane obstacle deformations, the planar footprint nodes are initialized by radial-basis-function interpolation from $\boldsymbol x_{\mathrm b}$ and converged to a stationary point of a two-dimensional distortion functional $\mathcal E(\boldsymbol x_{\mathrm i},\boldsymbol x_{\mathrm b})$, so that $\mathcal P_{\mathrm i}[\boldsymbol x;\boldsymbol z_g]=\nabla_{\boldsymbol x_{\mathrm i}}\mathcal E(\boldsymbol x_{\mathrm i},\boldsymbol x_{\mathrm b})=\boldsymbol 0$; in three dimensions, this stationary footprint mapping is combined with smooth layerwise vertical blending and harmonic cap-height extension. Specifically, $\mathcal E$ sums over element corners a weighted combination of the Jacobian skewness term $\|\boldsymbol g_1\|\|\boldsymbol g_2\|/\det\boldsymbol F-1$, an isotropic shape term $0.1(\|\boldsymbol F\|_F^2/(2\det\boldsymbol F)-1)$, and an area-barrier term $\tfrac12(\det\boldsymbol F+1/\det\boldsymbol F-2)$, together with an inter-element logarithmic area-jump penalty, where $\boldsymbol F=[\boldsymbol g_1,\boldsymbol g_2]$ is the local planar element mapping Jacobian. Introducing mesh-adjoint multipliers $\boldsymbol\lambda_{\mathrm i}$ and the augmented Lagrangian
\begin{equation}\label{eq:cis-mesh-lagrangian}
 L_{\mathcal P}=L+\sum_{\mathrm i}\boldsymbol\lambda_{\mathrm i}\cdot\mathcal P_{\mathrm i}[\boldsymbol x;\boldsymbol z_g] ,
\end{equation}
stationarity with respect to each free interior node $\boldsymbol x_{\hat{\mathrm i}}$ yields the linear system
\begin{equation}\label{eq:cis-mesh-adjoint}
 \frac{\partial L}{\partial\boldsymbol x_{\hat{\mathrm i}}}
 +\sum_{\mathrm i}\boldsymbol\lambda_{\mathrm i}\cdot\frac{\partial\mathcal P_{\mathrm i}[\boldsymbol x;\boldsymbol z_g]}{\partial\boldsymbol x_{\hat{\mathrm i}}}
 =\boldsymbol 0 ,
\end{equation}
and the resulting total shape derivative takes the form
\begin{equation}\label{eq:cis-mesh-implicit-gradient}
 \frac{\mathrm dJ}{\mathrm d z_j}
 =\frac{\partial L_{\mathcal P}}{\partial z_j}
 =\sum_{\mathrm b}\left[\frac{\partial L}{\partial\boldsymbol x_{\mathrm b}}
  +\sum_{\mathrm i}\boldsymbol\lambda_{\mathrm i}\cdot\frac{\partial\mathcal P_{\mathrm i}[\boldsymbol x;\boldsymbol z_g]}{\partial\boldsymbol x_{\mathrm b}}\right]
  \cdot\frac{\partial\boldsymbol x_{\mathrm b}}{\partial z_j} .
\end{equation}
Provided that the reduced mesh Jacobian $\partial\mathcal P_{\mathrm i}/\partial\boldsymbol x_{\hat{\mathrm i}}$ is nonsingular, Eq.~\eqref{eq:cis-mesh-implicit-gradient} is algebraically equivalent to contracting $\partial L/\partial\boldsymbol x$ along the implicit mesh tangents $\boldsymbol d_j=\partial\boldsymbol x/\partial z_j$ obtained by differentiating Eq.~\eqref{eq:cis-mesh-stationarity}, whereas for an explicit algebraic mapping $\boldsymbol d_j$ follows directly without an auxiliary mesh solve~\cite{zeng2026adjointgsis}.

At fixed reference-element distributions $\boldsymbol{\mathsf f}$ and adjoint multipliers $\boldsymbol\phi$, the directional derivative of $L$ along $\boldsymbol d_j$ retains the geometric dependence of the objective, volume and face quadrature measures, transformed basis gradients $\nabla_{\boldsymbol x}\ell_{ia}$, unit normals, wall reflection operators, and discrete temperature gradients $\nabla_h T_s$ entering Eq.~\eqref{eq:cis-li-exchange}. In implementation, this fixed-state contraction is evaluated either analytically or via centered finite differences of $L$ along $\boldsymbol d_j$ at fixed $(\boldsymbol{\mathsf f},\boldsymbol\phi)$, requiring no additional primal or adjoint iterations. Where a discrete stencil switches across a coordinate perturbation, such as at grazing velocities ($\xi_n=0$), the symmetric average of the one-sided geometric derivatives is supplied to the optimizer.

\subsection{Overall gradient-evaluation and optimization procedure}\label{sec:adjoint-workflow}

Combining mesh deformation, the primal and flow-adjoint solves, and sensitivity evaluation gives the following procedure at each design evaluation:
\begin{enumerate}
 \setlength{\itemsep}{.35em}
 \setlength{\parsep}{0pt}
 \item Given the current design $\boldsymbol z=(\boldsymbol z_g^{\mathsf T},\boldsymbol z_\alpha^{\mathsf T})^{\mathsf T}$ with $\alpha_{ib}\in[0,1]$, update the body-fitted mesh whenever $\boldsymbol z_g$ changes and verify geometric feasibility and element validity.
 \item Solve the primal DG equations in Section~\ref{sec:cis-dg} to obtain the converged distributions and boundary traces, and evaluate the objective $J$ and design constraints.
 \item When gradients are required, solve the discrete flow-adjoint system in Section~\ref{sec:cis-adjoint} for the adjoint multipliers $\boldsymbol\phi$.
 \item Compute the design gradient $\mathrm dJ/\mathrm d\boldsymbol z$ as described in Section~\ref{sec:sensitivity-evaluation}, using Eqs.~\eqref{eq:cis-design-gradient}--\eqref{eq:cis-alpha-sensitivity} for the accommodation coefficients and the mesh-sensitivity contraction along $\boldsymbol d_j$ for the geometric parameters. Repeat the adjoint solve and derivative assembly for any additional flow-dependent scalar constraint; purely geometric constraints require no flow-adjoint solve.
 \item Supply the objective, constraint values, and their gradients to the optimizer to update $\boldsymbol z$, and repeat until the stopping criterion or prescribed design budget is reached.
\end{enumerate}
The outer design updates use a sequential quadratic programming (SQP) optimizer with a damped BFGS Hessian approximation; case-specific parameter bounds, constraints, residual tolerances, and design budgets are specified in Section~\ref{sec:numerical-results}.

\section{Numerical results}\label{sec:numerical-results}

In this section, four numerical examples are presented to assess the accuracy and efficiency of the proposed high-order DG discrete adjoint method and demonstrate its application to shape and accommodation-coefficient optimization in rarefied gas mixtures. All examples consider a He--Xe binary gas mixture, with physical properties taken from Ref.~\cite{li2024kinetic}. First, we consider two planar benchmarks, namely a periodic planar thermal-creep microchannel and a staggered two-solid thermal pump, to evaluate the spatial convergence of the primal flow and adjoint sensitivities and the impact of polynomial order on accuracy and computational cost. Next, three-dimensional shape optimization of the thermal pump is performed to maximize the net mass flow rate. Finally, joint optimization of channel geometry and wall accommodation coefficients is performed for a four-tooth thermal ratchet to enhance mixture separation performance.

Before presenting the individual examples, we briefly summarize the initialization procedure, convergence criteria and computational setup. At the initial design, the primal iterations start from the equilibrium distribution at the reference state, while the adjoint iterations start from zero. During optimization, each trial design is started from the converged primal and adjoint solutions of the preceding accepted design. Primal convergence is monitored by the maximum normalized steady residual over the two species,
\begin{equation}\label{eq:primal-conv-criterion}
 \mathcal{E}_{\mathrm{p}}
 = \max_{s}\frac{\|\boldsymbol r_s(\boldsymbol{\mathsf f},\boldsymbol z)\|}
                {r_{s,\mathrm{ref}}},
\end{equation}
where $\boldsymbol r_s(\boldsymbol{\mathsf f},\boldsymbol z)$ is the steady discrete residual vector of species $s$, $\|\cdot\|$ denotes the discrete velocity- and space-weighted $L_2$ norm, and $r_{s,\mathrm{ref}}$ is the reference equilibrium normalization. Adjoint convergence is monitored by the relative residual of the discrete adjoint linear system $\boldsymbol r'(\boldsymbol\phi)=\boldsymbol 0$. Unless otherwise stated, the primal and adjoint residual tolerances are $10^{-6}$ and $10^{-5}$, respectively. At the outer design level, the SQP optimization terminates when the KKT stationarity and step-size criteria are met or when the prescribed budget of accepted design updates is reached; throughout this section, $k$ denotes the accepted design-update index, with $k=0$ corresponding to the initial design. All timed sensitivity verification and spatial refinement cases in Section~\ref{sec:pump-sensitivity} are executed on a single 32-core Hygon C86 7285 x86\_64 compute node, whereas the optimization studies in Sections~\ref{sec:pump-3d-configuration} and~\ref{sec:han-separation} are performed on an Apple M5 Pro laptop.

\subsection{Sensitivity and spatial accuracy verification}\label{sec:pump-sensitivity}

Throughout this subsection, an equimolar composition ($\chi_{\mathrm{He},0}=0.5$) is used at reference temperature $T_0=300~\mathrm{K}$ and reference pressure $p_0=n_0 k_{\mathrm B}T_0=40~\mathrm{kPa}$. Taking the periodic unit length $L_0=2h=1~\mu\mathrm{m}$ and the molecular mass of He as the reference mass $m_0$ gives species Knudsen numbers of $\Kn_{\mathrm{He}}=0.491$ and $\Kn_{\mathrm{Xe}}=0.0987$. In the fully periodic domains of Sections~\ref{sec:pump-sensitivity} and~\ref{sec:pump-3d-configuration}, the prescribed mean density of each species is enforced through the global mass-inventory constraint in \ref{app:mass-constraint}. Physical space is discretized with $N_{\mathrm{cell}}$ quadrilateral elements using degree-$p$ tensor-product polynomials. For each species, the two-dimensional velocity space is discretized on a $32\times 48$ polar grid using 32 radial Gauss--Legendre nodes and 48 uniform azimuthal angles, truncated at $|\boldsymbol{\xi}|\le 13.5v_0/\sqrt{m_s}$. Since the physical fidelity of the binary-mixture kinetic model has been established in Ref.~\cite{li2024kinetic}, fine-mesh P3 solutions on the same velocity grid serve as the numerical references for the P0--P2 spatial accuracy studies below, and both verification cases adopt the objective $J=-Q_R$, where $Q_R$ is the net mass flow rate across the right periodic boundary.

\subsubsection{Smooth thermal-creep microchannel}\label{sec:smooth-channel-convergence}

\begin{figure}[!htbp]
\centering
\subfloat[Mesh and boundary setup]{\includegraphics[width=.32\textwidth]{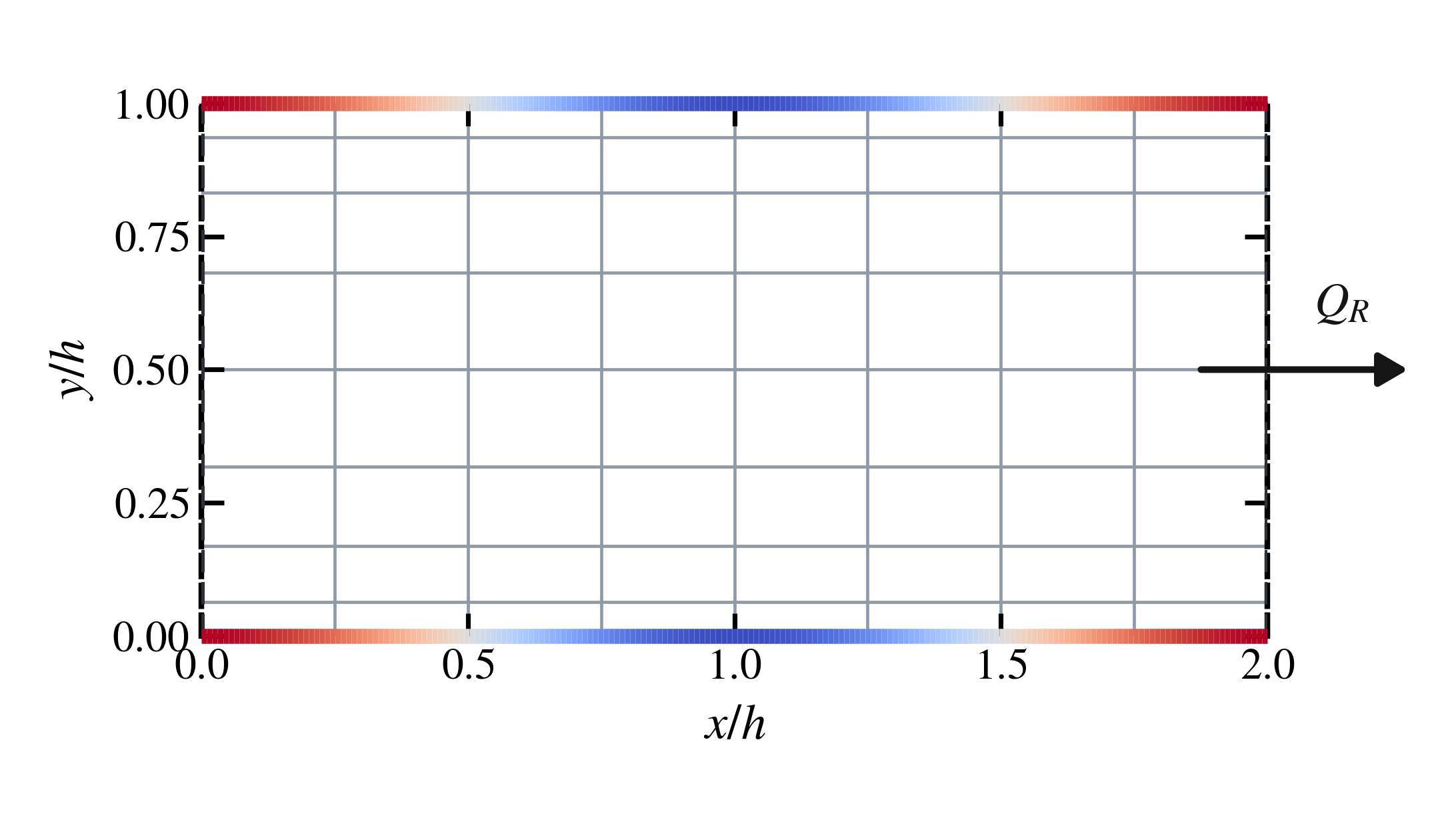}}\hfill
\subfloat[Wall profiles]{\includegraphics[width=.32\textwidth]{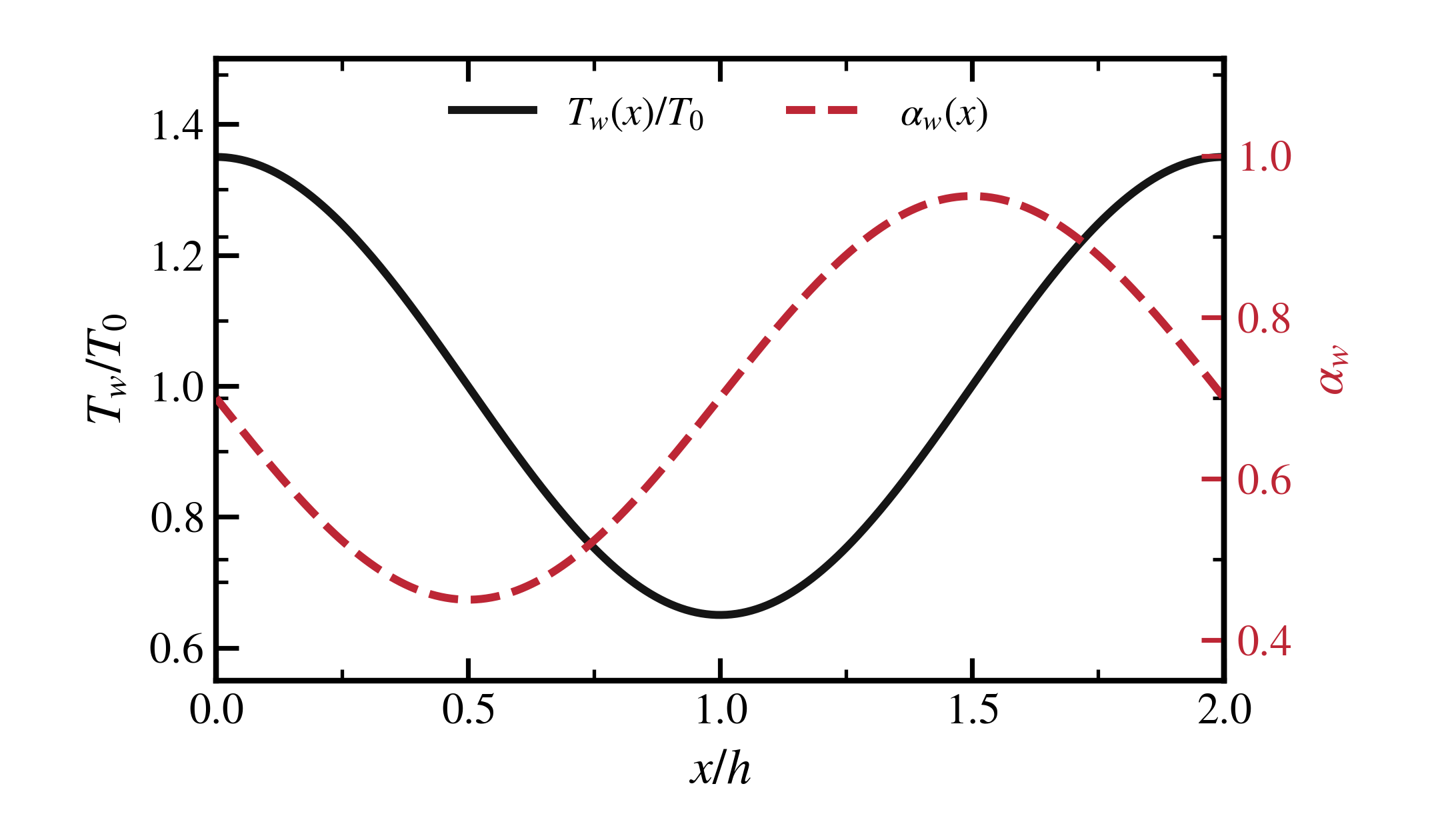}}\hfill
\subfloat[Temperature and streamlines]{\includegraphics[width=.32\textwidth]{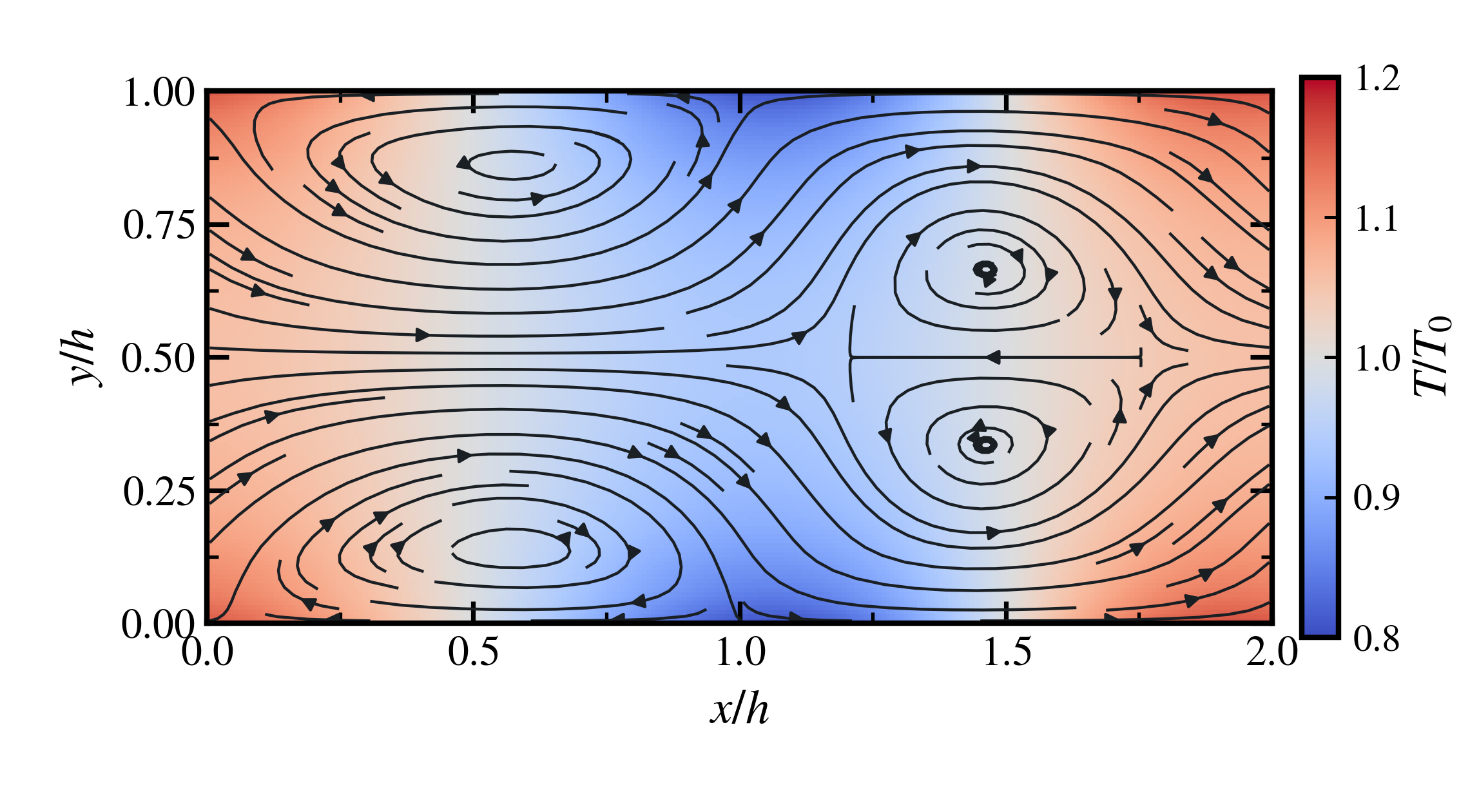}}
\caption{Periodic planar microchannel. (a) Computational mesh ($8\times 8$), where dashed lines mark periodic boundaries, wall colors indicate temperature, and the arrow shows the positive direction of $Q_R$. (b) Streamwise profiles of wall temperature $T_w/T_0$ and accommodation coefficient $\alpha_w$. (c) Baseline mixture temperature $T/T_0$ and streamlines from the $64\times 64$ P3 reference solution.}
\label{fig:smooth-channel-setup}
\end{figure}

Free of geometric corner singularities and featuring smooth streamwise variations in wall temperature and accommodation coefficient, the periodic planar microchannel is well suited for examining the spatial convergence and computational efficiency of the high-order DG discrete adjoint method. Consider the two-dimensional microchannel $\Omega(z_1)=[0,2h]\times[0,H(z_1)]$ shown in Fig.~\ref{fig:smooth-channel-setup}a, with baseline height $H_0=h$, periodic boundary conditions along $x$, and stationary upper and lower walls. As shown in Fig.~\ref{fig:smooth-channel-setup}b, the wall temperature and Maxwell accommodation coefficient vary sinusoidally with a phase shift of $\pi/2$:
\begin{equation}\label{eq:smooth-channel-walls}
 T_w(x)=T_0\bigl[1+0.35\cos(\pi x/h)\bigr],
 \qquad
 \alpha_w(x)=\alpha_0(z_2)-0.25\sin(\pi x/h).
\end{equation}
At the baseline design (Fig.~\ref{fig:smooth-channel-setup}c), two pairs of symmetric recirculation vortices form inside the channel and the net rightward mass flow rate is $Q_R^{\mathrm{ref}}=4.49\times10^{-3}$. Three dimensionless parameters control the channel height $H(z_1)=h(1+0.08z_1)$, mean wall accommodation coefficient $\alpha_0(z_2)=0.7+0.2z_2$, and He mole fraction $\chi_{\mathrm{He}}(z_3)=0.5+0.05z_3$ (varied at fixed total number density $n_0$). The spatial convergence study uses $N_x\times N_y$ ($N_x=N_y$) quadrilateral meshes, doubling the number of elements in each direction upon refinement. The mesh is uniform in $x$ and clustered symmetrically toward the lower and upper walls in $y$ according to
\begin{equation}\label{eq:smooth-channel-stretch}
 \frac{y_j}{H}=\frac{1}{2}\left[1+\frac{\tanh[\beta(2j/N_y-1)]}{\tanh\beta}\right],\qquad j=0,\ldots,N_y,\qquad \beta=1.3.
\end{equation}
The P0, P1, and P2 sequences contain $16\text{--}65{,}536$, $4\text{--}4{,}096$, and $4\text{--}1{,}024$ elements, respectively, and all eighteen computations are converged to a tolerance of $10^{-12}$ in both primal and adjoint residuals. Taking the P3 solution on the $64\times 64$ mesh as the reference, the relative errors in density and design gradient $\boldsymbol g=\mathrm dJ/\mathrm d\boldsymbol z$ are defined as $E_\rho=\|\rho-\rho^{\mathrm{ref}}\|_{L_2}/\|\rho^{\mathrm{ref}}\|_{L_2}$ and $E_{\nabla J}=\|\boldsymbol g-\boldsymbol g^{\mathrm{ref}}\|_2/\|\boldsymbol g^{\mathrm{ref}}\|_2$, where the density error in this case is integrated over the entire physical domain $\Omega$.

\begin{figure}[!htbp]
\centering
\subfloat[Density error versus element count]{\includegraphics[width=.46\textwidth]{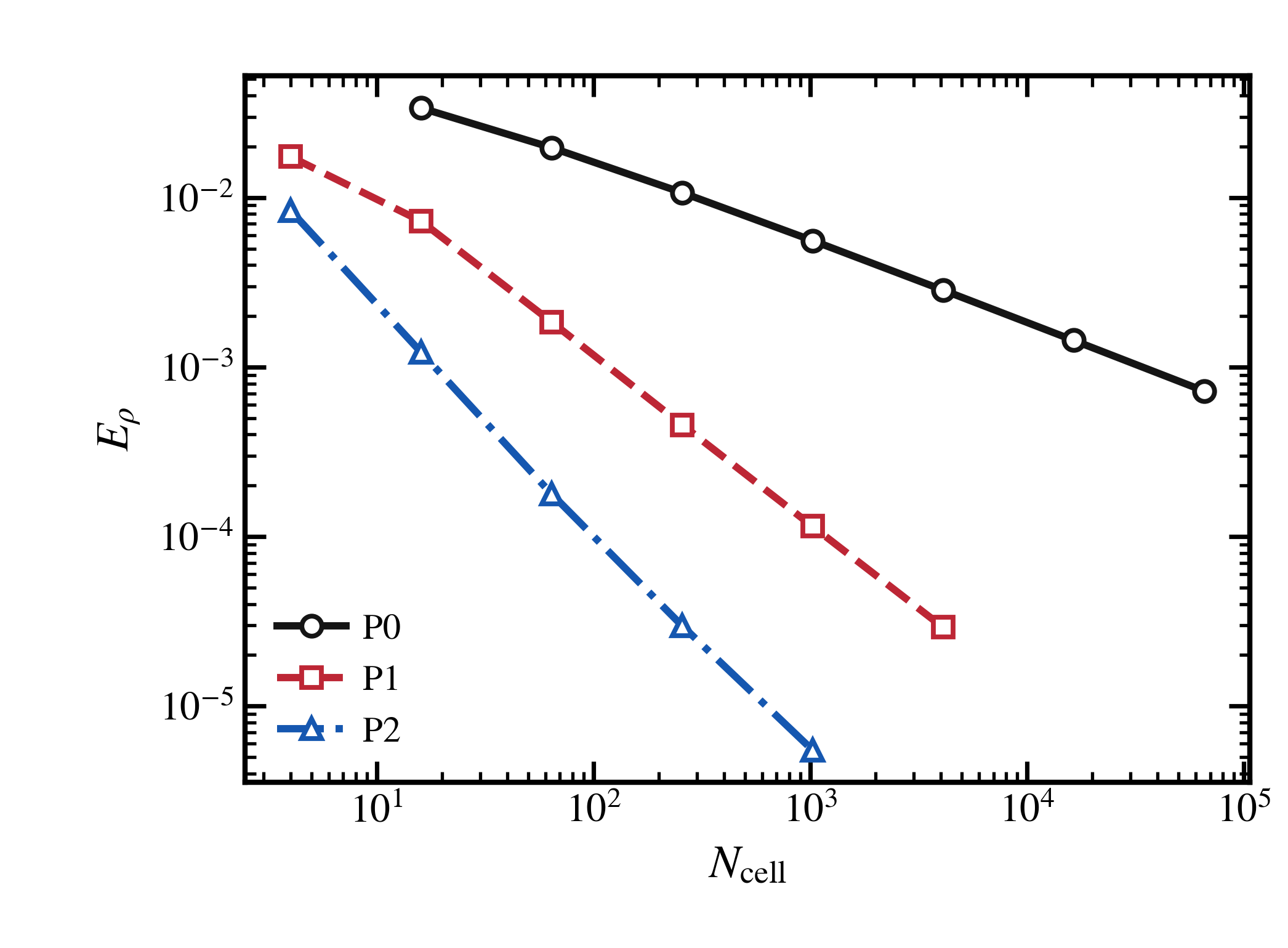}}\;
\subfloat[Density error versus primal wall time]{\includegraphics[width=.46\textwidth]{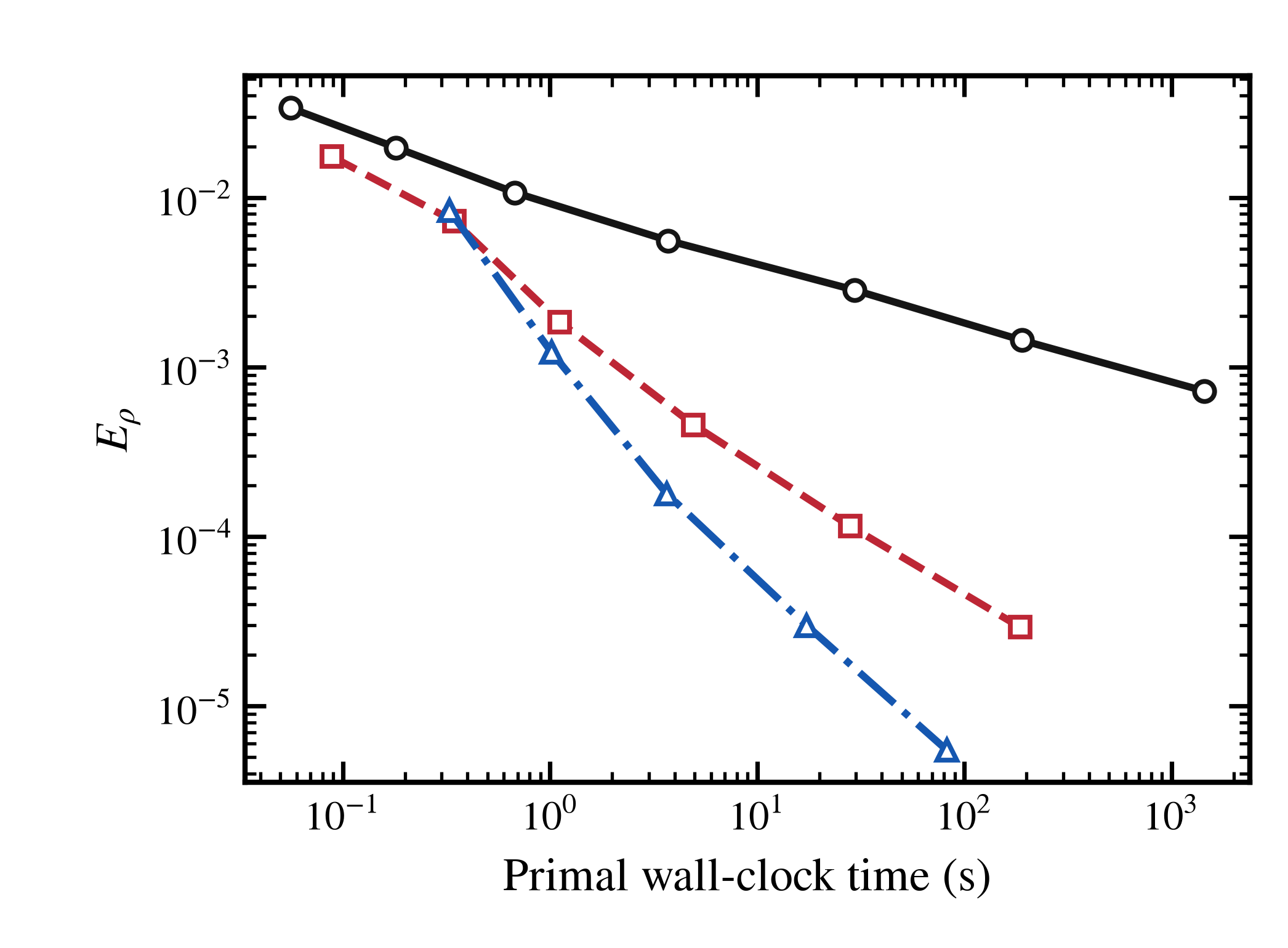}}\\[.5em]
\subfloat[Gradient error versus element count]{\includegraphics[width=.46\textwidth]{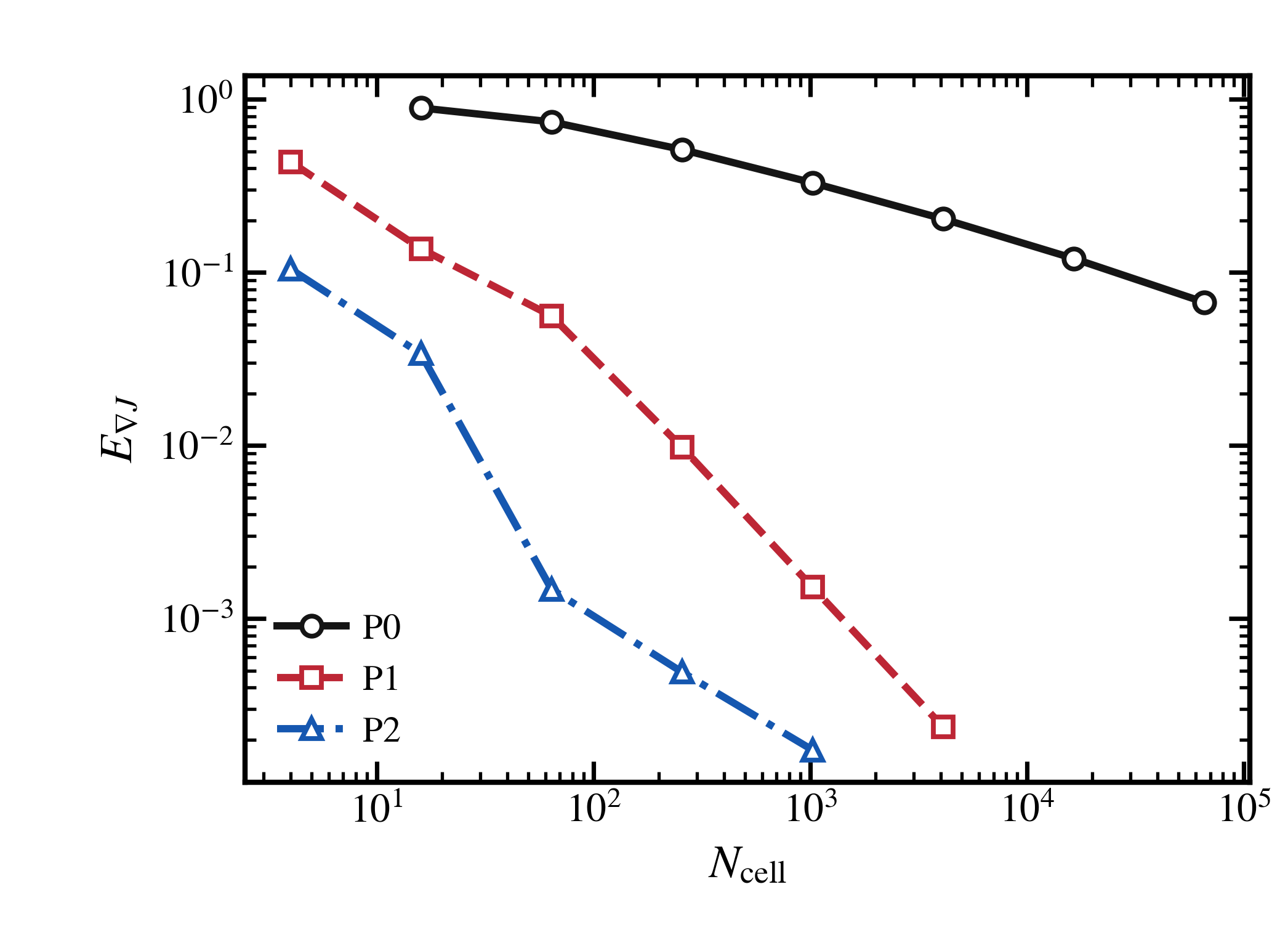}}\;
\subfloat[Gradient error versus adjoint wall time]{\includegraphics[width=.46\textwidth]{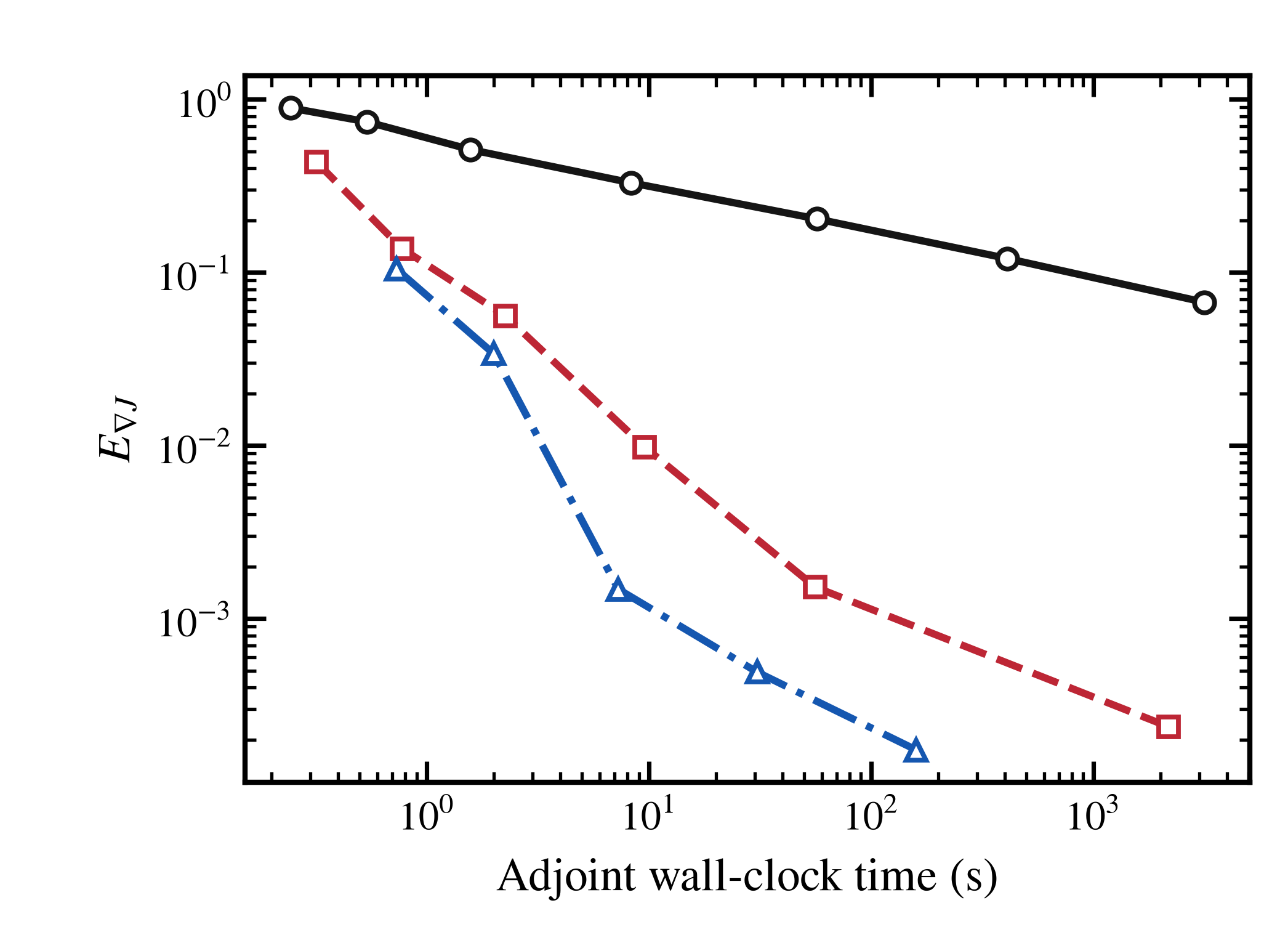}}
\caption{Comparison of primal density error $E_\rho$ (top) and discrete-adjoint gradient error $E_{\nabla J}$ (bottom) across polynomial degrees P0--P2 for the planar thermal-creep microchannel, plotted against the element count $N_{\mathrm{cell}}$ (left) and wall-clock time (right). Errors are evaluated against the $64\times 64$ P3 reference solution; the adjoint wall-clock time in (d) includes both the adjoint solve and gradient assembly.}
\label{fig:smooth-channel-convergence}
\end{figure}

Figures~\ref{fig:smooth-channel-convergence}a and~\ref{fig:smooth-channel-convergence}c compare the decay of the density and design-gradient errors with element count across polynomial degrees. Using $N_{\mathrm{cell}}^{-1/2}$ as the characteristic mesh size, log--log linear fits over all meshes with $N_x=N_y\ge 4$ yield observed density convergence orders of 0.93, 1.99, and 2.60 for P0, P1, and P2, and observed design-gradient orders of 0.63, 2.36, and 2.44, respectively. Although P1 and P2 exhibit comparable overall gradient slopes, their accuracy gap on the same mesh is substantial: on the $32\times 32$ mesh, P2 achieves $E_{\nabla J}=1.74\times10^{-4}$, nearly an order of magnitude lower than P1 ($1.52\times10^{-3}$), and P2 on the $8\times 8$ mesh ($1.48\times10^{-3}$) already matches P1 on the $32\times 32$ mesh.

Figures~\ref{fig:smooth-channel-convergence}b and~\ref{fig:smooth-channel-convergence}d further compare the primal and adjoint computational costs. For the density error (Fig.~\ref{fig:smooth-channel-convergence}b), at a comparable error of order $10^{-3}$, P0 requires 65,536 elements ($E_\rho=7.23\times10^{-4}$, about $1.44\times10^3$~s), whereas P2 attains $E_\rho=1.23\times10^{-3}$ on just 16 elements (about $1.0$~s), giving a primal time ratio of approximately 1,400 between these two points. Under the stricter error tolerance $E_\rho\le 5\times10^{-5}$, P2 (256 elements) still reduces the primal solve time by roughly an order of magnitude compared with P1 (4,096 elements). Similar savings are observed in the adjoint evaluation (Fig.~\ref{fig:smooth-channel-convergence}d): to achieve $E_{\nabla J}\le 2.5\times10^{-4}$, P2 (1,024 elements) attains a 13.7-fold speedup over P1 (4,096 elements) in the adjoint-and-gradient evaluation stage. Including the primal solve, the total time for a three-parameter gradient evaluation is reduced by a factor of 9.8. At comparable adjoint runtimes, P2 lowers the gradient error by nearly three orders of magnitude relative to P0.

\subsubsection{Staggered thermal pump: multi-parameter verification and engineering efficiency}\label{sec:staggered-pump-verification}

\begin{figure}[!htbp]
\centering
\subfloat[Periodic array\label{fig:thermal-pump-array}]{\parbox[b][.18\textwidth][t]{.31\textwidth}{\vspace{0pt}\centering\includegraphics[height=.153\textwidth]{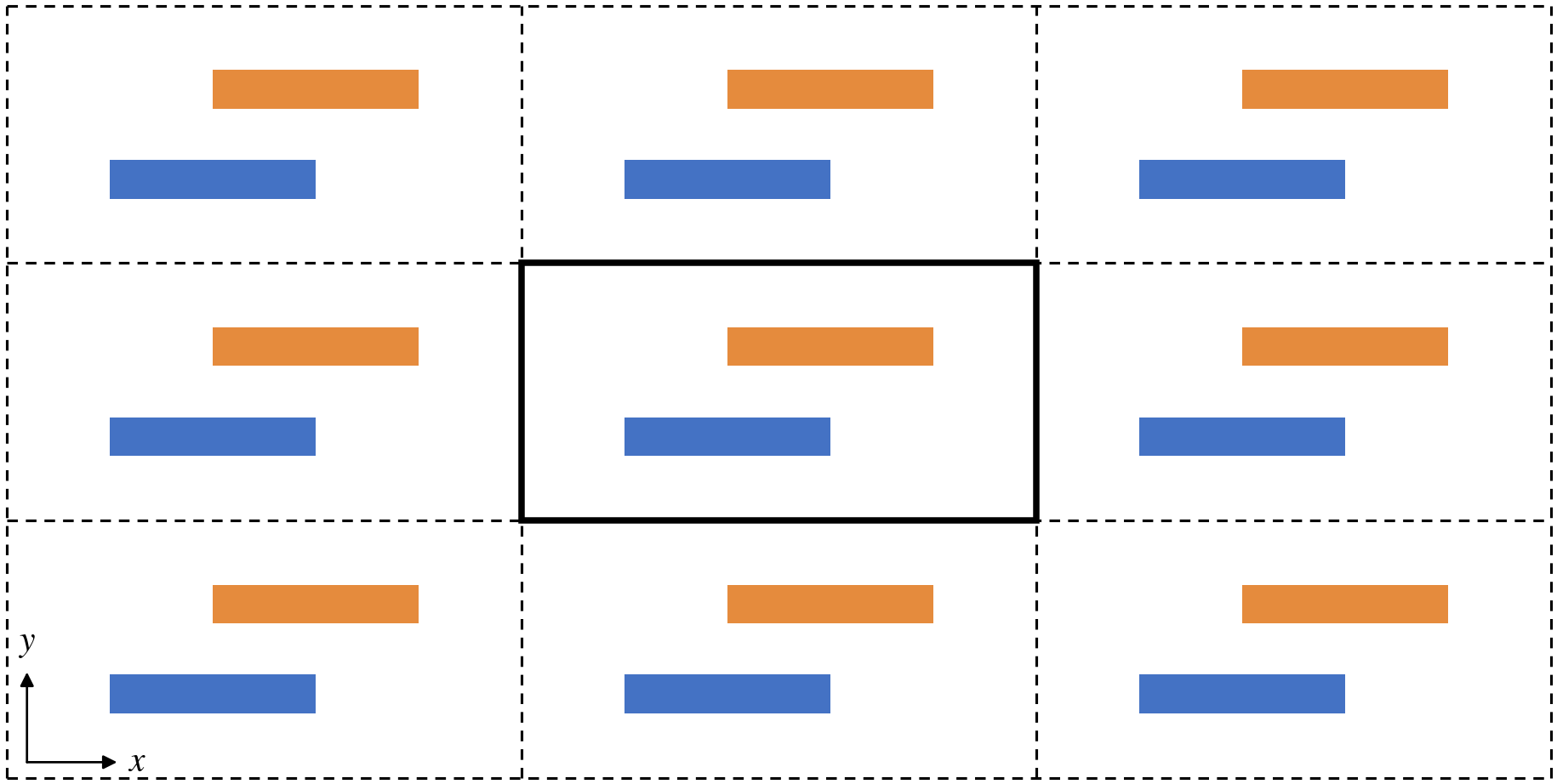}}}\hfill
\subfloat[Initial unit\label{fig:thermal-pump-unit}]{\parbox[b][.18\textwidth][t]{.31\textwidth}{\vspace{0pt}\centering\includegraphics[height=.153\textwidth]{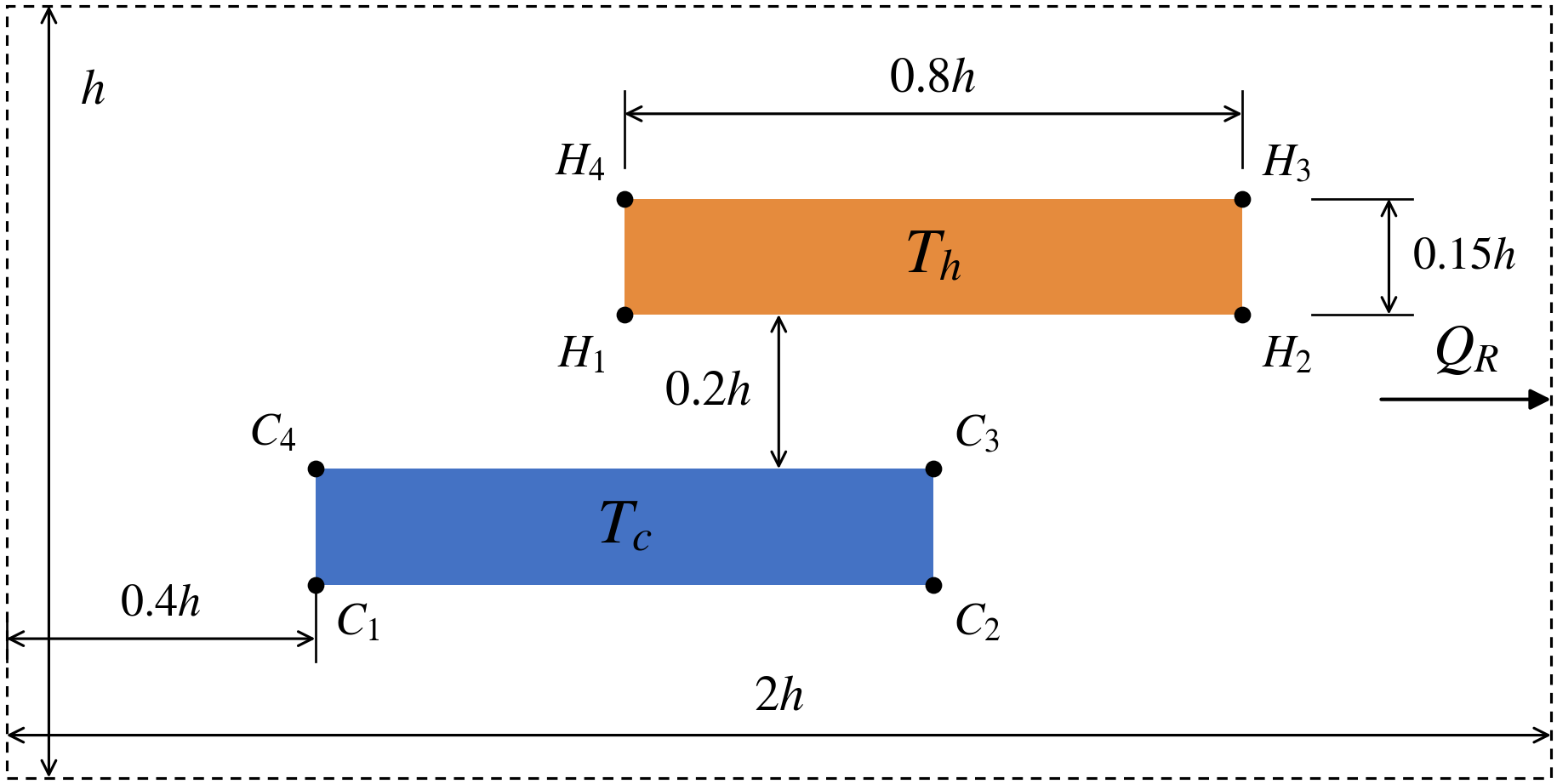}}}\hfill
\subfloat[Physical mesh]{\parbox[b][.18\textwidth][t]{.35\textwidth}{\vspace{0pt}\centering\includegraphics[height=.18\textwidth]{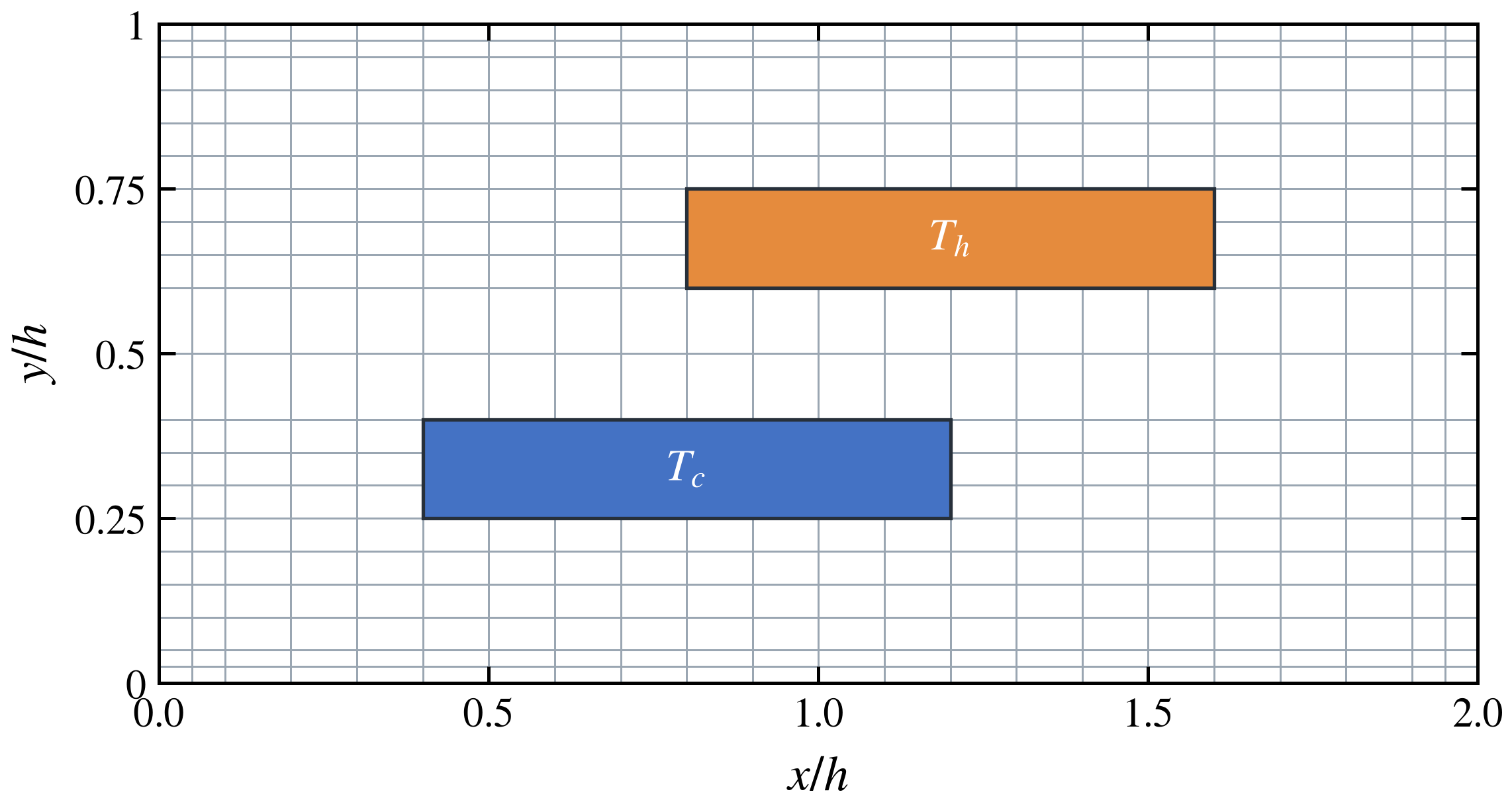}}}
\caption{Periodic geometry and baseline mesh of the two-dimensional thermal pump. Blue and orange denote the cold and hot solids, respectively. The thick outline identifies one unit, and dashed lines indicate the periodic boundaries.}
\label{fig:thermal-pump-2d-setup}
\end{figure}

Multi-parameter discrete adjoint sensitivities are next verified on a body-fitted deforming mesh with sharp corners to evaluate the accuracy--cost trade-off across polynomial degrees in complex geometry. The test case is a two-dimensional periodic thermal pump composed of staggered cold and hot rectangular solids (Fig.~\ref{fig:thermal-pump-2d-setup}), which also serves as the planar prototype for the three-dimensional pump in Section~\ref{sec:pump-3d-configuration}. One periodic unit occupies $[0,2h]\times[0,h]$, with the cold and hot solids initially placed at $[0.4h,1.2h]\times[0.25h,0.4h]$ and $[0.8h,1.6h]\times[0.6h,0.75h]$ at fixed temperatures $T_c=0.5T_0$ and $T_h=1.5T_0$. The lower surface of the hot solid is assigned an adjustable Maxwell accommodation coefficient $\alpha_{\mathrm{hb}}$ around $\alpha_0=0.8$, while all remaining solid surfaces are fully diffuse ($\alpha=1$). Fixing the area of each solid at $0.12h^2$ leaves 14 independent shape displacements $z_1,\ldots,z_{14}$ normalized by $0.04h$ from the 16 vertex coordinates. Specifically, the $y$-coordinates of $H_4$ and $C_1$ (Fig.~\ref{fig:thermal-pump-2d-setup}b) are eliminated analytically to preserve the individual solid areas; augmenting these with $z_{15}=(\alpha_{\mathrm{hb}}-\alpha_0)/0.2$ and $z_{16}=(\chi_{\mathrm{He}}-\chi_{\mathrm{He},0})/0.05$ (at fixed $n_0$) yields a 16-dimensional parameter vector. Sensitivity verification is performed on 392 P2 elements (Fig.~\ref{fig:thermal-pump-2d-setup}c), where a single primal solve takes $19.9$~s and the subsequent full 16-dimensional adjoint-and-gradient evaluation requires an additional $31.6$~s ($1.59$ times a primal solve). The spatial accuracy study takes a 5,082-element P3 solution ($Q_R^{\mathrm{ref}}=2.99\times10^{-2}$) as the reference.

\begin{figure}[!htbp]
\centering
\subfloat[Parameter sensitivities]{\includegraphics[width=.45\textwidth]{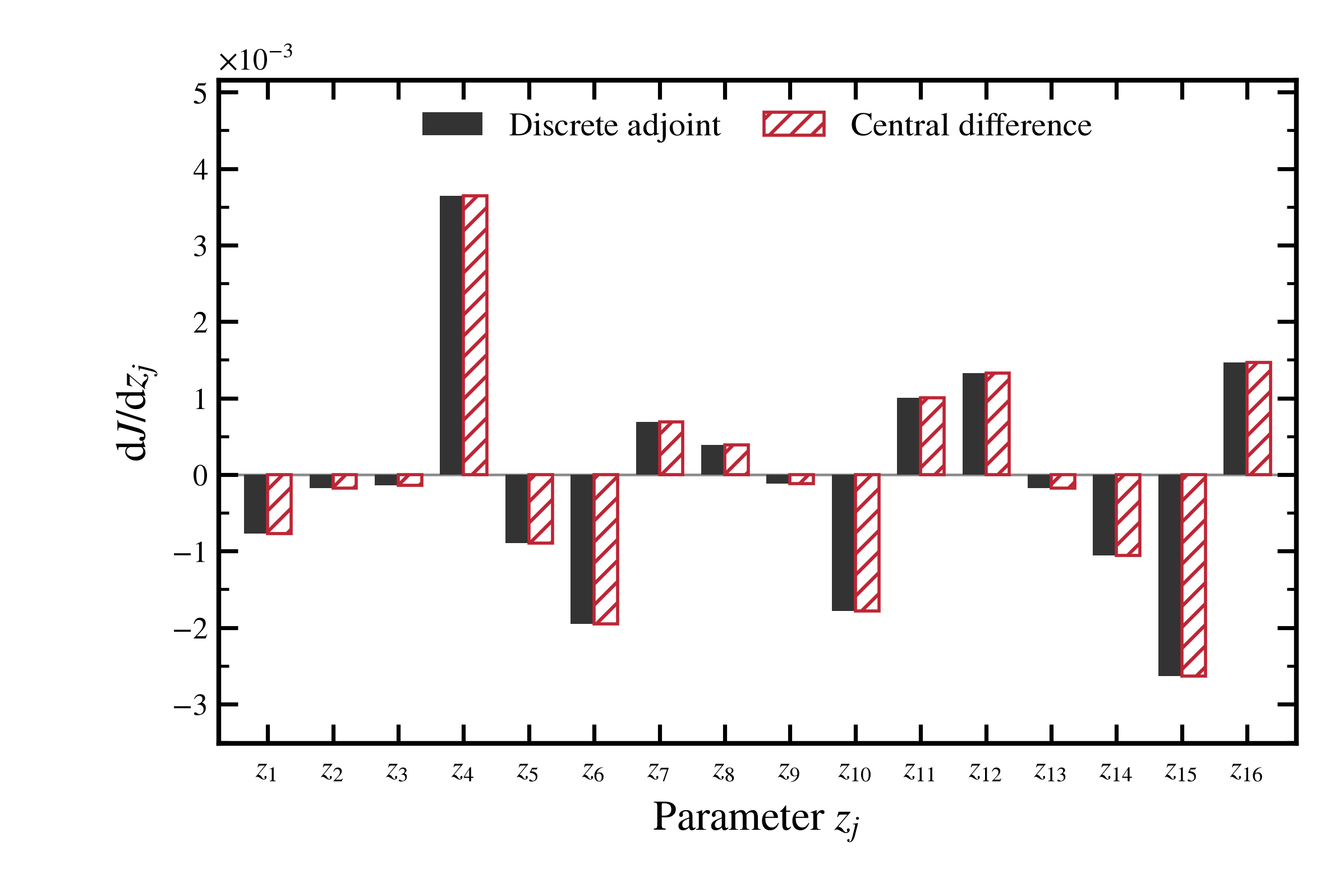}}\;
\subfloat[Effect of perturbation step size]{\includegraphics[width=.45\textwidth]{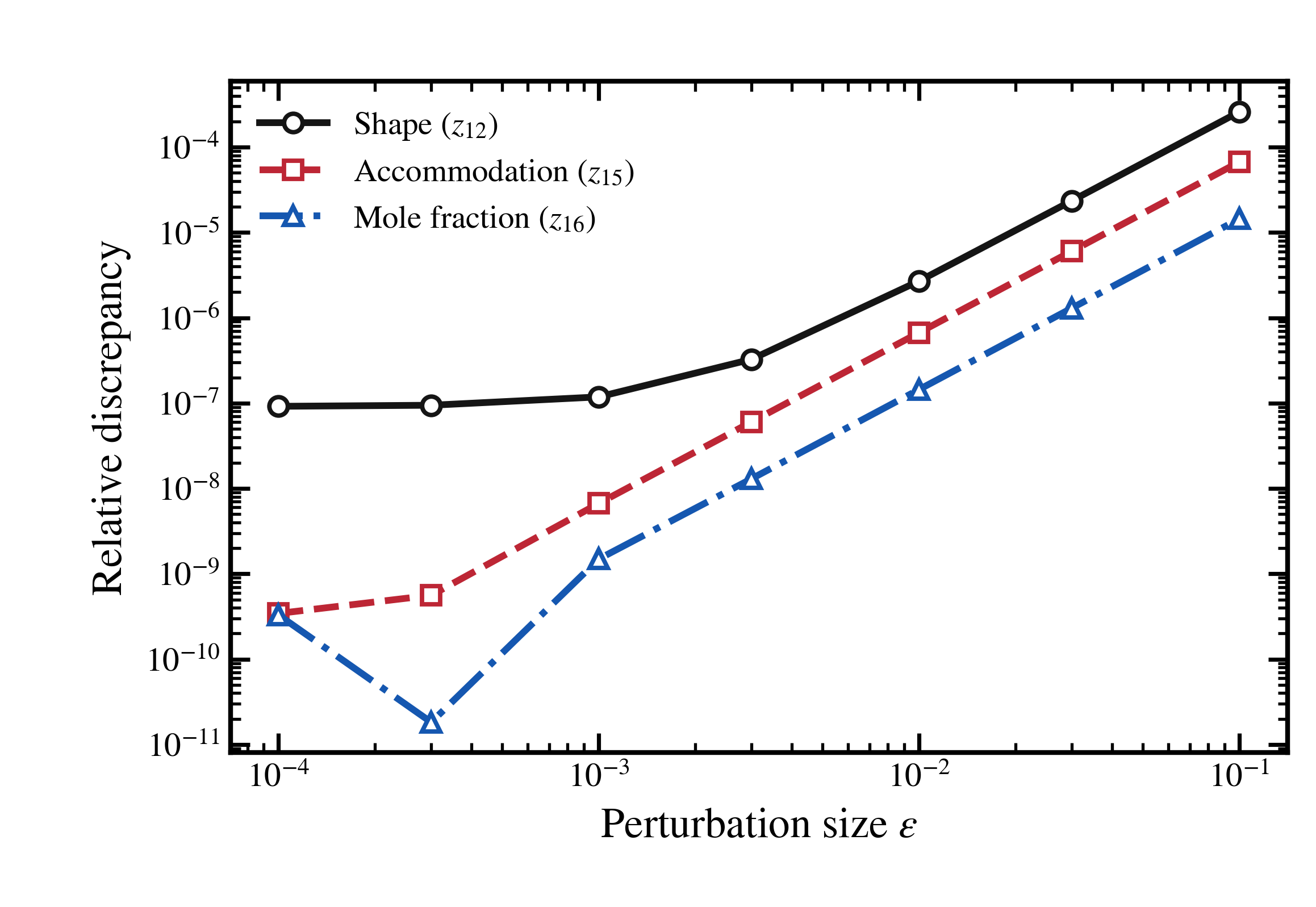}}
\caption{Sensitivity verification for $J=-Q_R$ across the fourteen shape variables ($z_1$--$z_{14}$), the hot-wall accommodation variable ($z_{15}$), and the He mole-fraction variable ($z_{16}$). (a) Adjoint and centered finite-difference sensitivities at $\varepsilon=10^{-3}$. (b) Relative discrepancy versus perturbation step size $\varepsilon\in[10^{-4},10^{-1}]$ for $z_{12}$, $z_{15}$, and $z_{16}$.}
\label{fig:pump-sensitivity}
\end{figure}

On the 392-element P2 mesh, each component $g_j=\mathrm dJ/\mathrm dz_j$ of the discrete adjoint gradient is verified against central finite differences on the same spatial and velocity grids,
\begin{equation}\label{eq:pump-centered-fd}
 g_{j,\mathrm{FD}}^{c}(\varepsilon)
 =\frac{J(\boldsymbol z+\varepsilon\boldsymbol e_j)
       -J(\boldsymbol z-\varepsilon\boldsymbol e_j)}{2\varepsilon},
\end{equation}
where $\varepsilon$ is the perturbation step size and $\boldsymbol e_j$ is the $j$th unit vector, with both primal and adjoint residual tolerances reduced to $10^{-13}$ to suppress iteration error under small perturbations. At $\varepsilon=10^{-3}$ (Fig.~\ref{fig:pump-sensitivity}a), the 16-dimensional adjoint and finite-difference gradients agree to within $1.50\times10^{-6}$ in relative $L_2$ norm, with a maximum componentwise relative discrepancy of $3.88\times10^{-5}$ for $z_2$. Figure~\ref{fig:pump-sensitivity}b examines the step-size dependence over $10^{-4}\le\varepsilon\le 10^{-1}$ for a representative shape parameter $z_{12}$, the hot-wall accommodation parameter $z_{15}$, and the He mole-fraction parameter $z_{16}$. Over the intermediate range of perturbation sizes, the discrepancies exhibit the expected second-order trend. At smaller step sizes, the discrepancy for $z_{12}$ levels off near $10^{-7}$, whereas that for $z_{16}$ rebounds slightly at the smallest step tested, as iteration and roundoff errors begin to dominate.

\begin{figure}[!htbp]
\centering
\subfloat[Temperature and streamlines]{\includegraphics[width=.48\textwidth]{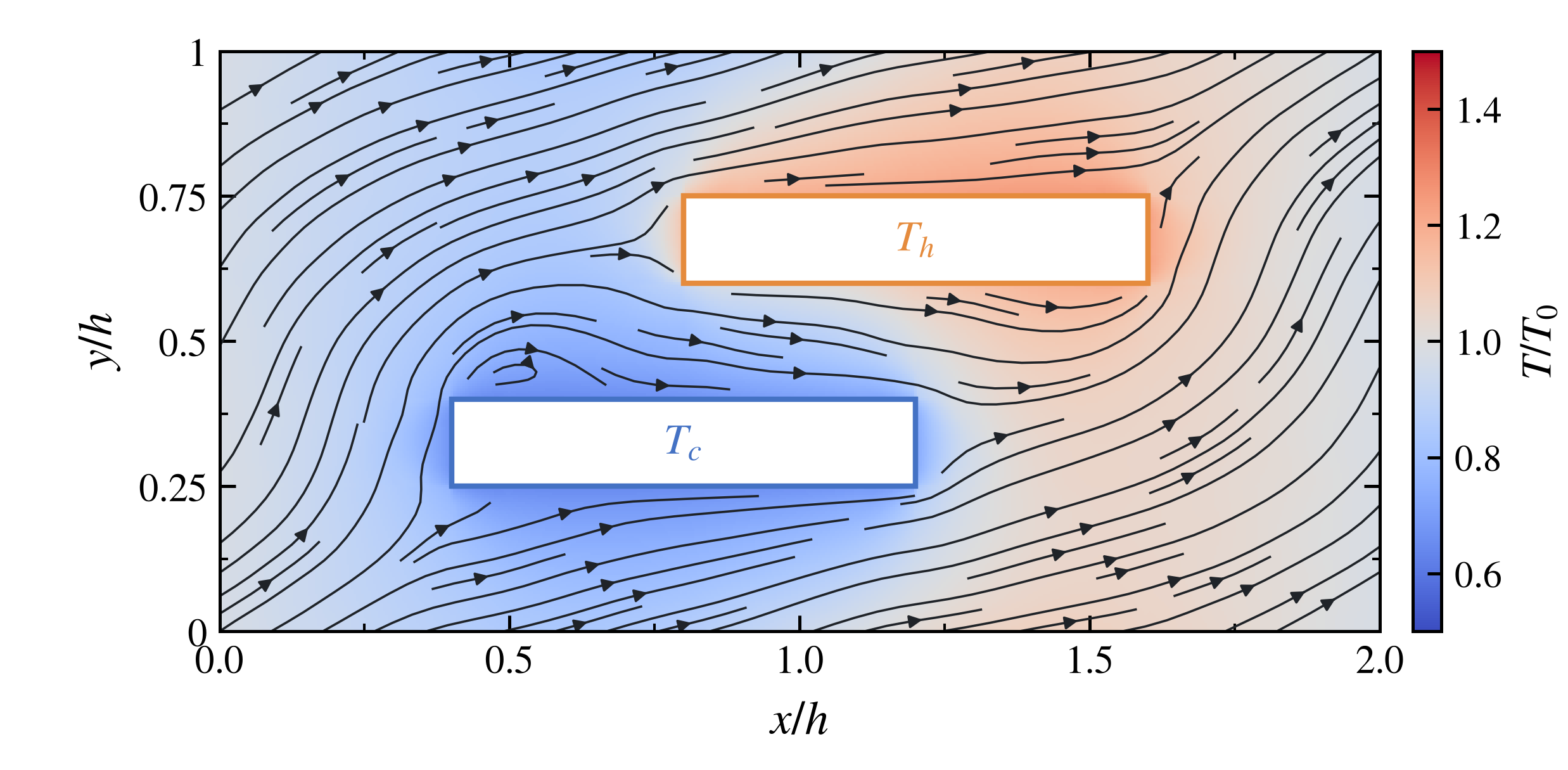}}\;
\subfloat[Density]{\includegraphics[width=.48\textwidth]{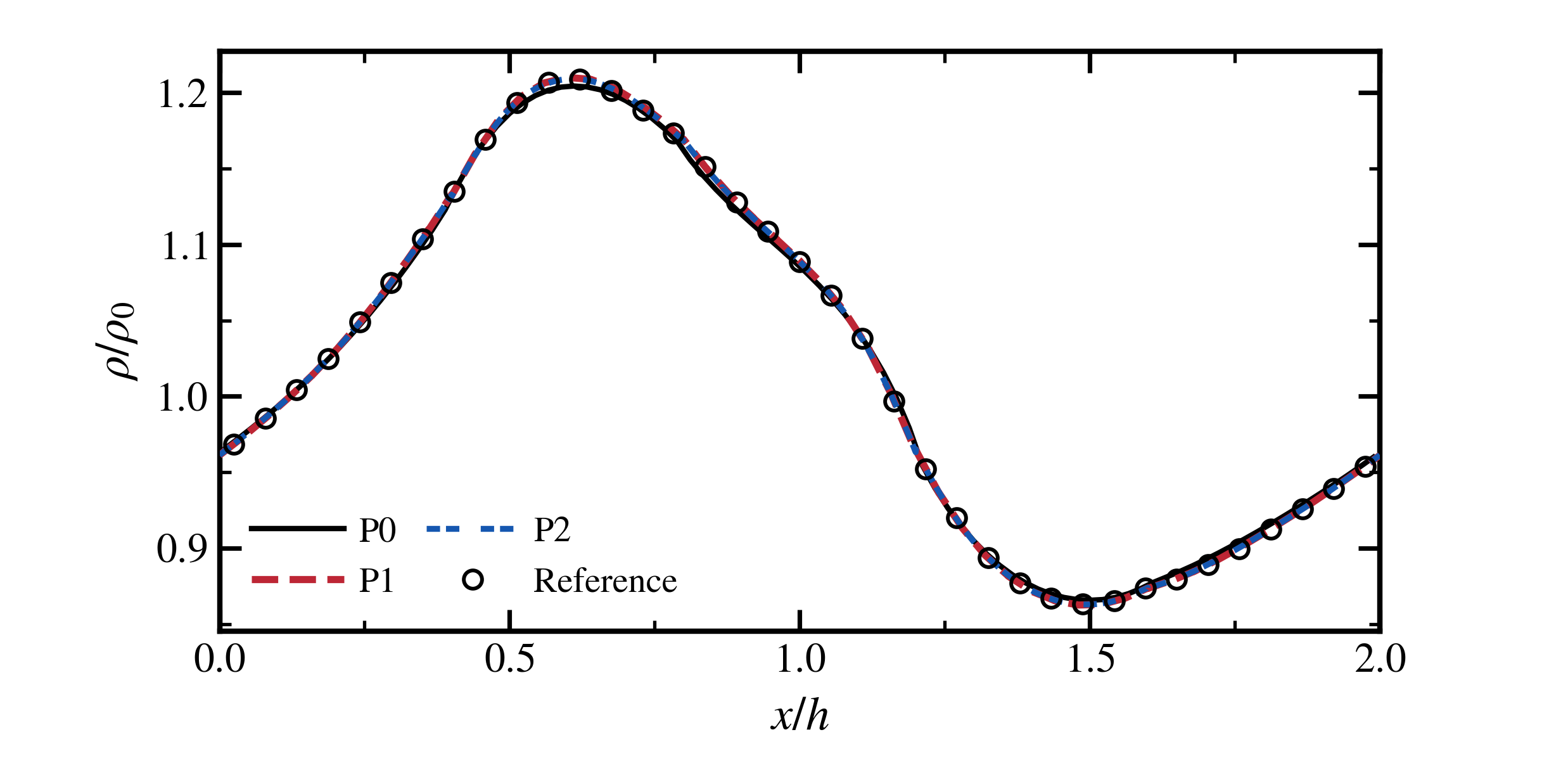}}\\[.5em]
\subfloat[Streamwise velocity]{\includegraphics[width=.48\textwidth]{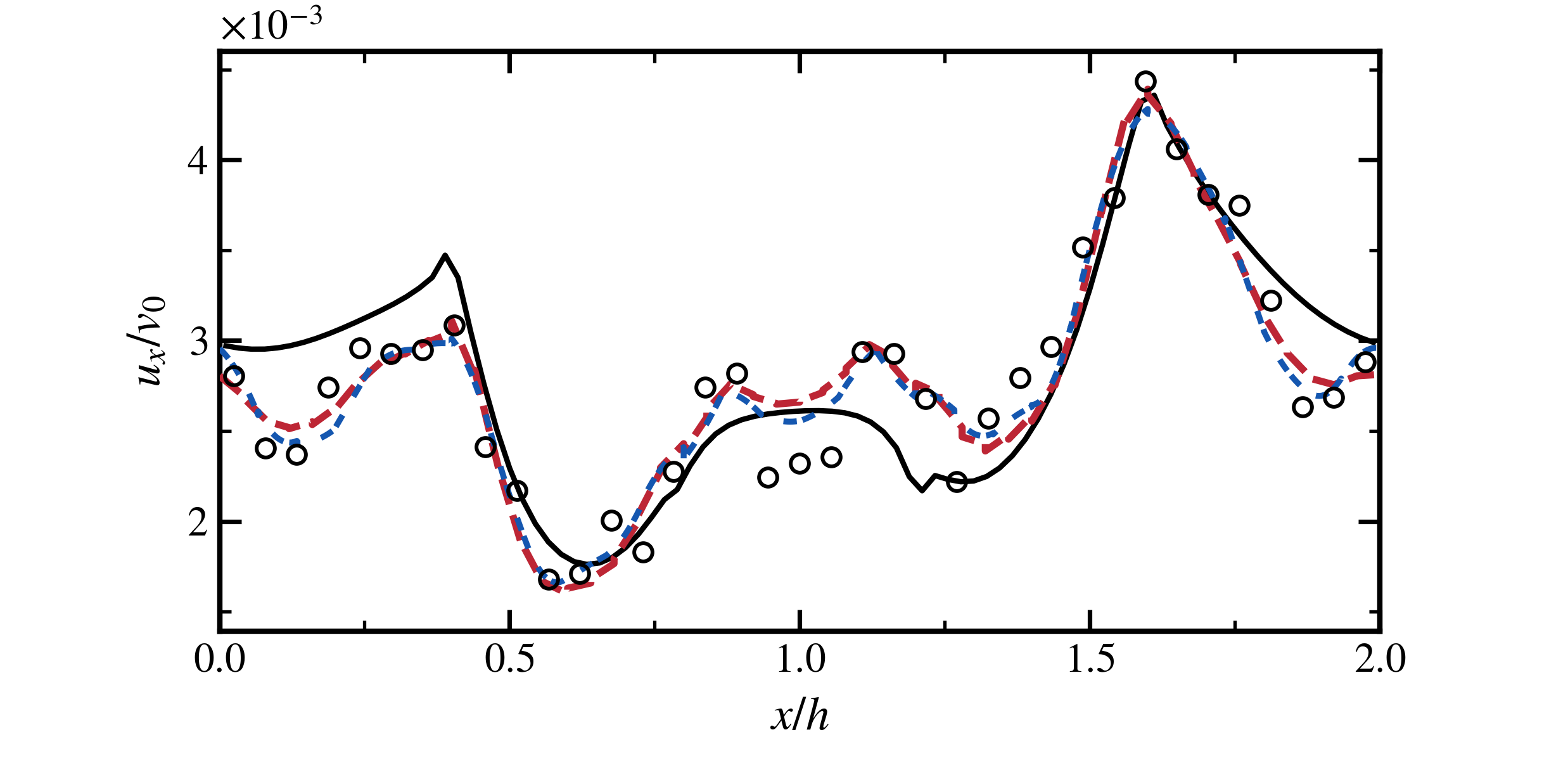}}\;
\subfloat[Temperature]{\includegraphics[width=.48\textwidth]{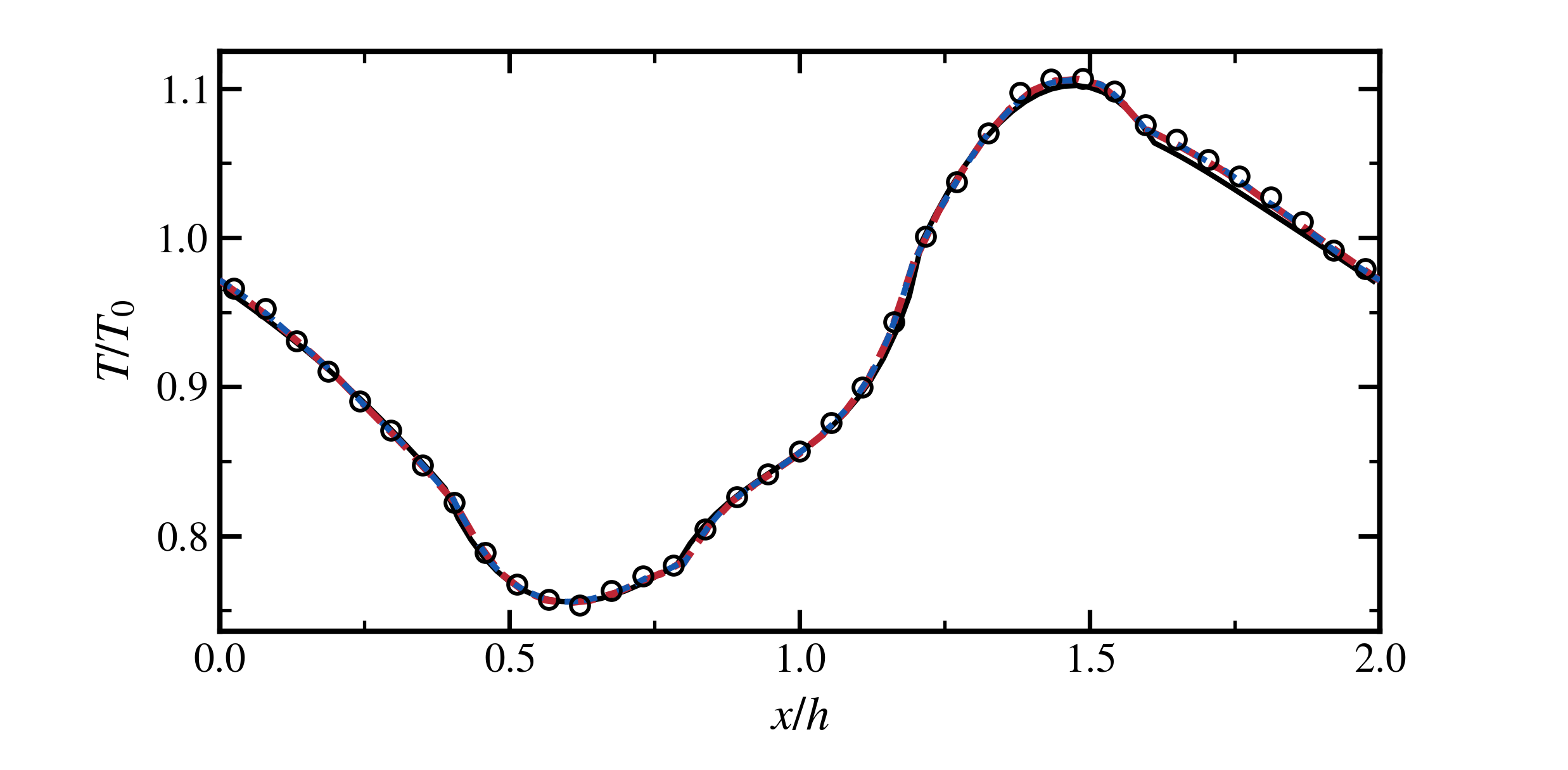}}
\caption{(a) Baseline mixture temperature and streamlines. (b--d) Mixture profiles along $y/h=0.5$ for P0 (3,402 elements), P1 (1,050 elements), and P2 (378 elements), compared against the 5,082-element P3 reference.}
\label{fig:pump-centerline-profiles}
\end{figure}

The effect of spatial discretization order on flow and sensitivity accuracy is next examined, evaluating the relative density error $E_\rho$ along the horizontal centerline $y=h/2$ ($0\le x\le 2h$). Figure~\ref{fig:pump-centerline-profiles} displays the baseline mixture temperature field and streamlines and compares centerline profiles of density, streamwise velocity, and temperature for P0 (3,402 elements), P1 (1,050 elements), and P2 (378 elements) against the 5,082-element P3 reference. Under the fixed 48-angle velocity discretization, the reference velocity exhibits localized undulations emanating from the sharp solid corners, consistent with the ray effect~\cite{zhu2020rayeffect}. Both P1 and P2 closely reproduce this reference profile. In contrast, numerical dissipation in P0 smears out the velocity variations in the gap, underpredicting the streamwise velocity by 19.5\% at $x/h=1.2$. Compared with 3,402-element P0, 378-element P2 reduces $E_\rho$ by a factor of 6.6; compared with 1,050-element P1, P2 achieves higher flow accuracy while completing the full gradient evaluation 2.2 times faster.

\begin{figure}[!htbp]
\centering
\subfloat[Density error versus element count]{\includegraphics[width=.46\textwidth]{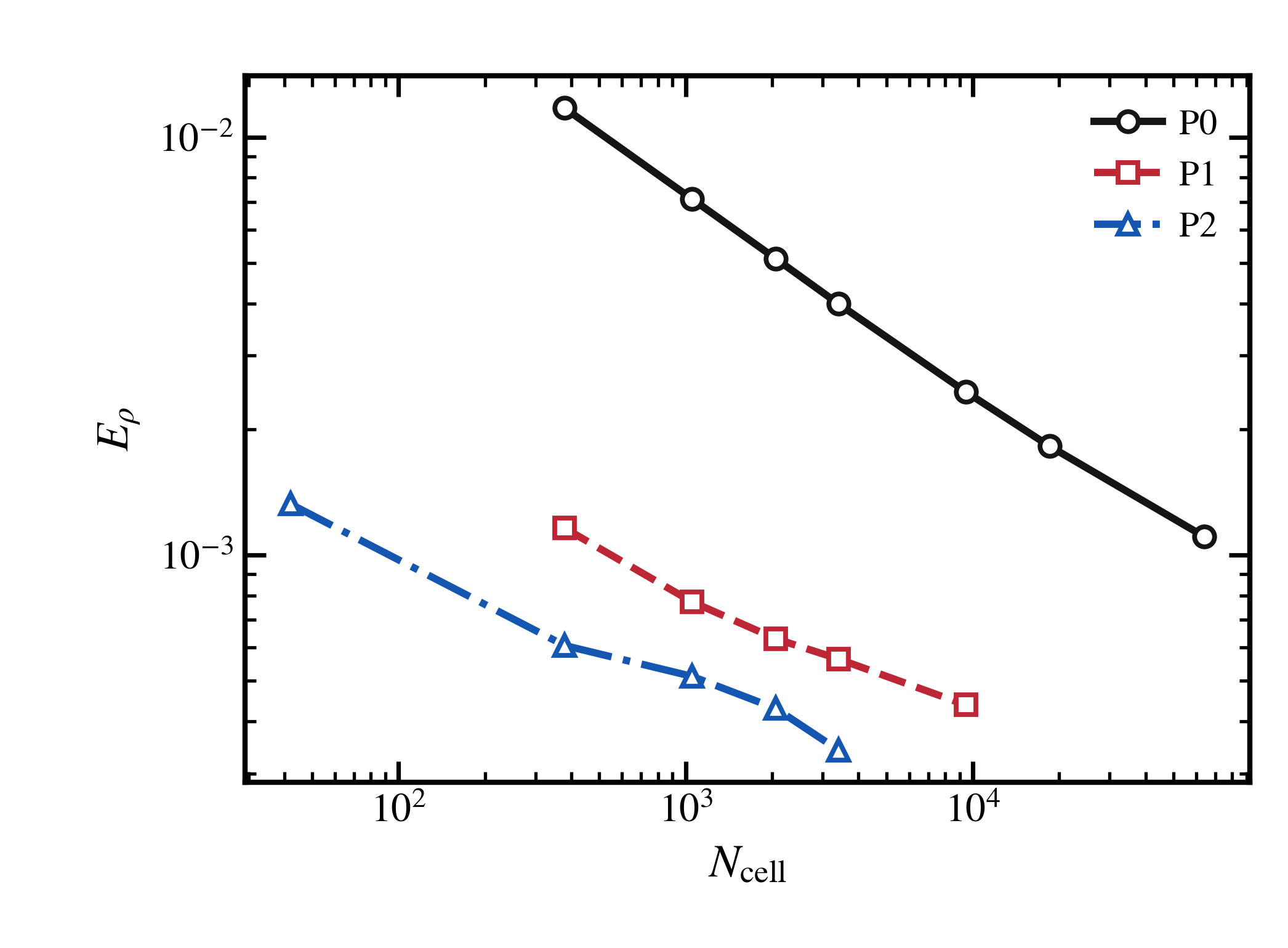}}\;
\subfloat[Density error versus primal wall time]{\includegraphics[width=.46\textwidth]{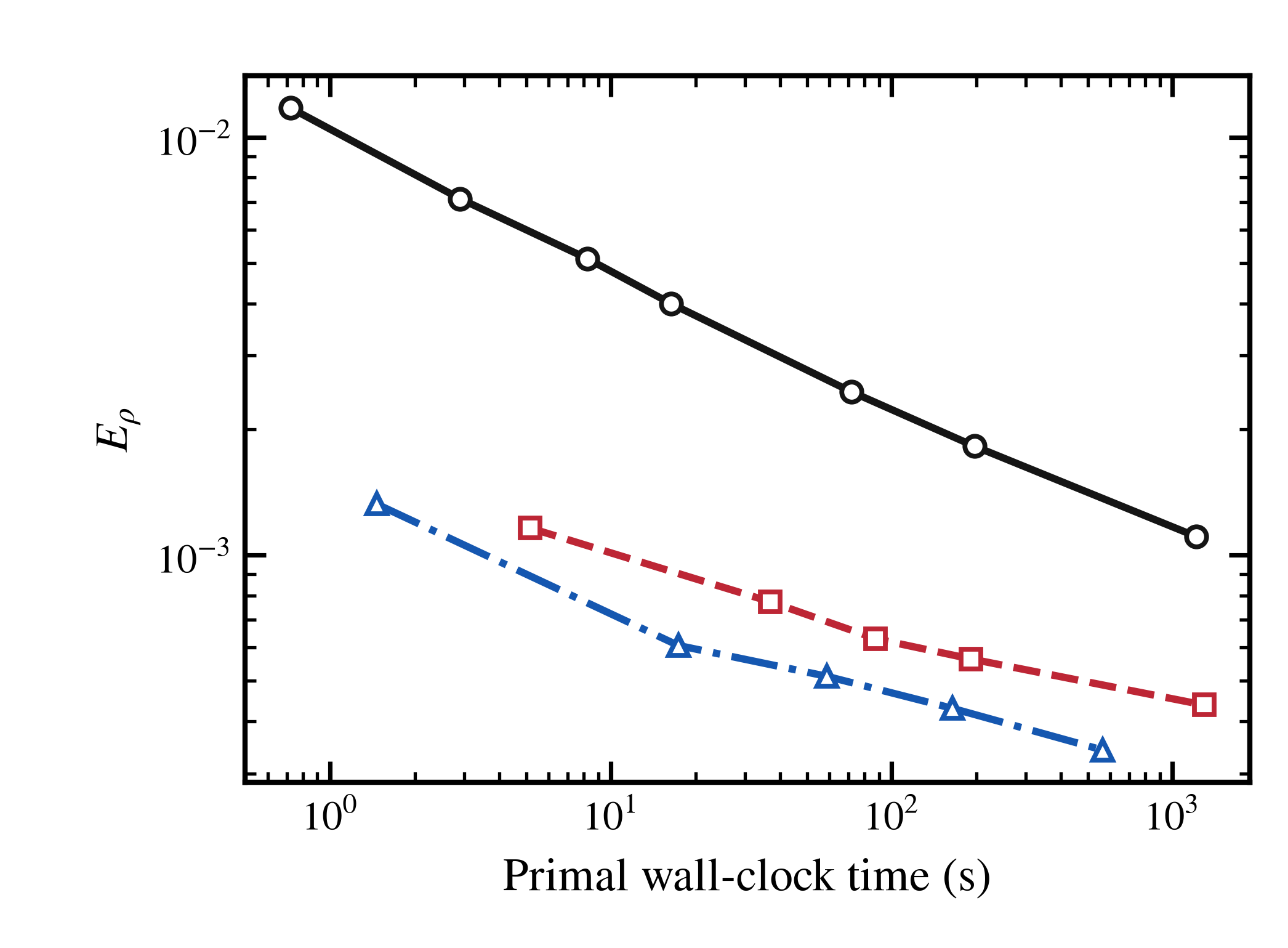}}\\[.5em]
\subfloat[Sensitivity error versus element count]{\includegraphics[width=.46\textwidth]{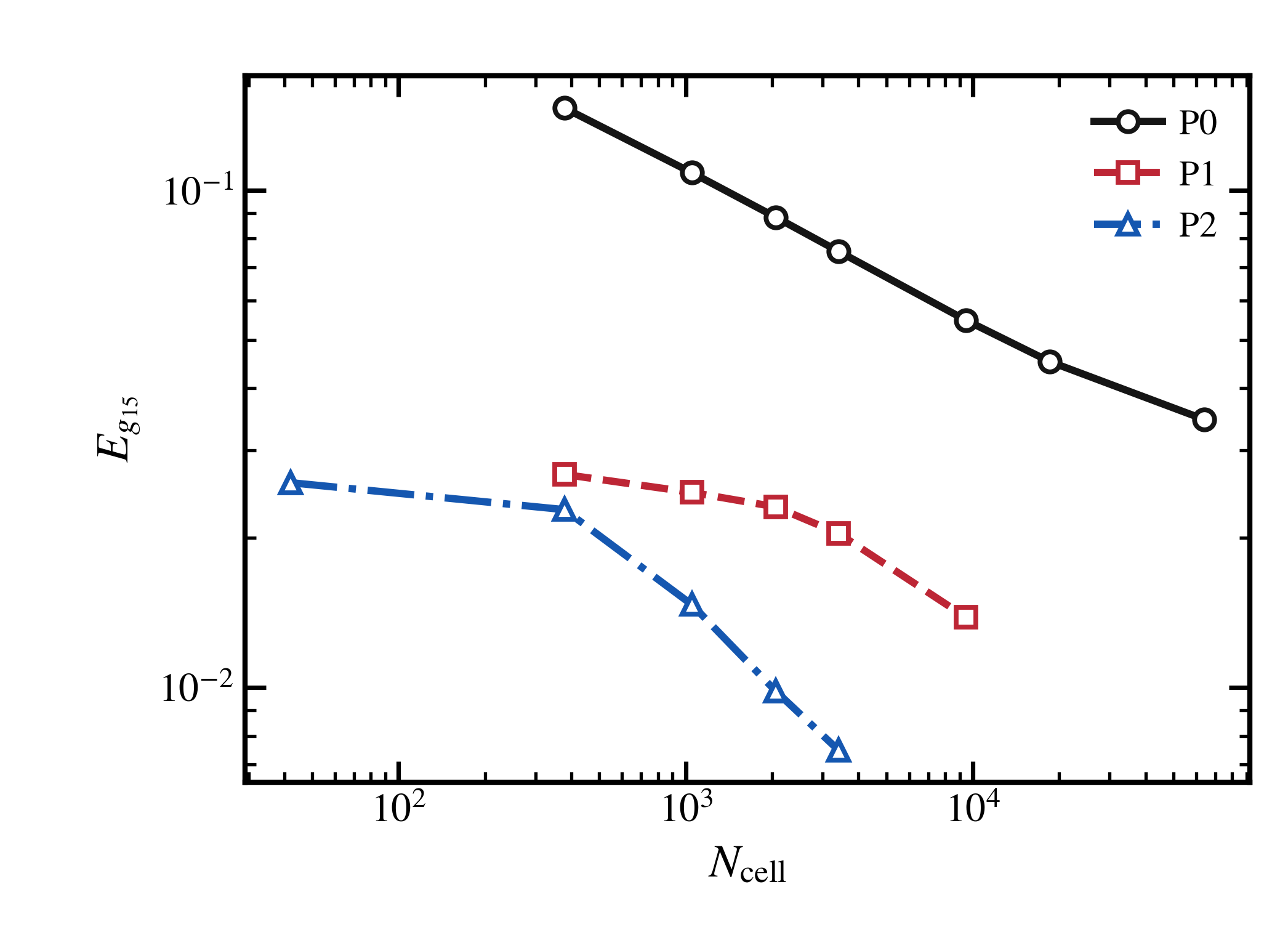}}\;
\subfloat[Sensitivity error versus adjoint wall time]{\includegraphics[width=.46\textwidth]{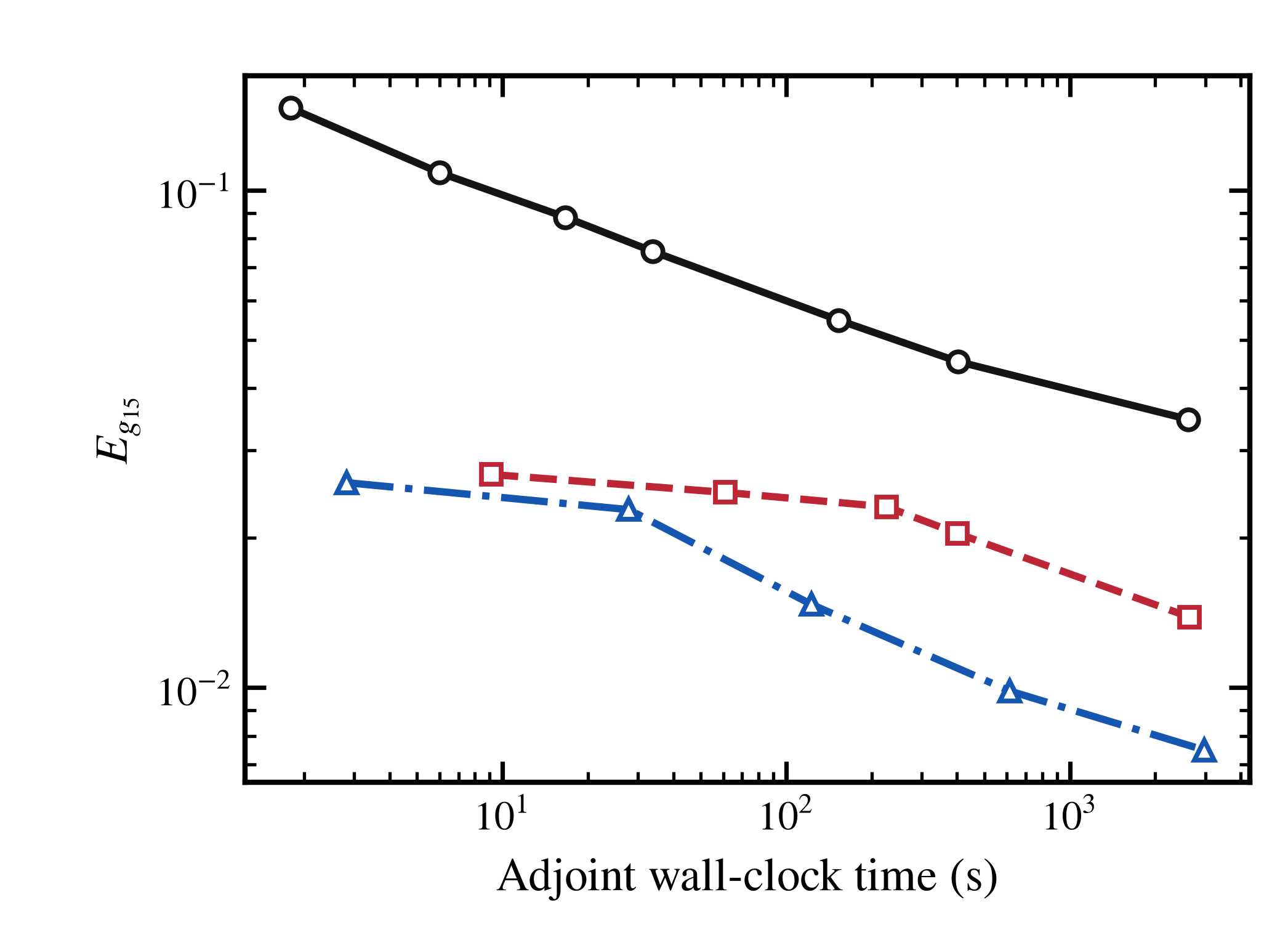}}
\caption{Comparison of primal centerline density error $E_\rho$ (top) and discrete-adjoint sensitivity error $E_{g_{15}}$ (bottom) across polynomial degrees P0--P2 for the two-dimensional staggered thermal pump, plotted against the element count $N_{\mathrm{cell}}$ (left) and wall-clock time (right). Errors are evaluated against the 5,082-element P3 reference solution; the adjoint wall-clock time in (d) includes the adjoint solve and full 16-parameter gradient assembly.}
\label{fig:pump-accuracy-cost}
\end{figure}

Figure~\ref{fig:pump-accuracy-cost} summarizes the error decay and computational cost across seventeen P0--P2 refinement cases, with primal and adjoint residual tolerances set to $10^{-10}$ ($10^{-11}$ for the 5,082-element P3 reference). Since geometric perturbations displace the sharp corners and the characteristic discontinuities originating from them, shape sensitivities under a fixed angular grid are sensitive to angular resolution. To avoid this issue, the relative error in the hot-wall accommodation sensitivity, $E_{g_{15}}=|g_{15}-g_{15}^{\mathrm{ref}}|/|g_{15}^{\mathrm{ref}}|$, is therefore selected in Figs.~\ref{fig:pump-accuracy-cost}c and~\ref{fig:pump-accuracy-cost}d to assess the spatial convergence of boundary sensitivities. Although the re-entrant rectangular corners restrict the global asymptotic convergence rates, both $E_\rho$ and $E_{g_{15}}$ decrease strictly monotonically under mesh refinement for every polynomial order, and higher-order DG yields substantial speedups at engineering accuracy targets. Specifically, at the common thresholds $E_\rho\le 6.1\times10^{-4}$ and $E_{g_{15}}\le 2.3\%$, P1 requires 3,402 elements ($400.6$~s adjoint-and-gradient time), whereas P2 requires only 378 elements ($27.9$~s), achieving a 14.4-fold speedup with one-fourth as many kinetic degrees of freedom. At comparable sensitivity error, P2 on 42 elements ($2.83$~s, $2.6\%$) already achieves lower error than 63,882-element P0 ($3.5\%$, $2{,}614.6$~s), delivering roughly a 900-fold runtime ratio. Under the stricter error tolerance $E_{g_{15}}\le 1\%$, neither P0 nor P1 qualifies, while P2 reaches $0.98\%$ on 2,058 elements ($614.9$~s), running 4.3 times faster and with lower error than the finest 9,450-element P1 mesh ($1.4\%$, $2{,}643.1$~s). Balancing spatial accuracy and implicit solver efficiency, the P2 discretization is adopted for all multi-parameter optimizations in Sections~\ref{sec:pump-3d-configuration} and~\ref{sec:han-separation}.

\subsection{Three-dimensional thermally driven pump optimization}\label{sec:pump-3d-configuration}

Shape optimization of a three-dimensional thermal pump with an equimolar composition ($\chi_{\mathrm{He},0}=0.5$) is considered next to maximize the net mass flow rate under geometric constraints. Thermally driven micro-pumps generate directed gas transport without moving parts by exploiting thermal creep and thermal stress slip under rarefied conditions; maximizing the net mass throughput at a fixed temperature difference directly supports microfluidic applications such as Knudsen compressors, micro-gas chromatographs, and on-chip vacuum systems.

\begin{figure}[!htbp]
\centering
\subfloat[Periodic unit and boundary conditions\label{fig:thermal-pump-3d-unit}]{\includegraphics[trim=0 94bp 0 72bp,clip,height=.30\textwidth]{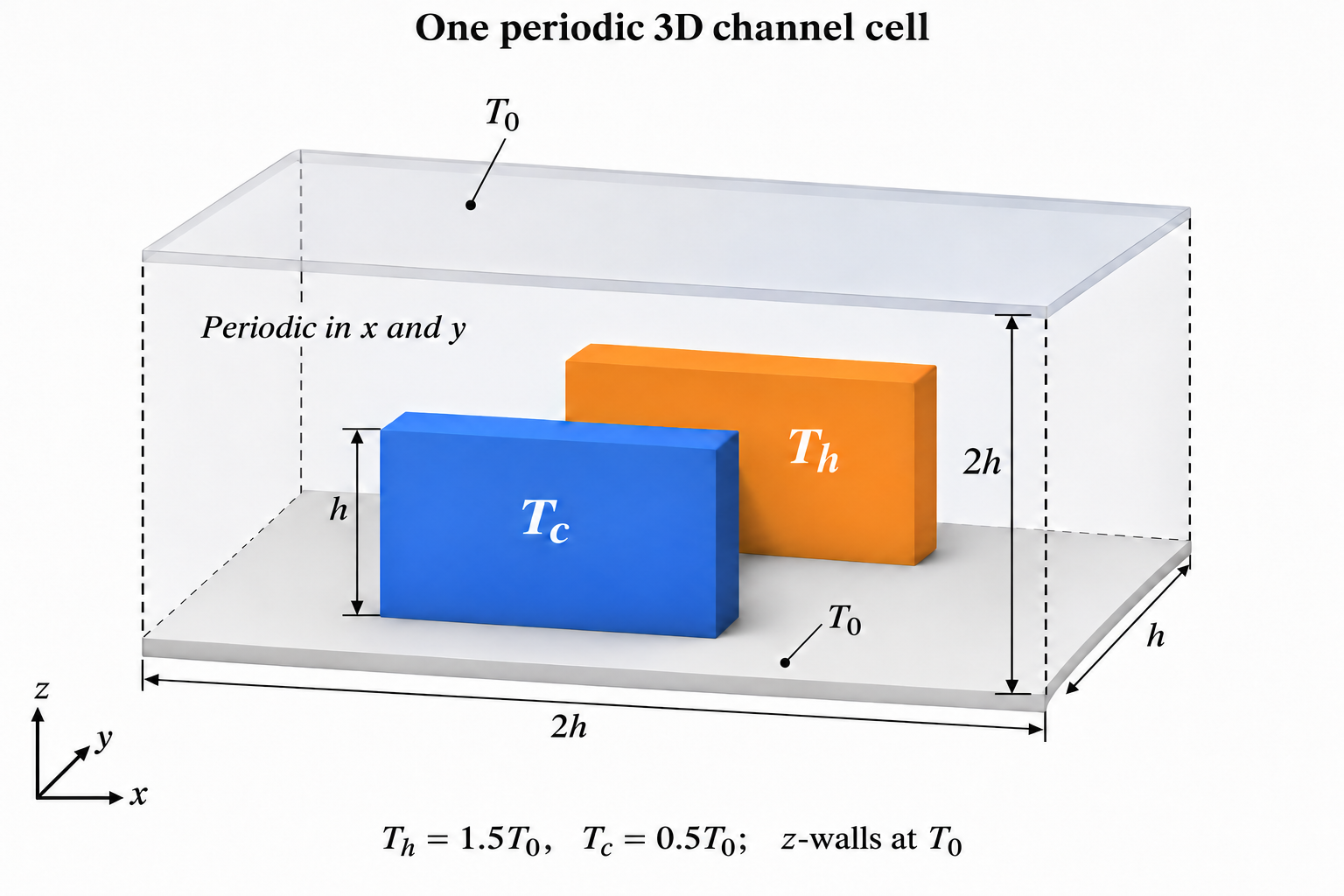}}\;
\subfloat[Cutaway hexahedral mesh\label{fig:thermal-pump-3d-mesh}]{\raisebox{0.02\textwidth}{\includegraphics[height=.26\textwidth]{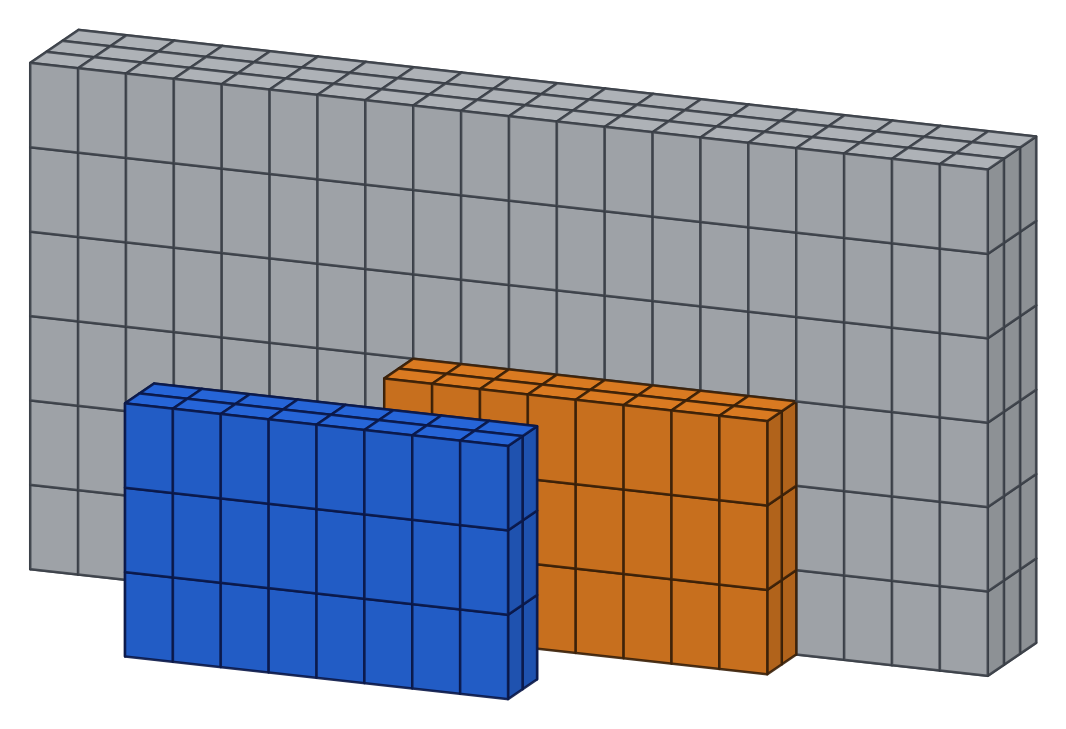}}}
\caption{Initial three-dimensional thermal pump configuration and computational mesh. (a) One periodic unit showing the cold ($T_c$) and hot ($T_h$) solids attached to the lower plate, diffuse upper and lower walls at $T_0$, and four periodic vertical faces. (b) Cutaway view of the 1,344-element P2 hexahedral mesh.}
\label{fig:thermal-pump-3d-setup}
\end{figure}

To capture three-dimensional effects, the two-dimensional periodic unit of Section~\ref{sec:staggered-pump-verification} is extended to a $2h\times h\times 2h$ channel with the same geometric proportions, gas composition, and solid temperatures ($T_0=300~\mathrm{K}$, $L_0=2h=1~\mu\mathrm{m}$, $\chi_{\mathrm{He},0}=0.5$, $T_c=0.5T_0$, and $T_h=1.5T_0$). All solid surfaces are fully diffuse ($\alpha=1$). Based on the periodic length $2h$ and the mixture viscosity mean free path, the reference Knudsen number is $\Kn_{\mu,2h}=0.1$, corresponding to a reference pressure of $p_0=56.89~\mathrm{kPa}$ and species Knudsen numbers of $\Kn_{\mathrm{He}}=0.345$ and $\Kn_{\mathrm{Xe}}=0.0694$. Both solids are extruded vertically from the same initial rectangles, extending from the bottom plate at $z=0$ to half the channel height ($z=h$). The lower and upper channel boundaries at $z=0$ and $z=2h$ are stationary diffuse walls held at $T_0$, and the four vertical faces are periodic (Fig.~\ref{fig:thermal-pump-3d-setup}a). As the open clearance above the solids ($h\le z\le 2h$) permits three-dimensional bypass leakage and introduces viscous drag from the isothermal top and bottom plates, optimizing the full three-dimensional geometry is essential rather than relying solely on a two-dimensional idealization. Accordingly, the fourteen independent in-plane shape variables are augmented by three cap parameters for each solid, so that the height of cap vertex $\ell$ on solid $r\in\{C,H\}$ follows the linear plane
\begin{equation}\label{eq:3d-roof-plane}
 h_\ell=\overline{H}_r+a_r(x_\ell-x_{c,r})+b_r(y_\ell-y_{c,r}),
\end{equation}
where $\overline{H}_r$ is the cap height at the cross-section centroid $(x_{c,r},y_{c,r})$ and $a_r,b_r$ are the cap slopes, giving a 20-dimensional design vector $\boldsymbol z\in\mathbb R^{20}$. Mesh deformation combines the stationary planar footprint mapping of Section~\ref{sec:sensitivity-evaluation} with layerwise vertical blending and harmonic cap-height extension, while keeping the upper plate and exterior periodic collar fixed. The objective is to maximize the total rightward mass flow rate $Q_R$ across the right periodic boundary:
\begin{equation}\label{eq:3d-opt-problem}
\begin{aligned}
 \min_{\boldsymbol z\in\mathbb R^{20}}\quad & J(\boldsymbol z)=-Q_R(\boldsymbol z),\\
 \text{subject to}\quad
 & d_{\min}(\boldsymbol z)\geq 0.2h,\\
 & 0.8h\leq h_\ell(\boldsymbol z)\leq 1.2h,\qquad \ell=1,\ldots,8,
\end{aligned}
\end{equation}
where $d_{\min}$ is the minimum distance between solid contours including their periodic images. The cross-sectional areas $A_C=A_H=0.12h^2$ are enforced identically by the coordinate elimination introduced in Section~\ref{sec:staggered-pump-verification} and therefore do not form additional SQP constraints. As the solid heights vary, the target total gas mass of each species scales with the fluid volume to keep the mean species densities constant (\ref{app:mass-constraint}). The computational mesh comprises 1,344 P2 hexahedra (Fig.~\ref{fig:thermal-pump-3d-setup}b), and the three-dimensional spherical velocity space of each species uses 10 half-range Hermite radial nodes, 4 Gauss--Legendre polar cosine nodes per hemisphere, and 16 staggered azimuthal angles, totaling 1,280 discrete velocities per species.

\begin{figure}[!htbp]
\centering
\subfloat[Objective history\label{fig:pump-3d-objective-panel}]{\includegraphics[width=.48\textwidth]{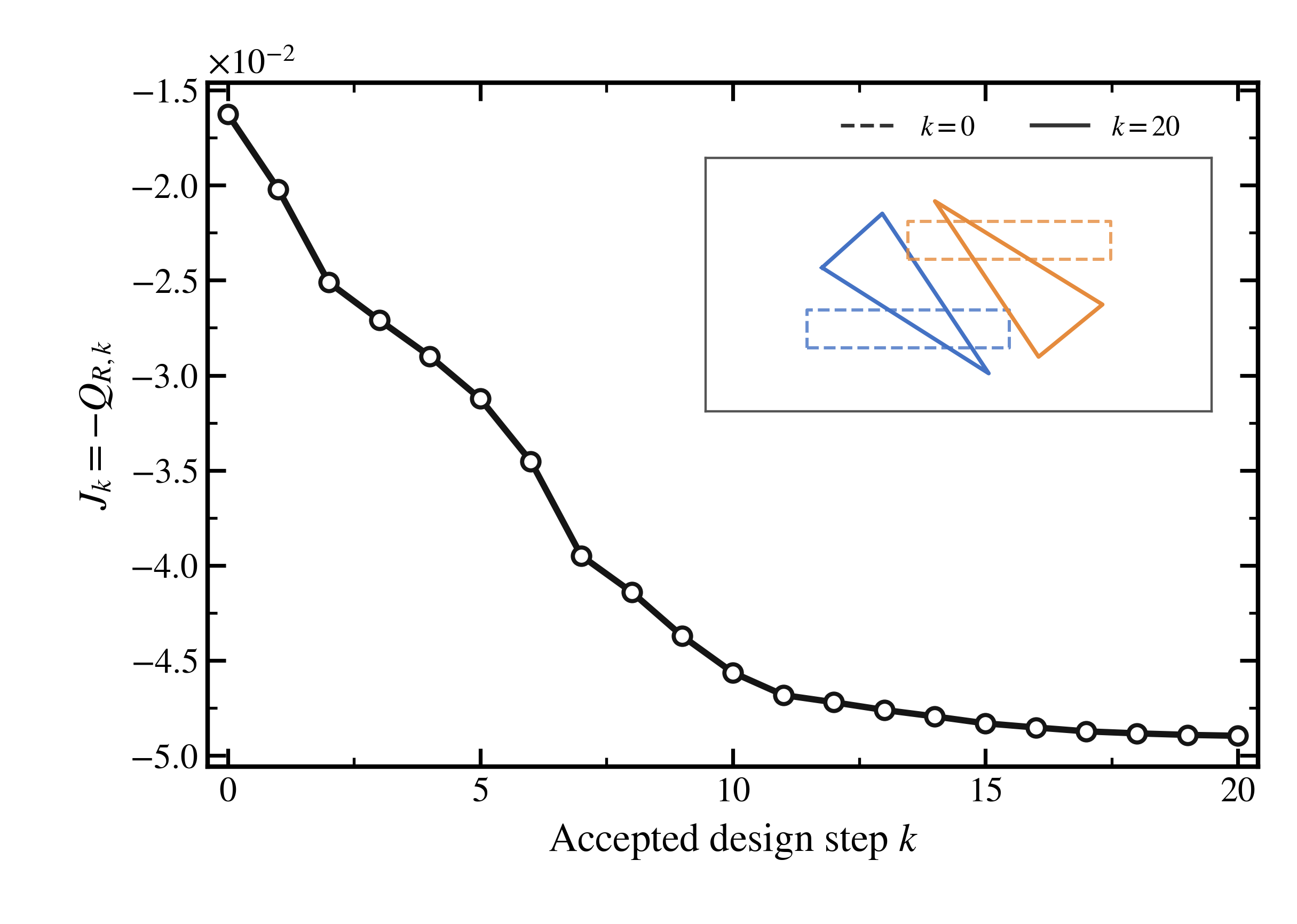}}\;
\subfloat[Primal and adjoint iterations\label{fig:pump-3d-iterations}]{\includegraphics[width=.48\textwidth]{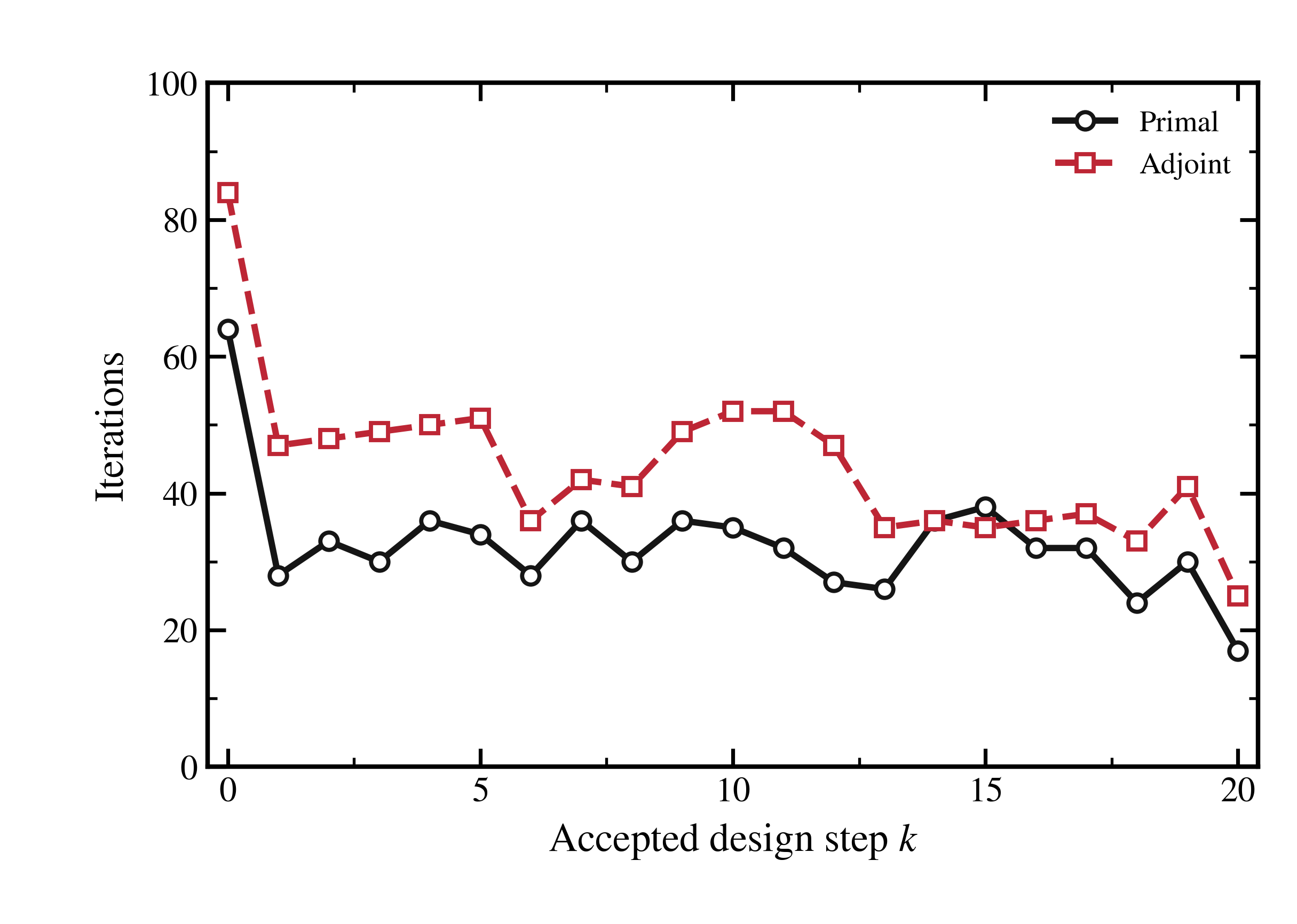}}
\caption{Three-dimensional He--Xe thermal pump optimization through 20 accepted SQP updates. (a) Signed objective $J_k=-Q_{R,k}$ and the initial (dashed) and final (solid) contours on $z=0.5h$. (b) Primal and adjoint iteration counts at the accepted designs, including the initial solves at $k=0$.}
\label{fig:pump-3d-objective-history}
\end{figure}

Figure~\ref{fig:pump-3d-objective-history} shows the evolution of the objective and the primal and adjoint iteration counts over the 20 accepted SQP updates. The dimensionless net mass flow rate increases from $Q_{R,0}=1.625\times10^{-2}$ to $Q_{R,20}=4.896\times10^{-2}$, corresponding to a gain of 201.2\%, with species gains of 205.0\% for He and 201.0\% for Xe. The first ten updates contribute roughly 90\% of the total flow-rate gain, demonstrating the rapid convergence and high efficiency of the adjoint-based optimization, while the remaining updates provide gradual refinement. Both primal and adjoint solvers satisfy their prescribed residual tolerances at every accepted design, which are relaxed to $10^{-4}$ and $10^{-3}$, respectively, for this three-dimensional case. Starting from 64 primal and 84 adjoint iterations at $k=0$, the iteration counts decrease and stabilize around 30 and 40 iterations, respectively, in later updates (Fig.~\ref{fig:pump-3d-objective-history}b). Terminating at the prescribed budget of 20 accepted updates, the optimization takes 15.4~min in total for 21 primal and 21 adjoint solves (42.2~s per update after the initial solve), with a peak memory usage of 9.2~GiB.

\begin{figure}[!htbp]
\centering
\includegraphics[width=.98\textwidth]{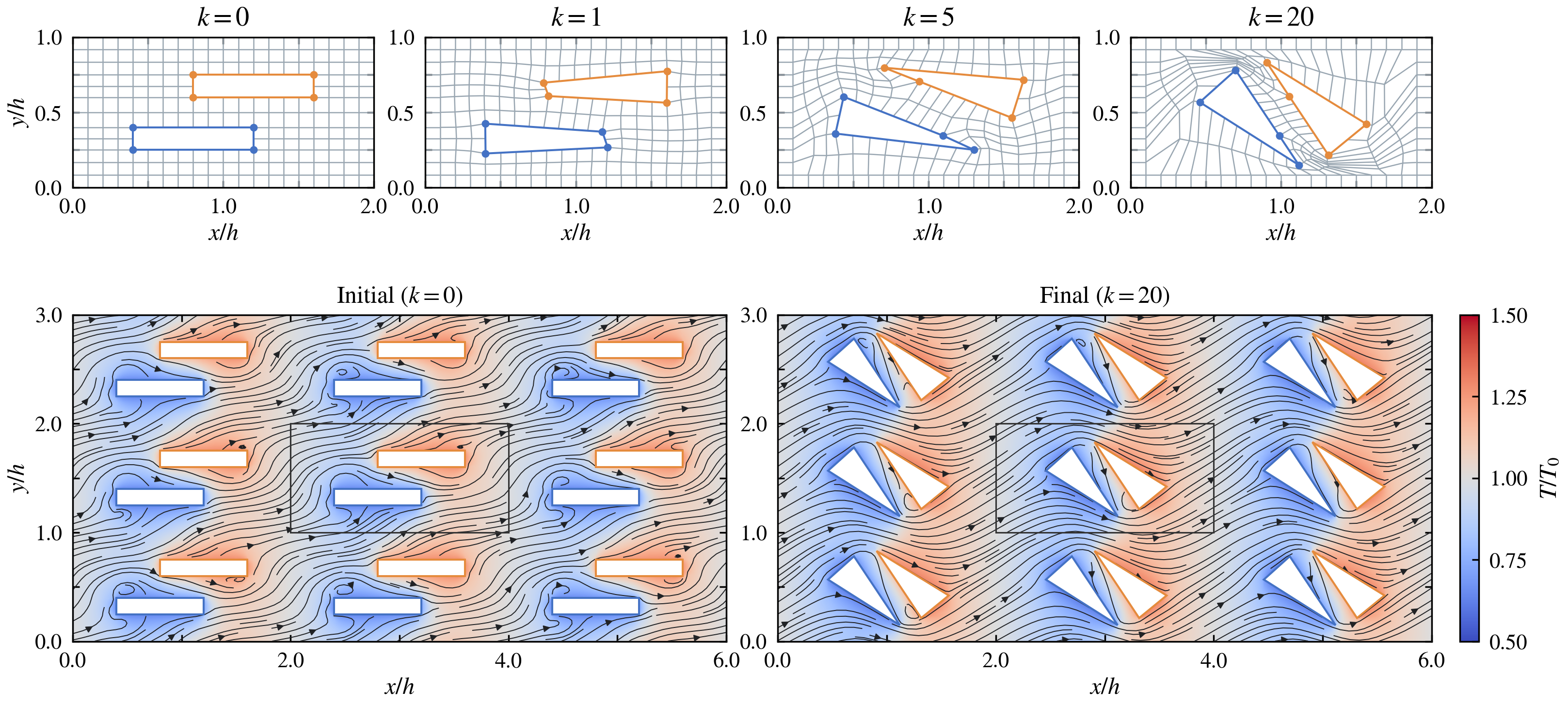}
\caption{Mesh and mixture fields on the physical plane $z=0.5h$ (half the initial solid height). The upper panels show the mesh sections at $k=0,1,5,20$. The lower panels show temperature and in-plane streamlines for $k=0$ and 20 over a $3\times3$ periodic array, with a common temperature scale. A rectangle outlines the central unit.}
\label{fig:pump-3d-evolution}
\end{figure}

\begin{figure}[!htbp]
\centering
\includegraphics[width=.98\textwidth]{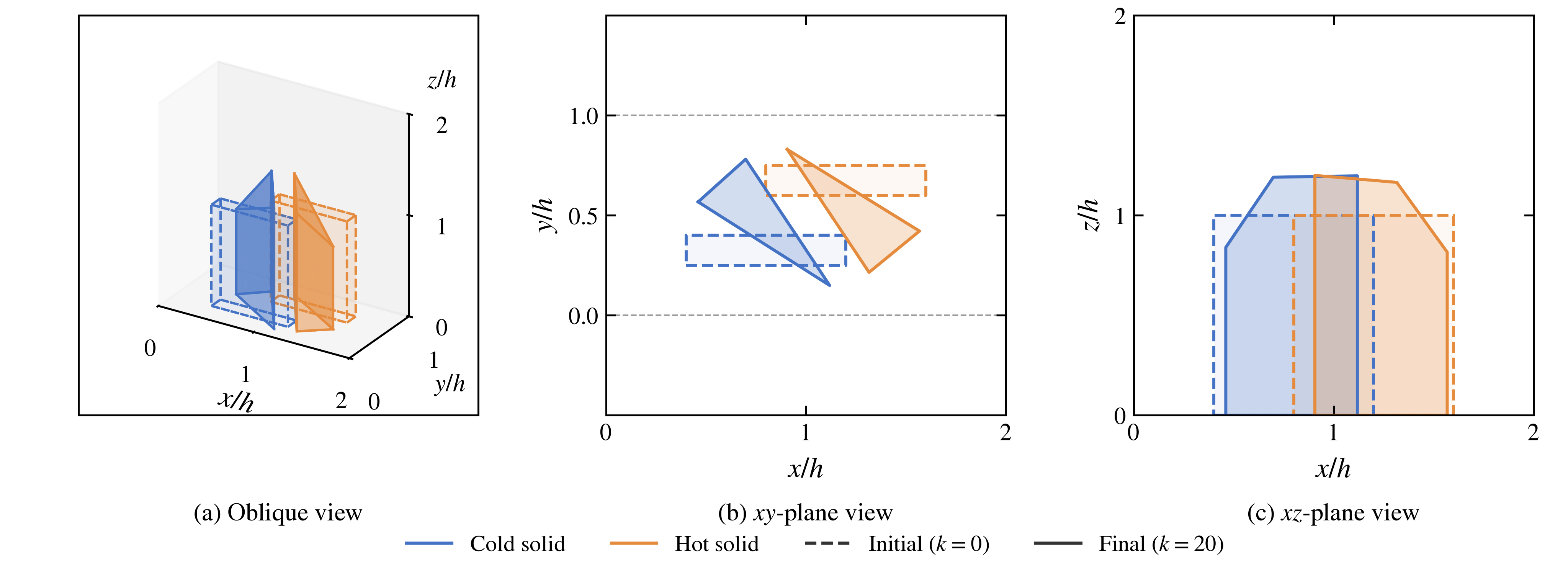}
\caption{Initial (transparent surfaces and dashed outlines) and final (solid outlines) geometries at the same scale. Blue and orange denote the cold and hot solids, respectively. The panels show the oblique, $xy$-plane, and $xz$-plane views.}
\label{fig:pump-3d-shape-comparison}
\end{figure}

Figures~\ref{fig:pump-3d-evolution} and~\ref{fig:pump-3d-shape-comparison} reveal the geometric evolution and the resulting flow reorganization. Starting from staggered rectangles, the horizontal four-vertex footprints of both solids rapidly deform into near-triangles. By $k=5$, two adjacent inclined edges begin to form an oblique passage whose tilt angle continues to increase with further updates. In the vertical direction (Fig.~\ref{fig:pump-3d-shape-comparison}), both solid caps rise toward the $1.2h$ upper bound along the passage side while lowering on the opposite side, spanning $0.84h$--$1.2h$ on the cold solid and $0.82h$--$1.2h$ on the hot solid. On the horizontal plane $z=0.5h$ (Fig.~\ref{fig:pump-3d-evolution}), the initial blunt rectangles induce prominent local recirculation zones near the corners and gaps. After reshaping into near-triangles, the corner recirculation shrinks markedly, the streamlines become smoother, and an effective transport passage is established; the mean streamwise velocity on the $z=0.5h$ plane increases from $2.44\times10^{-3}v_0$ to $6.33\times10^{-3}v_0$ (a rise of 159\%). During the later stage from $k=5$ to $k=20$, as the passage inclination continues to grow and the cap edges along the passage rise toward $1.2h$, the mean streamwise velocity on $z=0.5h$ rises by an additional 35.1\% together with a further 56.8\% increase in net mass flow rate.

\FloatBarrier

\subsection{Thermally driven He--Xe separation}\label{sec:han-separation}

Finally, the discrete adjoint method is applied to gas separation in a two-dimensional thermal ratchet of fixed channel height~\cite{han2022ratchet}. In such channels, the key performance metric is the terminal Xe enrichment, which is governed by both the ratchet geometry and the wall accommodation coefficients. Whereas Han et al.~\cite{han2022ratchet} examined the influence of ratchet geometry and wall accommodation on separation, here we jointly optimize each tooth shape together with the piecewise-constant accommodation coefficient on every wall segment, including the closed end wall, to enhance local enrichment performance.

\begin{figure}[!htbp]
\centering
\includegraphics[width=.98\textwidth]{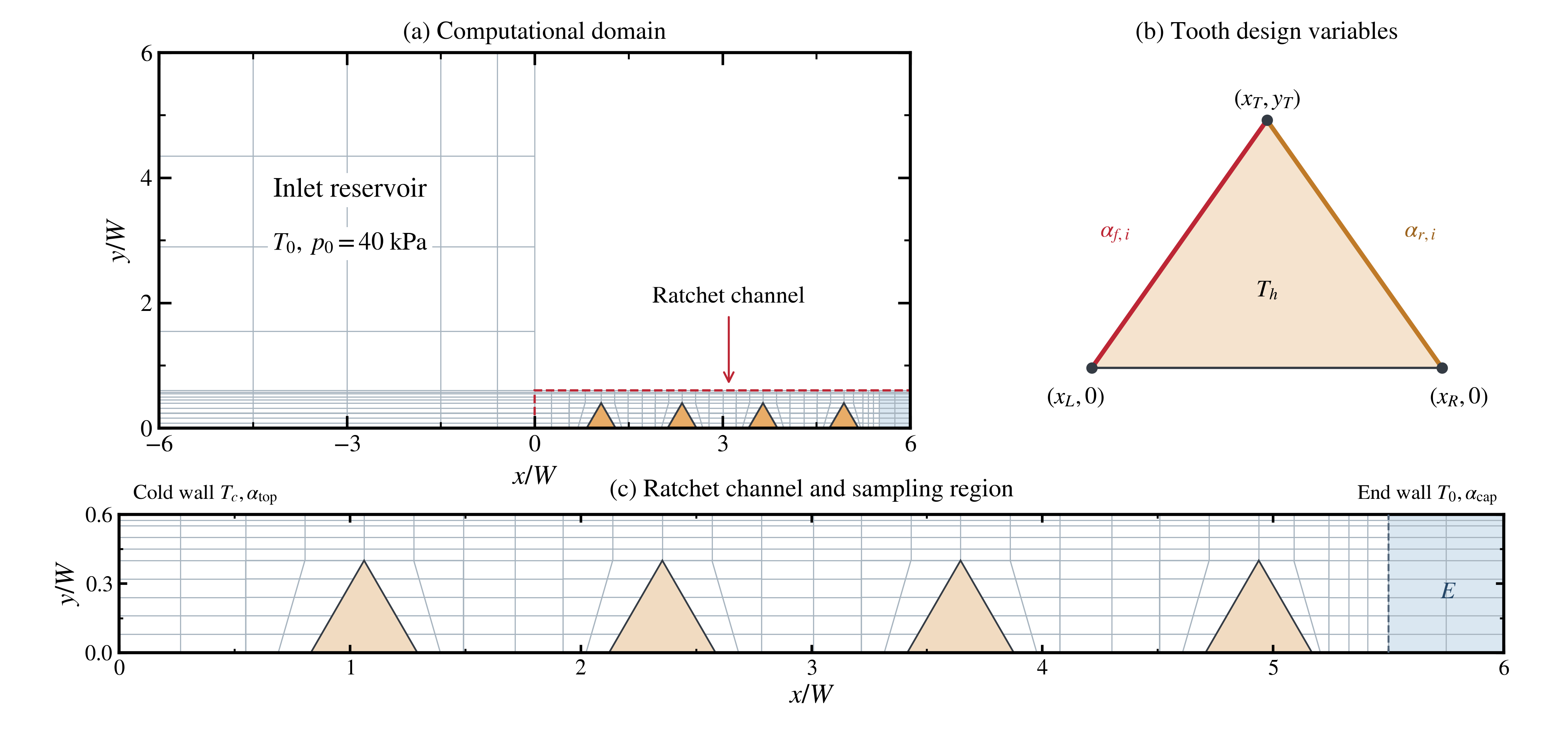}
\caption{He--Xe separation channel and design parameterization. (a) Inlet reservoir and the 360-element computational mesh. (b) Coordinates and face accommodation coefficients of a representative tooth. (c) Enlarged ratchet channel showing the upper and end walls and the terminal sampling region $E$.}
\label{fig:han-separation-setup}
\end{figure}

Figure~\ref{fig:han-separation-setup} illustrates the four-tooth thermal ratchet configuration. The left boundary communicates with a lean He--Xe reservoir ($\chi_{\mathrm{Xe},0}=0.1$) at $T_0=300~\mathrm{K}$ and $p_0=40~\mathrm{kPa}$, while the right end is closed and held at $T_0$. Both faces of each tooth are heated to $T_h=1.25T_0$, and the upper wall is cooled to $T_c=0.75T_0$. Taking the reference width $W=0.5~\mu\mathrm{m}$ and the reservoir state as the reference condition gives reference Knudsen numbers of $\Kn_{\mathrm{He}}= 0.98$ and $\Kn_{\mathrm{Xe}}= 0.20$. The symmetry half-domain is discretized with 360 body-fitted P2 quadrilateral elements (Fig.~\ref{fig:han-separation-setup}a). For each species, the two-dimensional velocity space is discretized on a $16\times 48$ polar grid truncated at $|\boldsymbol{\xi}|\le 7v_0/\sqrt{m_s}$.

Each tooth $i\in\{1,\ldots,4\}$ is parameterized by its base coordinates $(x_{L,i},0)$ and $(x_{R,i},0)$ and tip coordinates $(x_{T,i},y_{T,i})$ (Fig.~\ref{fig:han-separation-setup}b), yielding 16 shape variables $\boldsymbol z_g\in\mathbb R^{16}$. In addition, the piecewise-constant Maxwell accommodation coefficients in Eq.~\eqref{eq:cis-maxwell-wall} on the upstream and downstream tooth faces ($\alpha_{f,i},\alpha_{r,i}$), the cold upper wall ($\alpha_{\mathrm{top}}$), and the closed end wall ($\alpha_{\mathrm{cap}}$) provide 10 accommodation variables $\boldsymbol z_\alpha\in\mathbb R^{10}$, all initialized to $\alpha_m=1$, giving a 26-dimensional design vector $\boldsymbol z=(\boldsymbol z_g^{\mathsf T},\boldsymbol z_\alpha^{\mathsf T})^{\mathsf T}\in\mathbb R^{26}$. Evaluating Eq.~\eqref{eq:cis-mole-fraction} for Xe over the fixed terminal sampling region $E=\{5.5\le x/W\le 6,\ 0\le y/W\le 0.6\}$, which consists of fixed mesh elements (Fig.~\ref{fig:han-separation-setup}c), defines the regional Xe mole fraction $\chi_E=\int_E n_{\mathrm{Xe}}\,\mathrm dA/\int_E(n_{\mathrm{He}}+n_{\mathrm{Xe}})\,\mathrm dA$ as the ratio of integrated Xe to total molecular number in $E$. The joint optimization problem is formulated as
\begin{equation}\label{eq:han-opt-problem}
\begin{aligned}
 \min_{\boldsymbol z\in\mathbb R^{26}}\quad & J(\boldsymbol z)=-\chi_E(\boldsymbol z),\\
 \text{subject to}\quad
 & 0.95A_{\mathrm{tooth}}^0 \le A_{\mathrm{tooth}}(\boldsymbol z_g) \le 1.05A_{\mathrm{tooth}}^0,\\
 & d_{\mathrm{gap}}(\boldsymbol z_g)\ge 0.055W,\\
 & 0.35W\le y_{T,i}\le 0.52W,\qquad i=1,\ldots,4,\\
 & 0.3\le \alpha_m\le 1,\qquad m=1,\ldots,10,
\end{aligned}
\end{equation}
where $A_{\mathrm{tooth}}$ is the total tooth area, $A_{\mathrm{tooth}}^0$ denotes its initial value, $d_{\mathrm{gap}}$ is the minimum gap between neighboring teeth, and $y_{T,i}$ is the tip height of tooth $i$. This case uses the default primal and adjoint residual tolerances of $10^{-6}$ and $10^{-5}$, respectively.

\begin{figure}[!htbp]
\centering
\subfloat[Relative Xe enrichment and mean pressure]{\includegraphics[width=.48\textwidth]{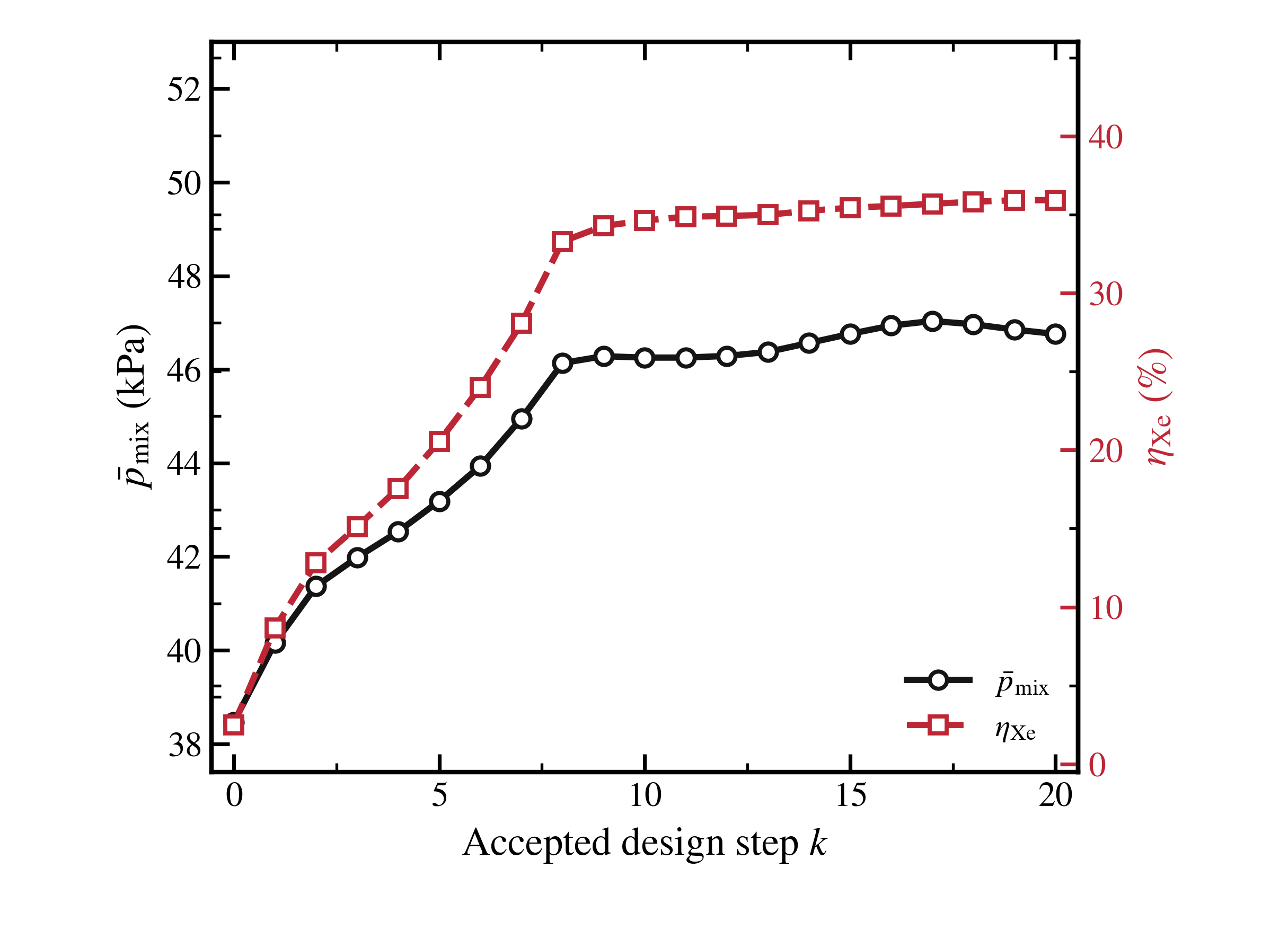}}\hfill
\subfloat[Primal and adjoint iterations]{\includegraphics[width=.48\textwidth]{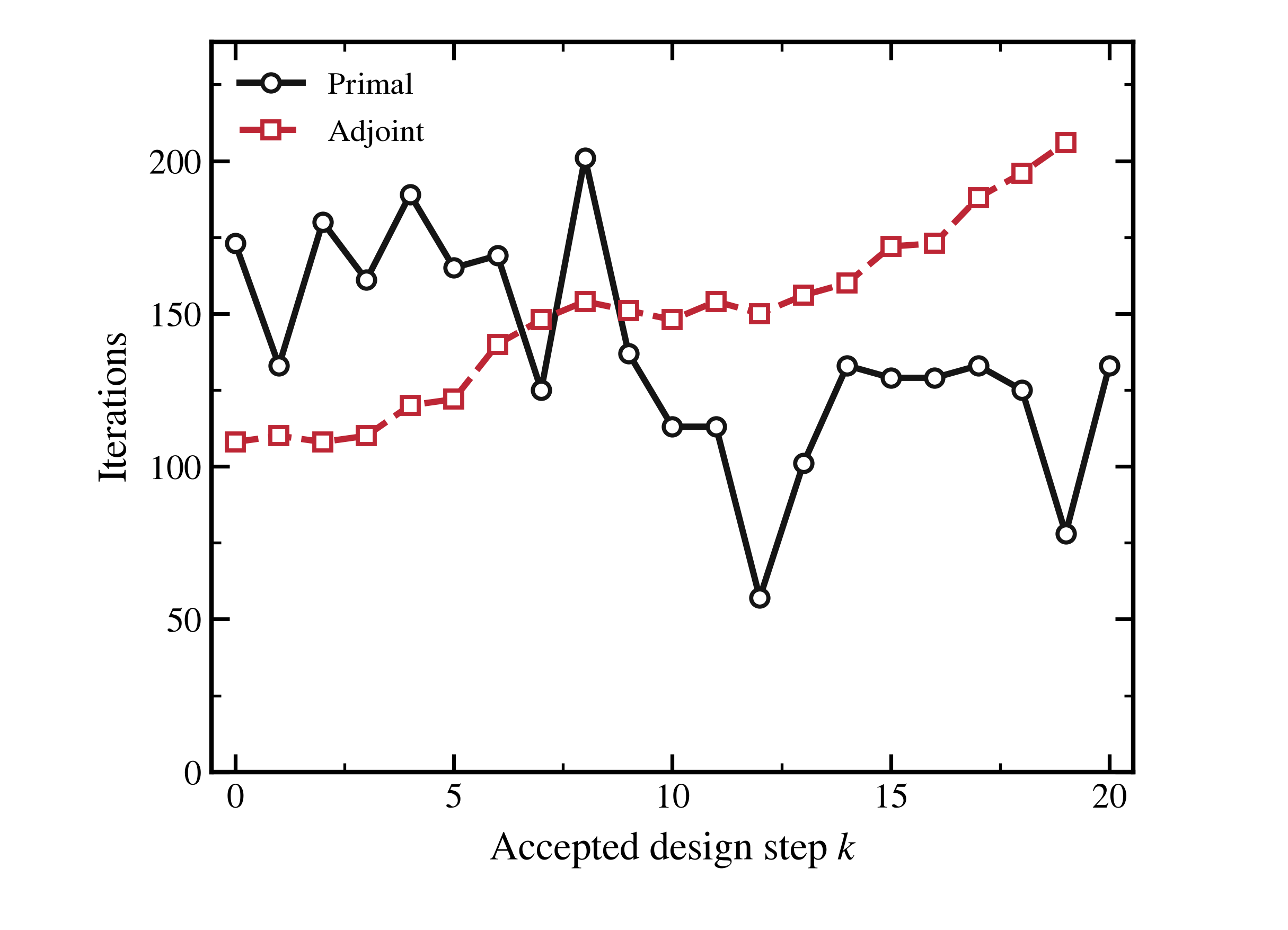}}
\caption{He--Xe separation optimization through 20 accepted SQP updates. (a) Evolution of the terminal mixture pressure $\bar{p}_{\mathrm{mix}}$ and relative Xe enrichment $\eta_{\mathrm{Xe}}$ in $E$. (b) Primal ($k=0,\ldots,20$) and adjoint ($k=0,\ldots,19$) iteration counts at the accepted designs.}
\label{fig:han-separation-history}
\end{figure}

To quantify both enrichment and pumping performance in $E$ across the 20 accepted SQP updates, Fig.~\ref{fig:han-separation-history}a tracks the relative Xe enrichment $\eta_{\mathrm{Xe}}=(\chi_E-\chi_{\mathrm{Xe},0})/\chi_{\mathrm{Xe},0}\times 100\%$ alongside the area-averaged mixture pressure $\bar{p}_{\mathrm{mix}}=|E|^{-1}\int_E p\,\mathrm dA$, while Fig.~\ref{fig:han-separation-history}b reports the primal and adjoint iteration counts. At the initial symmetric-tooth design ($k=0$), thermal pumping relative to the inlet reservoir ($\chi_{\mathrm{Xe},0}=10\%$) already yields $\chi_E=10.25\%$, corresponding to an initial relative enrichment of $\eta_{\mathrm{Xe}}=2.5\%$ and $\bar{p}_{\mathrm{mix}}=38.46~\mathrm{kPa}$. After 20 accepted updates, $\chi_E$ rises to 13.59\% and $\eta_{\mathrm{Xe}}$ reaches 35.9\% (14.4 times its initial value), while $\bar{p}_{\mathrm{mix}}$ increases by 21.6\% to 46.76~kPa, with the area-averaged Xe and He partial pressures rising by 61.4\% and 17.0\%, respectively. All 21 primal solves and 20 adjoint solves met their respective residual tolerances, generally converging within approximately 200 iterations (Fig.~\ref{fig:han-separation-history}b). The run terminates at the prescribed budget of 20 accepted updates in 9.0~min, with a peak memory usage of 7.25~GiB. Evaluating the scalability of this joint design strategy in practical separators with multiple cascaded ratchet stages will be the subject of future work.

\begin{figure}[!t]
\centering
\includegraphics[width=.98\textwidth]{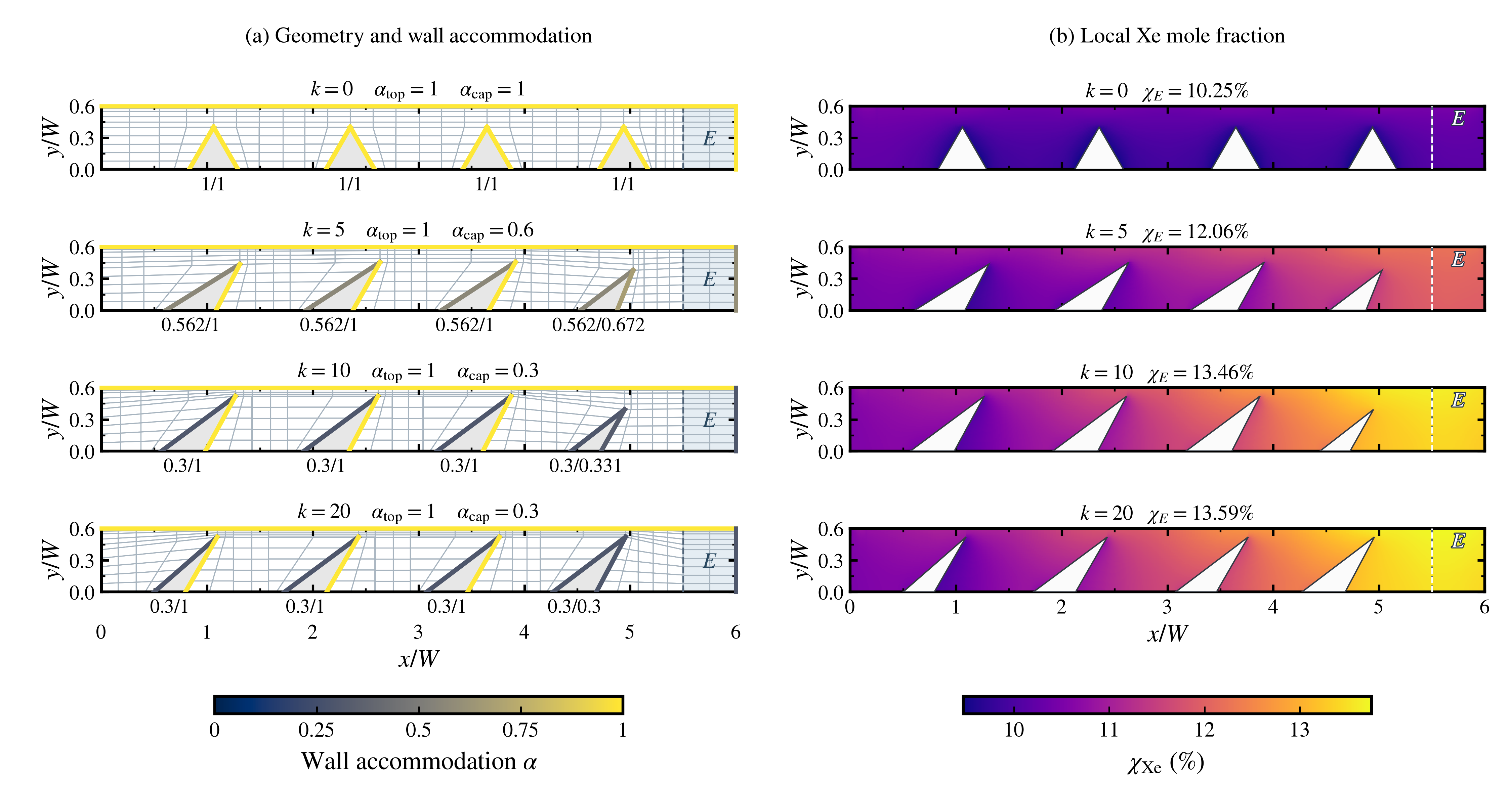}
\caption{Evolution of the ratchet geometry, wall accommodation and local Xe mole fraction at four representative updates ($k=0,5,10,20$). (a) Geometry and wall accommodation. Labels beneath each tooth give the front and rear coefficients, and the upper and end wall coefficients are listed above each panel. (b) Local Xe mole fraction with a common color scale. Dashed lines mark the upstream boundary of $E$.}
\label{fig:han-separation-evolution}
\end{figure}

\begin{figure}[!htbp]
\centering
\subfloat[Upper-wall Xe mole fraction]{\includegraphics[width=.48\textwidth]{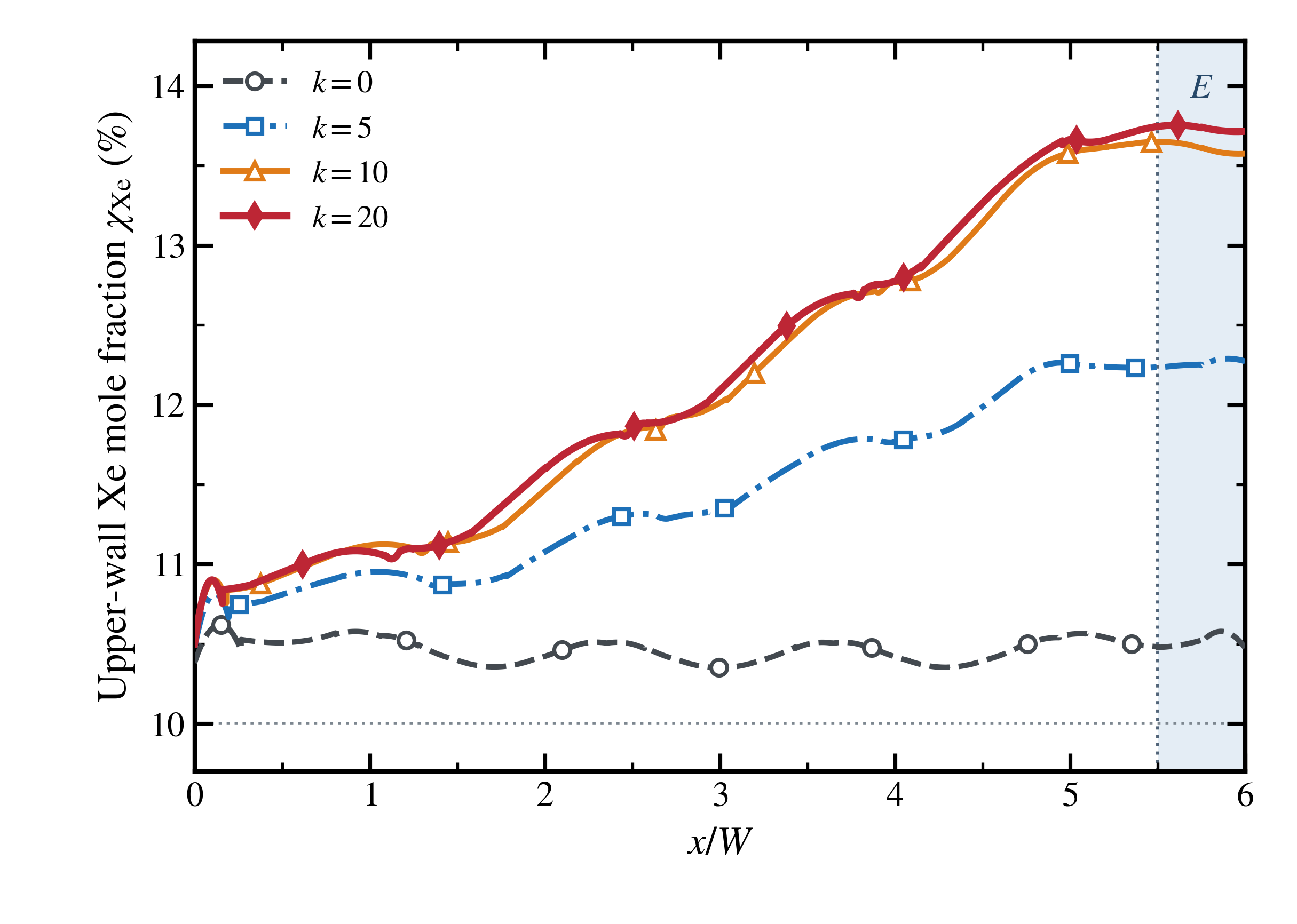}}\hfill
\subfloat[Upper-wall mixture pressure]{\includegraphics[width=.48\textwidth]{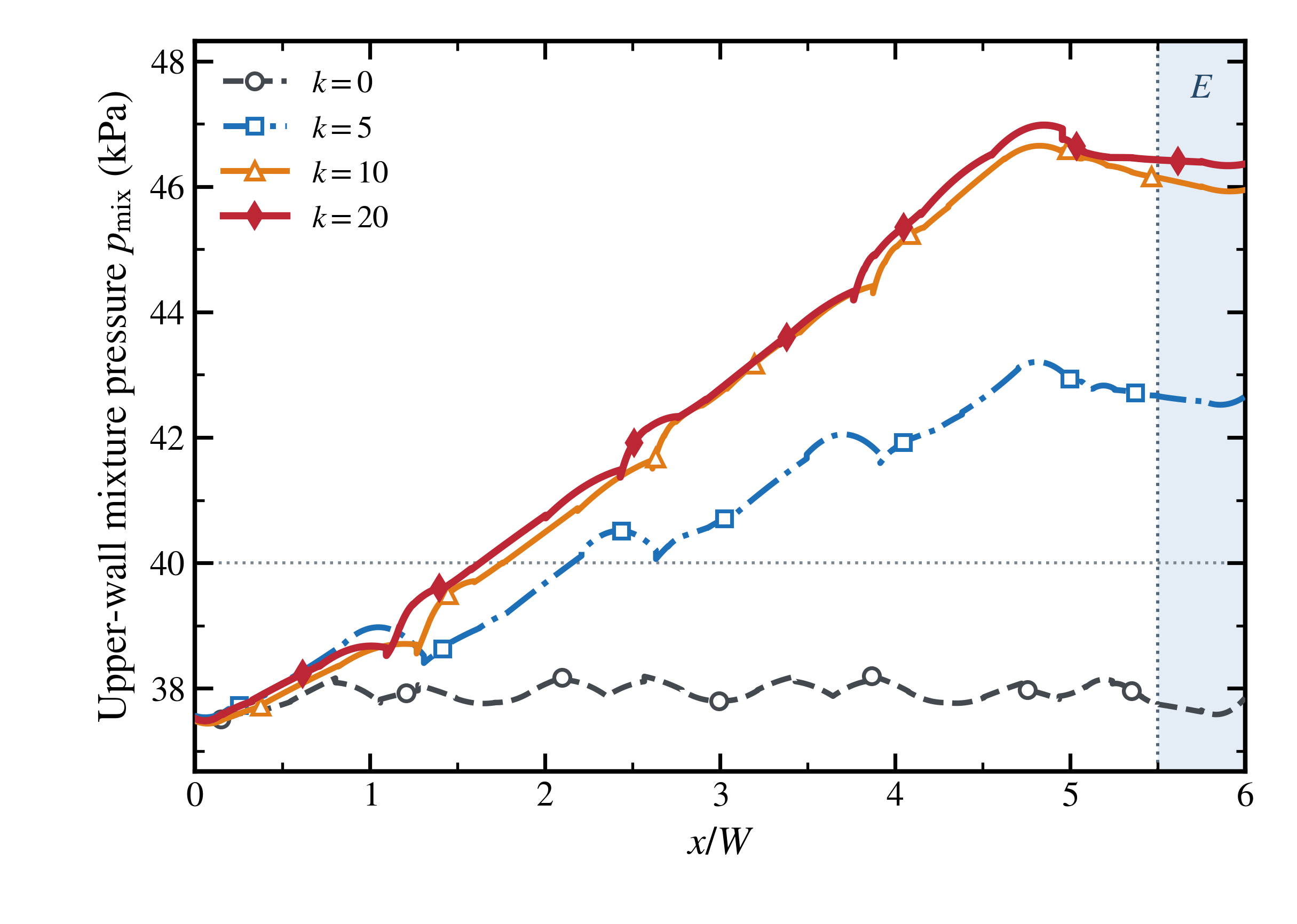}}
\caption{Axial profiles along the upper cold wall ($y/W=0.6$) at $k=0,5,10,20$. (a) Xe mole fraction $\chi_{\mathrm{Xe}}$. (b) Mixture pressure $p_{\mathrm{mix}}$. The shaded region marks the streamwise projection of the terminal sampling zone $E$, and horizontal dotted lines indicate the inlet reservoir state.}
\label{fig:han-separation-axial}
\end{figure}

\begin{figure}[!htbp]
\centering
\includegraphics[width=.98\textwidth]{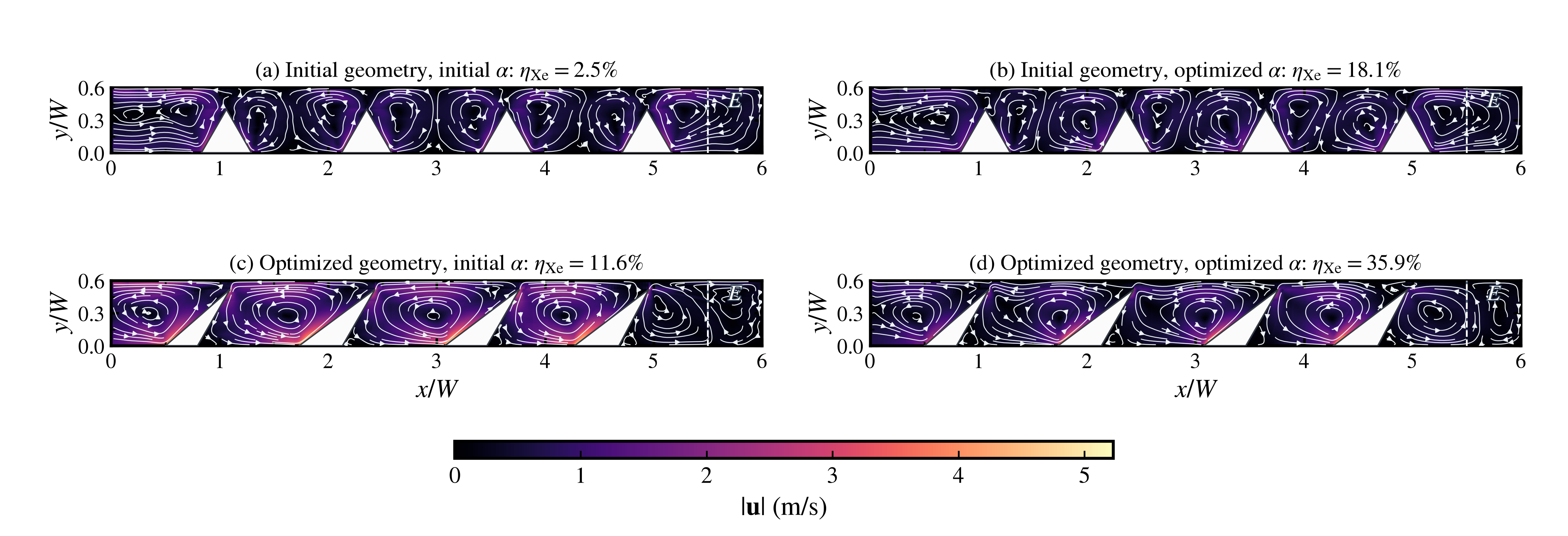}
\caption{Mass-averaged mixture velocity magnitude and streamlines for the four cross-comparison designs, plotted with a common color scale: (a) initial geometry and initial $\alpha$, (b) initial geometry and optimized $\alpha$, (c) optimized geometry and initial $\alpha$, and (d) optimized geometry and optimized $\alpha$. Dashed lines mark the upstream boundary of $E$.}
\label{fig:han-separation-profiles}
\end{figure}

Figure~\ref{fig:han-separation-evolution} shows the evolution of the ratchet geometry and wall accommodation coefficients across four representative steps. Overall, the initially symmetric teeth tilt downstream into sharp overhanging ratchets. At $k=20$, all four tooth tips reach the upper bound of $0.52W$. The accommodation coefficients on all four upstream tooth faces, the fourth downstream tooth face, and the closed end wall reach the lower bound of $0.3$, while the first three downstream tooth faces and the upper cold wall remain fully diffuse at $\alpha=1$. As shown in Fig.~\ref{fig:han-separation-evolution}b, the local Xe concentration near the end wall rises progressively and the enriched zone extends upstream from the terminal chamber. Figure~\ref{fig:han-separation-axial} shows the local Xe mole fraction and mixture pressure profiles along the upper cold wall ($y/W=0.6$), which are local wall traces distinct from the regional quantities over $E$. Both profiles display clear staircase rises above successive tooth tips, driven by thermal edge flow across the narrow tip-to-wall gaps.

Figure~\ref{fig:han-separation-profiles} compares the velocity fields and streamlines across all four cross-comparison designs. On the initial symmetric teeth, modifying wall accommodation across the six adjusted segments breaks the near-symmetry of the opposing cavity vortices. Tilting the teeth merges each cavity into a single dominant vortex, which is further reshaped by the optimized wall accommodation. Quantitatively, applying the optimized wall accommodation distribution increases the relative Xe enrichment $\eta_{\mathrm{Xe}}$ from 2.5\% to 18.1\% on the initial geometry and from 11.6\% to 35.9\% on the optimized geometry. The gain from modifying wall accommodation therefore rises from 15.6 to 24.3 percentage points, yielding a positive interaction of 8.7 percentage points beyond the sum of the individual geometry and accommodation gains. These observations suggest the following mechanism: driving the inclined upstream hot slopes toward lower accommodation at $\alpha=0.3$ may reduce tangential drag opposing rightward transport, whereas the first three diffuse downstream hot faces and cold upper wall sustain thermally driven pumping toward the closed end. The vertical closed end wall, whose normal is aligned with $x$, also reaches $\alpha=0.3$, reducing tangential $y$-momentum exchange there. At steady state with zero net throughflow, the differing responses of He and Xe at distinct rarefaction levels to thermal-transpiration drive and pressure-induced backflow may promote preferential Xe enrichment in the high-pressure terminal chamber.

\FloatBarrier

\section{Conclusion}\label{sec:conclusions}

In this paper, we have developed a high-order discrete adjoint method for optimizing the geometry and wall accommodation coefficients of Knudsen pumps operating with rarefied binary gas mixtures. Starting from the DG discretization of the Li et al.~\cite{li2024kinetic} binary kinetic model, we derive a coupled mesoscopic adjoint system directly from the steady DG residuals of both species. Both the primal and adjoint equations are solved via implicit block LU-SGS iterations with local pseudo-time stepping, supplying accurate design gradients for SQP optimization.

The accuracy and efficiency of the proposed method have been assessed through sensitivity verification, spatial convergence tests, and multi-parameter optimization problems. In the periodic planar microchannel, the P2 scheme exhibits high-order observed convergence and reduces both primal and adjoint-and-gradient runtimes by roughly an order of magnitude relative to P1 at comparable accuracy. In the staggered thermal pump, the 16-component adjoint gradient agrees closely with central finite-difference estimates, with a relative $L_2$ discrepancy of $1.50\times10^{-6}$, while P2 achieves a 14.4-fold adjoint-and-gradient speedup over P1 at common density and hot-wall sensitivity thresholds. In the three-dimensional equimolar He--Xe pump, shape optimization deforms the solids into near-triangular profiles with tilted caps, increasing the net mass flow rate by 201.2\%. In the four-tooth He--Xe thermal-ratchet separator with $\alpha\in[0.3,1]$, joint optimization raises the relative Xe enrichment from $2.5\%$ at the initial design to $35.9\%$, accompanied by a pronounced pressure increase. A four-design cross-comparison reveals a positive interaction of 8.7 percentage points beyond the sum of the individual geometry and accommodation gains.

Overall, this work establishes a practical route for adjoint-based optimization of rarefied gas mixtures on modest computing resources, with both the two- and three-dimensional optimizations completing in minutes on an Apple M5 Pro laptop. By incorporating macroscopic prediction equations into the coupled residual system and Lagrangian, the same discrete-adjoint construction extends naturally to multiscale schemes~\cite{zeng2026adjointgsis}. Future work will focus on multiscale gas-mixture adjoint acceleration as well as reacting flows~\cite{zeng2025nccrreacting}, coupled gas--radiation transport~\cite{zeng2026gsisradiation}, and moving-boundary optimization~\cite{zeng2025gsisale}.

\section*{Acknowledgments}

We thank Dr. Ruifeng Yuan from Southern University of Science and Technology for helpful discussions.
The work is financially supported by the Hong Kong Research Grants Council under the Early Career Scheme (project No. 26211523).

\appendix
\section{Discrete specular-reflection weights on polar velocity grids}
\label{app:specular-normal}

On a wall face $\Gamma_{ib}$ with outward unit normal $\boldsymbol n$, an incident molecular velocity $\boldsymbol\xi$ with $\xi_n=\boldsymbol\xi\cdot\boldsymbol n>0$ reflects to the mirror velocity $\boldsymbol\xi^*=(\boldsymbol I-2\boldsymbol n\boldsymbol n^{\mathsf T})\boldsymbol\xi$ with unchanged speed $|\boldsymbol\xi^*|=|\boldsymbol\xi|$. Consequently, the discrete specular operator $\mathcal S_{ib}$ in Eqs.~\eqref{eq:cis-maxwell-wall} and~\eqref{eq:cis-reflection-derivative} acts within each constant-speed ring among discrete velocities $\boldsymbol\xi_\ell$, using nonnegative weights $S_{ib}(\boldsymbol\xi',\boldsymbol\xi_\ell)$ that satisfy the discrete normal mass-flux balance
\begin{equation}\label{eq:app-specular-var}
 \sum_{\xi_n'<0}w_s(\boldsymbol\xi')|\xi_n'|\,S_{ib}(\boldsymbol\xi',\boldsymbol\xi)=w_s(\boldsymbol\xi)\xi_n
\end{equation}
for each outgoing velocity $\xi_n>0$.

On each constant-speed angular ring in two dimensions, $S_{ib}$ is constructed by pairing the outgoing half-range ($\xi_n>0$) with its sign-inverted incoming half-range ($\xi_n'<0$), excluding near-grazing nodes within a machine-precision normal-velocity tolerance ($32\epsilon_{\mathrm{mach}}|\boldsymbol\xi|_{\max}$). A nonnegative symmetric coupling matrix $C_{ij}$ between reflected node $i$ and incident node $j$ is formed to minimize the reflection mismatch $(\xi_{n,i}-\xi_{n,j})^2+16(\xi_{t,i}+\xi_{t,j})^2$ while matching the equilibrium-mass marginals $m_j^{\mathrm{eq}}=w_s(\boldsymbol\xi_j)\xi_{n,j}\exp[-m_s|\boldsymbol\xi_j|^2/(2T_w)]$; symmetrizing $C_{ij}\leftarrow\tfrac12(C_{ij}+C_{ji})$ preserves both marginals and defines the weights
\[
 S_{ib}(\boldsymbol\xi_i',\boldsymbol\xi_j)
 =\frac{C_{ij}}{m_j^{\mathrm{eq}}}\,
  \frac{w_s(\boldsymbol\xi_j)\xi_{n,j}}{w_s(\boldsymbol\xi_i')|\xi_{n,i}'|}.
\]
Because $S_{ib}$ depends solely on the unit normal $\boldsymbol n$ and the fixed velocity ring, it is independent of the outgoing distribution state, so Eq.~\eqref{eq:cis-reflection-derivative} requires no additional state derivative from the flux-balance construction. Under geometric perturbations that rotate $\boldsymbol n$, the resulting variation of $\mathcal S_{ib}f_{s,h}^-$ is accounted for directly when evaluating the fixed-state Lagrangian directional derivative in Section~\ref{sec:sensitivity-evaluation}.

\section{Chain-rule evaluation of collision-term derivatives}
\label{app:collision-chain}

In Eq.~\eqref{eq:cis-adjoint-nodal}, the collision contribution to the adjoint equation is evaluated through local Jacobian-transpose actions at each volume quadrature node, without assembling a global collision Jacobian. At node $ia$, the nodal distributions $\mathsf f_{s,ia}(\boldsymbol\xi)$ determine the species moments $\boldsymbol W_{s,ia}$ and heat flux $\boldsymbol q_{s,ia}$ via Eq.~\eqref{eq:cis-discrete-moments}, and hence the primitive variables $(\rho_s,\boldsymbol u_s,T_s)_{ia}$. The lifting-based discrete temperature gradient $\nabla_h T_s$ in Section~\ref{sec:cis-dg-discretization} is formed from the elementwise basis derivative of $T_s$ together with the surface lifting of $\tfrac12(T_s^+-T_s^-)\boldsymbol n_{ij}$ across interior and periodic faces. Together, the species moments and discrete gradients determine the exchange quantities $(\boldsymbol X_{sr},Y_{sr})$ in Eq.~\eqref{eq:cis-li-exchange}, the relaxation times $\tau_{sr}$, the auxiliary parameters $(\hat{\boldsymbol u}_{sr},\hat T_{sr},\hat{\boldsymbol q}_{sr})$ in Eq.~\eqref{eq:cis-li-cross}, and finally the target distributions $g_{sr}(\boldsymbol\xi)$ in Eq.~\eqref{eq:cis-li-target}.

For a fixed mesh, differentiating this forward chain with respect to the nodal distributions retains every direct and indirect dependence. In particular, the thermal-diffusion ratio in Eq.~\eqref{eq:cis-li-exchange} varies as
\begin{equation}\label{eq:app-gradT-var}
 \delta\!\left(\frac{\nabla_h T_s}{T_s}\right)
 =\frac{\nabla_h(\delta T_s)}{T_s}
 -\frac{\nabla_h T_s}{T_s^2}\,\delta T_s,
\end{equation}
so both the gradient variation and the denominator variation enter the sensitivity. Likewise, differentiating the auxiliary heat flux $\hat{\boldsymbol q}_{sr}$ in Eq.~\eqref{eq:cis-li-cross} retains both its explicit dependence on $f_s$ and its implicit dependence on the auxiliary velocity $\hat{\boldsymbol u}_{sr}$ through $\hat{\boldsymbol c}_{sr}=\boldsymbol\xi-\hat{\boldsymbol u}_{sr}$.

In the reverse sweep, the adjoint seeds entering the collision sum of Eq.~\eqref{eq:cis-adjoint-nodal} are
\begin{equation}\label{eq:app-coll-seeds}
\begin{aligned}
 \bar g_{sr,jc}(\boldsymbol\xi')
 &=\frac{w_s(\boldsymbol\xi')}{w_{s'}(\boldsymbol\xi)}\frac{(\boldsymbol M_j)_{cc}}{\tau_{sr,jc}}\,\phi_{s,jc}(\boldsymbol\xi'),\\
 \bar\tau_{sr,jc}
 &=-\sum_{\boldsymbol\xi'\in\mathcal V_s}\frac{w_s(\boldsymbol\xi')}{w_{s'}(\boldsymbol\xi)}\frac{(\boldsymbol M_j)_{cc}}{\tau_{sr,jc}^2}\,\phi_{s,jc}(\boldsymbol\xi')\bigl(g_{sr,jc}(\boldsymbol\xi')-\mathsf f_{s,jc}(\boldsymbol\xi')\bigr),
\end{aligned}
\end{equation}
where $s'$ denotes the species of the differentiated variable $\mathsf f_{s',ia}(\boldsymbol\xi)$. These seeds are propagated backward through $\partial g_{sr}/\partial(\hat{\boldsymbol u}_{sr},\hat T_{sr},\hat{\boldsymbol q}_{sr},\rho_s,T_s)$ and the relaxation-time derivatives. The self-collision time $\tau_{ss}$ depends on $\rho_s$ and $T_s$, whereas for cross-collisions with $r\ne s$ the factor $n_s$ cancels out, yielding $\delta\tau_{sr}/\tau_{sr}=(\omega_s-1)\delta T_s/T_s-\delta n_r/n_r$ at fixed collision parameters so that the density sensitivity of species $r$ is retained. The accumulated sensitivities are propagated to the species moments $(\rho_s,\boldsymbol u_s,T_s,\boldsymbol q_s)$ and $(\rho_r,\boldsymbol u_r,T_r,\boldsymbol q_r)$ as well as onto the discrete gradients $\nabla_h T_s$ and $\nabla_h T_r$ via Eq.~\eqref{eq:app-gradT-var}. Applying the transpose of the discrete gradient operator (elementwise derivative and face lifting) maps these seeds back to the neighboring volume nodes, capturing both cross-species and inter-element coupling. Finally, transposing Eq.~\eqref{eq:cis-discrete-moments} accumulates all contributions back to the nodal distributions $\mathsf f_{s',ia}(\boldsymbol\xi)$. The resulting terms enter the explicit adjoint residual $\boldsymbol r'_i$ in Eq.~\eqref{eq:cis-adjoint-increment}, while the diagonal collision loss $(\boldsymbol M_i)_{aa}\phi_{ia}/\tau_{ia}$ and transport blocks remain in the implicit operator. When evaluating geometric sensitivities in Section~\ref{sec:sensitivity-evaluation}, the variation of $\nabla_h T_s$ with respect to the mesh coordinates is evaluated at fixed $\boldsymbol{\mathsf f}$ and $\boldsymbol\phi$ without double-counting the flow-state response.

\section{Global mass-inventory constraint in periodic domains}
\label{app:mass-constraint}

In the fully periodic configurations of Sections~\ref{sec:pump-sensitivity} and~\ref{sec:pump-3d-configuration}, the mean mass density $\rho_{s,0}$ of each species is prescribed over the fluid domain $\Omega_f$. During primal iterations, each species distribution is normalized to match its target mass $|\Omega_f(\boldsymbol z_g)|\,\rho_{s,0}$, enforcing the global mass-inventory constraint
\begin{equation}\label{eq:app-mass-constraint}
 \mathcal M_s(\boldsymbol{\mathsf f},\boldsymbol z)
 = M_s(\boldsymbol{\mathsf f}_s,\boldsymbol z) - |\Omega_f(\boldsymbol z_g)|\,\rho_{s,0} = 0,
 \qquad s=1,2,
\end{equation}
where $M_s(\boldsymbol{\mathsf f}_s,\boldsymbol z)=\boldsymbol b_s(\boldsymbol z)^{\mathsf T}\boldsymbol{\mathsf f}_s$ collects the spatial and molecular-velocity quadrature weights in $\boldsymbol b_s$.

Appending $\sum_{s=1}^2\mu_s\mathcal M_s(\boldsymbol{\mathsf f},\boldsymbol z)$ to the discrete Lagrangian~\eqref{eq:cis-lagrangian} with scalar multipliers $\mu_s$ yields the augmented adjoint stationarity system
\begin{equation}\label{eq:app-mass-adjoint}
 \left(\frac{\partial\boldsymbol r}{\partial\boldsymbol{\mathsf f}}\right)^{\mathsf T}(w\boldsymbol\phi)
 +\sum_{s=1}^{2}\mu_s\boldsymbol b_s
 =-\nabla_{\boldsymbol{\mathsf f}}J,
\end{equation}
where each $\boldsymbol b_s$ is extended by zeros outside the block of species $s$. After division by the velocity quadrature weight, this constraint contributes $\mu_s(\boldsymbol b_s)_{ia\xi}/w_s(\xi)$ to the left-hand side of Eq.~\eqref{eq:cis-adjoint-nodal} for species $s$. Along any differentiable steady branch where $(\partial\boldsymbol r/\partial\boldsymbol{\mathsf f})\,\mathrm d\boldsymbol{\mathsf f}/\mathrm d z_j+\partial\boldsymbol r/\partial z_j=\boldsymbol 0$, any left null vector $\boldsymbol q$ of $\partial\boldsymbol r/\partial\boldsymbol{\mathsf f}$ satisfies $\boldsymbol q^{\mathsf T}(\partial\boldsymbol r/\partial z_j)=0$, leaving the design gradient invariant. In implementation, the mass constraint is enforced via a rank-one completion of the steady residual, $\boldsymbol r_s^{\mathrm c}=\boldsymbol r_s+\hat{\boldsymbol b}_s\mathcal M_s$, where $\hat{\boldsymbol b}_s$ is a normalized reference-equilibrium lift vector satisfying $\sum_{i,a,\boldsymbol\xi}w_s(\boldsymbol\xi)\hat b_{s,ia\boldsymbol\xi}=1$. Applying the discrete transpose directly yields $\mu_s=\hat{\boldsymbol b}_s^{\mathsf T}(w\boldsymbol\phi_s)$ without a separate auxiliary solve for $\mu_s$.
The corresponding contribution to the design gradient~\eqref{eq:cis-design-gradient} is $\sum_{s=1}^2\mu_s\,\partial\mathcal M_s/\partial z_j$, where differentiating Eq.~\eqref{eq:app-mass-constraint} at fixed reference-element coefficients gives
\begin{equation}\label{eq:app-mass-grad}
 \frac{\partial\mathcal M_s}{\partial z_j}
 =\left(\frac{\partial\boldsymbol b_s}{\partial z_j}\right)^{\mathsf T}\boldsymbol{\mathsf f}_s
 -\rho_{s,0}\frac{\partial|\Omega_f|}{\partial z_j}
 -|\Omega_f|\frac{\partial\rho_{s,0}}{\partial z_j}.
\end{equation}
The first two terms account for the geometric variation of the mass integral and fluid volume, while the last term enters only in the verification tests of Section~\ref{sec:pump-sensitivity} where the prescribed mixture mole fraction is varied at fixed total number density $n_0$.

% Keep each bibliography entry on one page.
\begingroup
\interlinepenalty=10000
\setlength{\bibsep}{0pt}
\bibliographystyle{elsarticle-num-nodoi}
\bibliography{ref}
\endgroup
\end{document}